\documentclass[11pt]{article}
\usepackage[preprint]{acl}
\usepackage{times}
\usepackage{latexsym}
\usepackage[T1]{fontenc}
\usepackage[utf8]{inputenc}
\usepackage{microtype}
\usepackage{inconsolata}
\usepackage{url}
\usepackage{booktabs}
\usepackage{amsfonts}
\usepackage{nicefrac}
\usepackage{xcolor}
\usepackage{makecell}
\usepackage{multirow}
\usepackage{amssymb}
\usepackage{graphicx}
\usepackage{subcaption}
\usepackage{amsmath}

\DeclareMathSizes{8.5}{8}{6}{5}
\newif\ifshowchanges
\showchangesfalse
\definecolor{RevisionBlue}{RGB}{0,70,210}
\newcommand{\revisioncolor}{\ifshowchanges\color{RevisionBlue}\fi}
\DeclareRobustCommand{\rev}[1]{{\revisioncolor #1}}
\DeclareCaptionFont{revised}{\revisioncolor}
\newcommand{\revisedfloat}{\revisioncolor\captionsetup{font+=revised}}
\hypersetup{hidelinks}
\newcommand{\cmark}{\checkmark}
\newcommand{\xmark}{$\times$}
\newcommand{\pmark}{$\sim$}
\newcommand{\bench}{\textsc{DeepCreditBench}}

\title{\bench{}: A Benchmark for\\ Corporate Credit Risk Assessment}
\newcommand{\authornames}{Xiangyu Li, Shuping Li, Xuan Yao, Xiaoni Wang, Yuxuan Tan, Yi Zhou, Xiaoluan Liu, Kelvin J.L. Koa, Fengbin Zhu, Ke-Wei Huang}
\author{%
\revisioncolor\textbf{Xiangyu Li}$^{1,2}$\enspace
\revisioncolor\textbf{Shuping Li}$^{1}$\enspace
\revisioncolor\textbf{Xuan Yao}$^{1*}$\enspace
\revisioncolor\textbf{Xiaoni Wang}$^{1}$\enspace
\revisioncolor\textbf{Yuxuan Tan}$^{1,2}$\\[3pt]
\revisioncolor\textbf{Yi Zhou}$^{1}$\enspace
\revisioncolor\textbf{Xiaoluan Liu}$^{3}$\enspace
\revisioncolor\textbf{Kelvin J.L. Koa}$^{1}$\enspace
\revisioncolor\textbf{Fengbin Zhu}$^{1}$\enspace
\revisioncolor\textbf{Ke-Wei Huang}$^{1}$\\[7pt]
\revisioncolor\normalfont\small $^{1}$National University of Singapore, Singapore\\
\revisioncolor\normalfont\small $^{2}$South China University of Technology, China\\
\revisioncolor\normalfont\small $^{3}$School of Modern Business, Anhui Business and Technology College, China\\[4pt]
\revisioncolor\normalfont\small $^{*}$Corresponding author: \href{mailto:yaoxuan@nus.edu.sg}{\texttt{yaoxuan@nus.edu.sg}}}

\hypersetup{pdftitle={DeepCreditBench: A Benchmark for Corporate Credit Risk Assessment},
  pdfauthor={\authornames}}

\begin{document}

\maketitle

\finalhyphendemerits=1000000\relax

\begin{abstract}

Corporate credit assessment informs lending and investment decisions. Strong performance on individual financial tasks does not establish whether models can form and justify credit judgments across business environments. We introduce \textbf{\bench{}}, a benchmark grounded in corporate credit practice. Its \textbf{TriCredit} framework organizes three complementary tiers: multi-horizon default prediction, cross-environment evaluation, and analytical credit report generation. The benchmark contains 84,305 training and test instances across 30 economies, 11 industries, and three macroeconomic regimes. Industry-appropriate features and explicit transfer scenarios connect the tasks to credit practice. \rev{We assess default judgments against observed events and compare probability of default (PD) estimates and ratings with model-based references from the Credit Research Initiative at the National University of Singapore (NUS-CRI).} We evaluate five supervised machine learning baselines and ten large language models (LLMs), with zero-shot prompting for the main LLM evaluation. \rev{Zero-shot LLMs achieve ROC-AUCs of 0.755--0.804 on balanced default prediction tests, yet seven of ten detect fewer than a quarter of defaults at a 0.5 threshold.} \rev{Transfer performance varies with the target environment and the availability of local training labels.} \rev{In credit reports, the best exact agreement with NUS-CRI letter grades is 35.71\%, compared with 27.00\% for a constant BBB prediction.} \rev{For rating migration, no model beats a constant downgrade prediction on this default-enriched sample.} \rev{Predicted PDs often diverge from the reference values.} These findings motivate evaluating quantitative credit judgments and their supporting explanations through complementary tasks. The data and code will be made publicly available.

\end{abstract}

\section{Introduction}
\label{sec:introduction}

Corporate credit assessment asks whether a firm can meet its debt obligations over a specified horizon. These assessments inform lending and investment decisions. In professional practice, the assessment combines systematic analysis with expert judgment. It examines firm-specific factors such as cash-flow generation, leverage, and liquidity in the context of industry and macroeconomic conditions. Credit professionals must then synthesize these signals into a clear risk estimate or credit rating and justify the conclusion by linking the evidence to the firm's underlying credit strengths and weaknesses. For large language models (LLMs), this requires identifying relevant indicators in the supplied financial information and understanding their credit implications. Models must then weigh competing signals, form a coherent credit judgment, and explain how the evidence supports it. Evaluating these connected abilities calls for a benchmark grounded in corporate credit practice.

\begin{figure*}[t]
\revisedfloat
    \centering
    \input{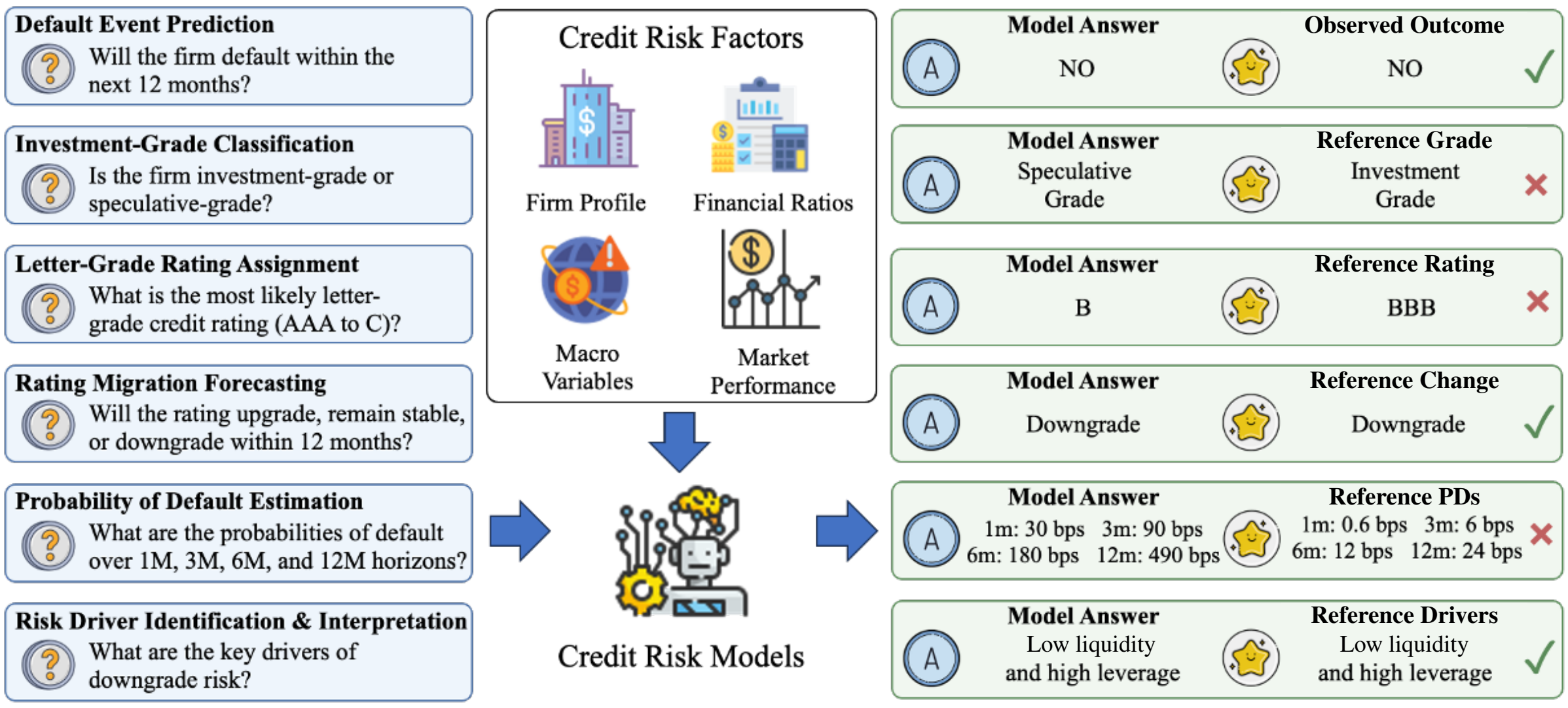}
    \caption{Illustrative credit judgments and their evaluation. The default label records an observed event. Ratings and PDs are model-based references, and the driver example illustrates the reasoning expected in a report. One basis point (bp) is 0.01\%.}
    \label{fig:example}
\end{figure*}

Existing research provides important foundations. FinBen includes bankruptcy prediction within a broader financial evaluation suite~\citep{xie2024finben}, while CALM studies LLM-based credit scoring~\citep{feng2024empoweringmanybiasingfew}. Other work examines corporate rating prediction~\citep{drinkall-etal-2025-forecasting} and financial statement analysis~\citep{wu2025competentaifundamentalanalysis}. An overall financial benchmark score, however, does not by itself establish how well a model assesses corporate credit. Even strong default prediction in one setting leaves open whether its judgments remain useful across business environments. It also leaves open whether the model can make finer-grained credit judgments and support them with relevant evidence. These questions call for complementary tasks grounded in a common corporate credit framework.

Building such a benchmark requires domain knowledge at each stage of construction. Financial observations must be aligned with the relevant default outcomes and horizons. Liquidity measures must reflect differences between financial and non-financial firms. Transfer tasks must specify which economic conditions change and which are held fixed. Report evaluation must distinguish observed default events from reference risk estimates, and define what constitutes a relevant credit explanation. These choices determine what an evaluation measures; collecting financial records alone does not establish them.

We address these questions through \textbf{TriCredit}, a framework comprising three complementary tiers of corporate credit risk assessment. \emph{Tier~I: Default Risk Prediction} establishes a baseline assessment of default prediction from structured financial evidence over multiple horizons. \emph{Tier~II: Scenario-based Risk Evaluation} tests generalization across business environments, with transfer tasks covering economies, macroeconomic regimes, industries, and low-resource settings. \emph{Tier~III: Analytical Credit Report Generation} assesses the broader judgments required in a credit report and the evidence offered to support them. Models must integrate financial information and business context to produce default judgments, credit ratings, rating migration forecasts, probability-of-default (PD) estimates, and explanations of credit strengths and weaknesses. Figure~\ref{fig:example} illustrates the inputs and \mbox{analytical outputs involved.}

\begin{figure*}[t]
\revisedfloat
\centering
\includegraphics[width=\textwidth]{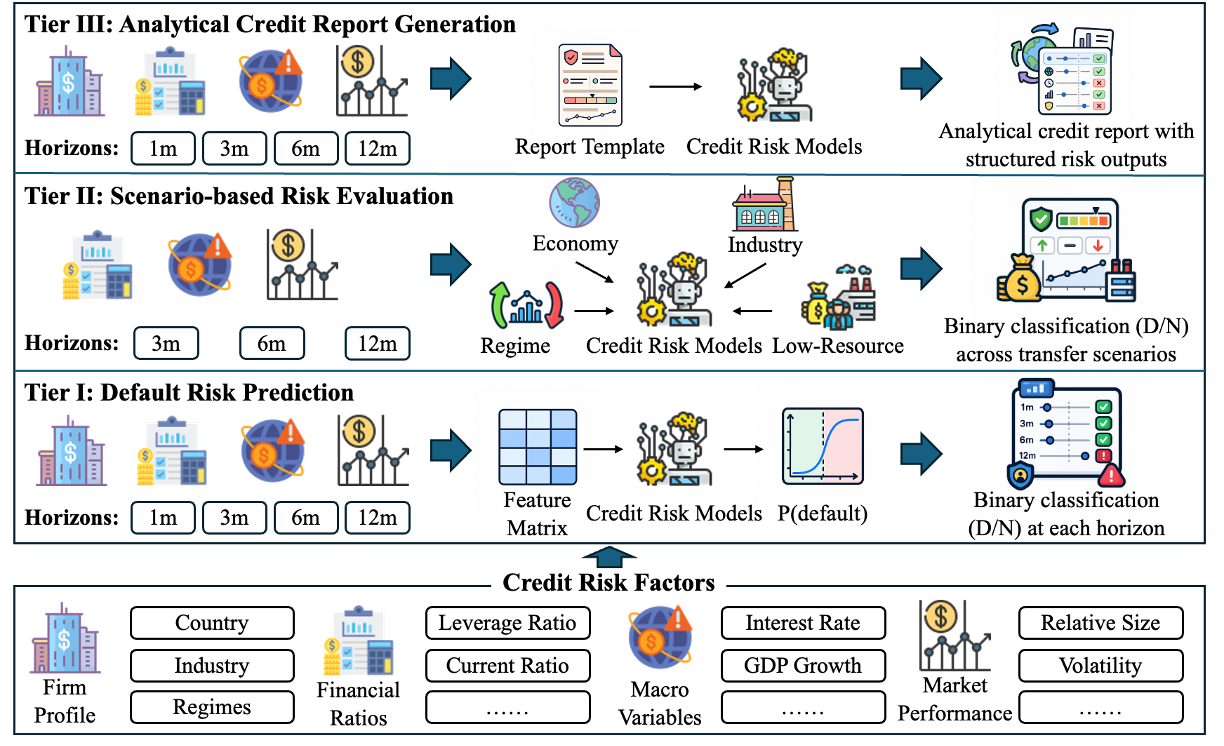}
\caption{Overview of \textbf{TriCredit}. The diagram summarizes available feature groups and planned horizons. Tier~I zero-shot prompts omit the firm profile. One Tier~II task (C4-13) uses a nine-month horizon.}
\label{fig:framework}
\end{figure*}

We instantiate TriCredit in \textbf{\bench{}}, covering 30 economies, 11 industries, and three macroeconomic regimes. The construction aligns corporate, market, and macroeconomic evidence at the firm-month level and uses industry-appropriate financial measures. Default labels are based on observed events; reference PDs and PD-implied ratings are derived from measures provided by the Credit Research Initiative, National University of Singapore (NUS-CRI). Report evaluation combines rule-based financial-driver criteria with expert-reviewed industry and macroeconomic criteria. This construction connects each task to an explicit credit question and distinguishes the types of evidence used to assess its outputs.

We evaluate five supervised tabular ML baselines and ten LLMs, using zero-shot prompting for the main LLM comparison. \rev{The LLMs can distinguish higher-risk from lower-risk firms, yet their reports show limited agreement with NUS-CRI letter grades and reference PDs.} These findings demonstrate why useful default prediction alone does not establish that a model can satisfy the broader requirements of corporate credit assessment. \rev{Supplementary analyses examine six-shot prompting, natural default rates, alternative decision thresholds, and sampling uncertainty.} \rev{We also assess the value of target-domain training data and compare the reference PDs \mbox{with subsequent defaults.}}

Our contributions are threefold:
\begin{itemize}
    \item \textbf{A framework grounded in corporate credit practice.} TriCredit organizes multi-horizon default prediction, cross-environment evaluation, and analytical report generation into three complementary tiers. It makes the inputs, judgments, and objectives of corporate credit assessment explicit.
    \item \textbf{A benchmark with credit-specific design.} \bench{} combines broad coverage with industry-appropriate features, explicit transfer scenarios, and observed-event and reference-model targets. Its report evaluation connects quantitative judgments with~credit-relevant~explanations.
    \item \rev{\textbf{Empirical findings beyond default prediction.} We show that useful default-risk discrimination can coexist with low recall, limited agreement with a professional rating scale, and internally inconsistent risk estimates.} \rev{We quantify how the choice of training domain and comparison baseline affects the interpretation of these results.}
\end{itemize}

\section{\bench{}}
\label{sec:construction}

We first define the tasks organized by TriCredit, then describe benchmark construction \mbox{and quality control.}

\subsection{TriCredit Framework}
\label{sec:task_definition}

TriCredit evaluates three complementary requirements of corporate credit assessment: predicting default risk, assessing performance across business environments, and producing analytical credit reports. Figure~\ref{fig:framework} summarizes the inputs and outputs of each tier.

\paragraph{Common inputs.}
Each case represents a firm $i$ at observation month $t$. Numerical features $\mathbf{x}_{i,t}$ combine financial ratios, such as leverage and liquidity; market indicators, such as volatility and valuation; and macroeconomic variables, such as interest rates and GDP growth. Firm context $\mathbf{c}_{i,t}$ includes the economy and industry. \rev{The information supplied varies by task.} \rev{In Tier~I, ML models use twelve numerical predictors plus one-hot economy and industry indicators.} \rev{The zero-shot LLM prompt gives the twelve predictors and the horizon, omitting the observation date and explicit economy and industry labels.} \rev{We use $\mathbf{c}_{i,t}=\varnothing$ in Eq.~\ref{eq:tier1} when the \mbox{context is withheld.}}

\paragraph{Tier~I: Default Risk Prediction.}
Tier~I tests whether models can infer default risk from this information over horizons $h\in\{1,3,6,12\}$ months. Models return a default-risk score $s_{i,t}^{(h)}$ on a probability scale. A decision threshold $\tau$ converts this score into a binary default judgment:
\begin{equation}
\begin{aligned}
s_{i,t}^{(h)} &= f_h(\mathbf{x}_{i,t},\mathbf{c}_{i,t})\in[0,1],\\
\hat{y}_{i,t}^{(h)} &= \mathbf{1}[s_{i,t}^{(h)}\geq\tau].
\end{aligned}
\label{eq:tier1}
\end{equation}
The target is whether the firm defaults within $h$ months after $t$. We evaluate continuous scores for risk ranking and thresholded judgments for default detection, using observed default events as labels. The main tests balance default and non-default cases to provide sufficient default observations for evaluation; supplementary tests examine performance at natural default rates.

\paragraph{Tier~II: Scenario-based Risk Evaluation.}
Tier~II asks how default prediction performs across business environments. Each task defines a source and a target environment. Tasks are organized into four scenario groups: cross-economy (C1), cross-regime (C2), cross-industry (C3), and low-resource economy transfer (C4). Here, \emph{low-resource} refers to financial-data accessibility, as explained in Section~\ref{sec:dataset_construction}. For example, cross-economy tasks change the economy while specifying the same industry. Target cases include economy, industry, and observation-date context. The prediction target and score-to-decision rule remain those of Tier~I, with planned horizons $h\in\{3,6,12\}$ months. 

Supervised ML baselines are trained on source observations and evaluated on target cases. Zero-shot LLMs are evaluated directly on the target cases without source-domain training. Economy, industry, and low-resource tasks use the available source history for retrospective cross-domain evaluation; regime-transfer tasks restrict source observations to the designated source period. Detailed task definitions are provided in Appendix~\ref{sec:statistic}.

\paragraph{Tier~III: Analytical Credit Report Generation.}
Tier~III evaluates whether models can turn financial evidence and business context into a credit report with quantitative judgments and explanations. \rev{Models receive financial and market indicators, the economy and industry, time information, contemporaneous macroeconomic data, and a report template.} \rev{Appendix~\ref{app:prompt} reproduces a case prompt with the fiscal year as the explicit time cue.} Ratings express risk as categories: models assign investment-grade status and a nine-category letter rating from AAA to C. PD estimates quantify risk over 1, 3, 6, and 12 months. Reports also contain a 12-month default judgment and rating-migration forecast: upgrade, stable, or downgrade. The narrative must explain the main credit strengths and weaknesses, weigh adverse and countervailing evidence, and interpret the signals in their industry and macroeconomic context.

Evaluation distinguishes the sources of reference information. Default judgments are assessed against observed events. \rev{We compare PD estimates and ratings with NUS-CRI reference PDs and the corresponding PD-implied ratings (PDiRs).} \rev{These estimates provide a common professional scale across firms.} \rev{A difference from that scale alone does not establish that a credit judgment is wrong.} Migration targets follow one-year rating transitions, treating a default as a downgrade. Structured outputs are evaluated with deterministic rules, including a check of PD--rating consistency. An LLM judge evaluates narrative reasoning using credit-specific criteria. The reference-target construction is described in Section~\ref{sec:dataset_construction}, and the full scoring rubric is provided~in~Appendix~\ref{app:rubric}.

\subsection{The Construction of \bench{}}
\label{sec:dataset_construction}

\paragraph{Sources and Observation Unit.}
\bench{} links NUS-CRI accounting and market data with macroeconomic series and publicly documented default events in a monthly panel of listed firms. The underlying financial information is publicly available. Accounting variables use the latest quarterly report available at each observation month and are carried forward until a newer report becomes available. The panel spans 30 economies and 11 BICS industries from 1990 to 2025, with evaluation cases concentrated in 2017--2023.

\begin{table*}[t]
  \centering
  \caption{\textbf{Main results across Tiers I--III.} Tier~III scores are out of 100.}
  \label{tab:main_results}
  \footnotesize
  \setlength{\tabcolsep}{3.8pt}
  \renewcommand{\arraystretch}{1.15}
  \resizebox{\textwidth}{!}{%
  \begin{tabular}{l ccccc ccccc c}
    \toprule
      & \multicolumn{5}{c}{\textbf{Tier I}}
      & \multicolumn{5}{c}{\textbf{Tier II}}
      & \textbf{Tier III} \\
    \cmidrule(lr){2-6} \cmidrule(lr){7-11} \cmidrule(lr){12-12}
    \textbf{Model}
      & ROC-AUC$\uparrow$ & Recall$\uparrow$ & Precision$\uparrow$
      & F1$\uparrow$ & Accuracy$\uparrow$
      & ROC-AUC$\uparrow$ & Recall$\uparrow$ & Precision$\uparrow$
      & F1$\uparrow$ & Accuracy$\uparrow$ & Score$\uparrow$ \\
    \midrule
    \multicolumn{12}{l}{\textit{ML Baselines}} \\
    Logistic & 0.713 & 0.595 & 0.659 & 0.624 & 0.645
      & 0.740 & 0.483 & 0.528 & 0.482 & 0.643 & --- \\
    Random Forest & 0.813 & 0.331 & 0.838 & 0.407 & 0.626
      & 0.736 & 0.288 & 0.403 & 0.317 & 0.580 & --- \\
    XGBoost & \textbf{0.834} & 0.529 & 0.815 & 0.622 & 0.703
      & 0.736 & 0.319 & 0.408 & 0.334 & 0.593 & --- \\
    LightGBM & \underline{0.825} & 0.291 & 0.874 & 0.352 & 0.611
      & 0.726 & 0.282 & 0.407 & 0.310 & 0.580 & --- \\
    CatBoost & 0.814 & 0.311 & 0.812 & 0.368 & 0.616
      & \underline{0.763} & 0.297 & 0.423 & 0.327 & 0.581 & --- \\
    \midrule
    \multicolumn{12}{l}{\textit{Proprietary LLMs}} \\
    GPT-5.4 & 0.797 & 0.064 & \underline{0.881} & 0.116 & 0.526
      & 0.756 & 0.071 & 0.194 & 0.103 & 0.498 & \underline{52.82} \\
    GPT-5.4-mini & 0.799 & 0.131 & 0.853 & 0.226 & 0.554
      & 0.747 & 0.079 & 0.219 & 0.115 & 0.505 & 44.84 \\
    Claude Opus 4.6 & 0.787 & 0.028 & 0.853 & 0.054 & 0.510
      & 0.749 & 0.044 & 0.119 & 0.063 & 0.485 & 52.29 \\
    Claude Sonnet 4.6 & 0.804 & 0.227 & \textbf{0.884} & 0.353 & 0.597
      & 0.756 & 0.223 & 0.451 & 0.284 & 0.565 & 51.36 \\
    Gemini 3.1 Pro & 0.797 & 0.016 & 0.583 & 0.031 & 0.506
      & \textbf{0.783} & 0.008 & 0.025 & 0.013 & 0.468 & 51.36 \\
    Gemini 3 Flash & 0.779 & 0.156 & 0.870 & 0.263 & 0.566
      & \textbf{0.783} & 0.100 & 0.244 & 0.138 & 0.515 & \textbf{55.57} \\
    \midrule
    \multicolumn{12}{l}{\textit{\rev{Open-Weight LLMs}}} \\
    DeepSeek-V4-Pro & 0.772 & \textbf{0.633} & 0.767 & \textbf{0.691} & \textbf{0.718}
      & 0.706 & \underline{0.535} & \textbf{0.689} & \underline{0.566} & \underline{0.652} & 50.18 \\
    Llama 4 Maverick & 0.755 & 0.395 & 0.804 & 0.529 & 0.625
      & 0.733 & 0.244 & 0.456 & 0.302 & 0.551 & 43.12 \\
    Qwen3.6-27B & 0.780 & 0.182 & 0.838 & 0.297 & 0.573
      & 0.732 & 0.113 & 0.288 & 0.158 & 0.513 & 51.70 \\
    Qwen3.5-397B-A17B & 0.790 & \underline{0.627} & 0.761 & \underline{0.687} & \underline{0.715}
      & 0.749 & \textbf{0.556} & \underline{0.688} & \textbf{0.584} & \textbf{0.668} & 34.74 \\
    \bottomrule
  \end{tabular}}
\end{table*}

\begin{table*}[tp]
\revisedfloat
\centering
\caption{\textbf{Tier I results by prediction horizon.} Each horizon has 500 test observations. Bold and underlined values mark the highest and second-highest scores within ML and LLMs separately.}
\label{tab:l1_by_horizon}
\footnotesize
\setlength{\tabcolsep}{1.5pt}
\renewcommand{\arraystretch}{1.08}
\begin{tabular*}{\textwidth}{@{\extracolsep{\fill}}lcccccccccc@{}}
\toprule
 & \multicolumn{5}{c}{\textbf{1 month}} & \multicolumn{5}{c}{\textbf{3 months}} \\
 & \multicolumn{5}{c}{498 firms, 250 defaults} & \multicolumn{5}{c}{497 firms, 250 defaults} \\
\cmidrule(lr){2-6}\cmidrule(lr){7-11}
\textbf{Model} & AUC & Recall & Prec. & F1 & Acc. & AUC & Recall & Prec. & F1 & Acc. \\
\midrule
Logistic & 0.658 & \textbf{0.484} & 0.617 & \underline{0.543} & \underline{0.592} & 0.715 & \underline{0.564} & 0.644 & \underline{0.601} & \underline{0.626} \\
Random Forest & 0.796 & 0.079 & \underline{0.856} & 0.144 & 0.533 & 0.814 & 0.107 & 0.908 & 0.191 & 0.548 \\
XGBoost & \textbf{0.826} & \underline{0.457} & 0.822 & \textbf{0.588} & \textbf{0.679} & \textbf{0.838} & \textbf{0.572} & 0.835 & \textbf{0.679} & \textbf{0.729} \\
LightGBM & \underline{0.813} & 0.052 & \textbf{0.928} & 0.098 & 0.524 & \underline{0.821} & 0.065 & \underline{0.979} & 0.122 & 0.532 \\
CatBoost & 0.786 & 0.024 & 0.672 & 0.046 & 0.506 & 0.809 & 0.063 & \textbf{1.000} & 0.118 & 0.531 \\
\midrule
GPT-5.4 & 0.791 & 0.004 & \textbf{1.000} & 0.008 & 0.502 & 0.799 & 0.056 & 0.824 & 0.105 & 0.522 \\
GPT-5.4-mini & \textbf{0.808} & 0.108 & \underline{0.900} & 0.194 & 0.549 & 0.800 & 0.100 & 0.833 & 0.179 & 0.540 \\
Claude Opus 4.6 & 0.792 & 0.004 & \textbf{1.000} & 0.008 & 0.502 & 0.801 & 0.028 & 0.875 & 0.054 & 0.512 \\
Claude Sonnet 4.6 & \textbf{0.808} & 0.104 & 0.897 & 0.186 & 0.546 & \textbf{0.810} & 0.252 & \textbf{0.900} & 0.394 & 0.612 \\
Gemini 3.1 Pro & 0.789 & 0.000 & 0.000 & 0.000 & 0.500 & 0.802 & 0.020 & 0.833 & 0.039 & 0.508 \\
Gemini 3 Flash & 0.776 & 0.104 & 0.839 & 0.185 & 0.542 & 0.785 & 0.156 & \underline{0.886} & 0.265 & 0.568 \\
\addlinespace[2pt]
DeepSeek-V4-Pro & 0.777 & \underline{0.562} & 0.829 & \underline{0.670} & \textbf{0.720} & 0.770 & \textbf{0.667} & 0.769 & \textbf{0.714} & \textbf{0.733} \\
Llama 4 Maverick & 0.755 & 0.397 & 0.821 & 0.535 & \underline{0.631} & 0.760 & 0.382 & 0.811 & 0.520 & 0.623 \\
Qwen3.6-27B & 0.791 & 0.240 & 0.845 & 0.374 & 0.598 & 0.783 & 0.204 & 0.836 & 0.328 & 0.581 \\
Qwen3.5-397B-A17B & \underline{0.801} & \textbf{0.616} & 0.778 & \textbf{0.688} & \textbf{0.720} & \underline{0.803} & \underline{0.639} & 0.776 & \underline{0.700} & \underline{0.727} \\
\bottomrule
\end{tabular*}
\par\vspace{8pt}
\begin{tabular*}{\textwidth}{@{\extracolsep{\fill}}lcccccccccc@{}}
\toprule
 & \multicolumn{5}{c}{\textbf{6 months}} & \multicolumn{5}{c}{\textbf{12 months}} \\
 & \multicolumn{5}{c}{497 firms, 250 defaults} & \multicolumn{5}{c}{497 firms, 250 defaults} \\
\cmidrule(lr){2-6}\cmidrule(lr){7-11}
\textbf{Model} & AUC & Recall & Prec. & F1 & Acc. & AUC & Recall & Prec. & F1 & Acc. \\
\midrule
Logistic & 0.676 & \textbf{0.656} & 0.641 & \textbf{0.648} & \underline{0.644} & 0.804 & 0.676 & 0.735 & 0.704 & 0.716 \\
Random Forest & 0.808 & 0.388 & \underline{0.793} & 0.521 & 0.643 & 0.836 & 0.749 & 0.797 & 0.773 & 0.779 \\
XGBoost & \underline{0.814} & 0.296 & \textbf{0.819} & 0.435 & 0.615 & \textbf{0.858} & \textbf{0.789} & 0.784 & \underline{0.787} & \underline{0.786} \\
LightGBM & \textbf{0.816} & 0.265 & 0.791 & 0.397 & 0.597 & \underline{0.852} & \underline{0.781} & \underline{0.798} & \textbf{0.790} & \textbf{0.792} \\
CatBoost & \underline{0.814} & \underline{0.408} & 0.777 & \underline{0.535} & \textbf{0.645} & 0.849 & 0.748 & \textbf{0.800} & 0.773 & 0.781 \\
\midrule
GPT-5.4 & \textbf{0.795} & 0.076 & 0.792 & 0.139 & 0.528 & \underline{0.803} & 0.120 & \textbf{0.909} & 0.212 & 0.554 \\
GPT-5.4-mini & \underline{0.793} & 0.144 & 0.818 & 0.245 & 0.556 & 0.796 & 0.172 & 0.860 & 0.287 & 0.572 \\
Claude Opus 4.6 & 0.777 & 0.036 & 0.692 & 0.068 & 0.510 & 0.780 & 0.044 & 0.846 & 0.084 & 0.518 \\
Claude Sonnet 4.6 & \textbf{0.795} & 0.316 & \underline{0.832} & 0.458 & 0.626 & 0.802 & 0.236 & \underline{0.908} & 0.375 & 0.606 \\
Gemini 3.1 Pro & 0.783 & 0.024 & 0.667 & 0.047 & 0.507 & \textbf{0.814} & 0.020 & 0.833 & 0.039 & 0.508 \\
Gemini 3 Flash & 0.771 & 0.196 & \textbf{0.860} & 0.319 & 0.582 & 0.783 & 0.168 & 0.894 & 0.283 & 0.574 \\
\addlinespace[2pt]
DeepSeek-V4-Pro & 0.772 & \underline{0.604} & 0.739 & \underline{0.665} & \underline{0.698} & 0.771 & \textbf{0.699} & 0.731 & \textbf{0.715} & \textbf{0.720} \\
Llama 4 Maverick & 0.761 & 0.412 & 0.797 & 0.543 & 0.630 & 0.744 & 0.389 & 0.785 & 0.520 & 0.614 \\
Qwen3.6-27B & 0.762 & 0.148 & 0.822 & 0.251 & 0.556 & 0.784 & 0.136 & 0.850 & 0.234 & 0.556 \\
Qwen3.5-397B-A17B & 0.776 & \textbf{0.644} & 0.739 & \textbf{0.688} & \textbf{0.708} & 0.781 & \underline{0.608} & 0.752 & \underline{0.673} & \underline{0.704} \\
\bottomrule
\end{tabular*}
\end{table*}

\paragraph{Credit-Specific Feature Construction.}
Feature construction accounts for differences in firm size and balance-sheet structure. \rev{Profitability and leverage are scaled by assets; relative size uses market capitalization normalized by the median market capitalization within the same economy and observation month.} \rev{Liquidity uses cash-to-assets for Financials and Real Estate and the current ratio for other sectors.} \rev{The leverage field measures total liabilities divided by total assets.} \rev{We omit precomputed distance to default (DTD) because it incorporates a structural model's own risk assessment.} \rev{Firms are described through indicators including leverage, relative market capitalization, and equity-return volatility.} \rev{The supplied features therefore overlap only in part with the inputs to the NUS-CRI model~\citep{nuscri2023technical}.}

\paragraph{Outcome Labels and Reference Annotations.}
Default labels use observed dates of bankruptcy, missed payments beyond contractual grace periods, and distressed restructuring. NUS-CRI PDs provide model-based reference targets and are mapped to AAA--C ratings~\citep{duan2021enhanced}. \rev{We use the initial-assignment PD thresholds at both dates and collapse rating modifiers.} \rev{The change in category over one year defines migration.} \rev{A default within the year is a downgrade and leaves the future numeric PD undefined.}

For explanatory references, indicators in the upper or lower 30\% of their distributions within the same economy, macroeconomic period, and industry identify salient signals. \rev{The five rule-based driver groups are leverage, liquidity, profitability, valuation, and volatility.} \rev{High leverage and volatility are adverse signals, as are low liquidity, profitability, and valuation.} \rev{The opposite tails are favorable.} \rev{Relative size also enters the report prompt but has no separate percentile label.} Industry and macroeconomic keyword dictionaries provide reference anchors for \mbox{evaluating contextual explanations.}

\paragraph{Sampling and Scenario Construction.}
\rev{Tier~I pairs 250 defaults with 250 controls at each horizon.} \rev{The two members of a pair share an economy, industry, and observation month.} \rev{Controls remain free of default for the next 12 months.} \rev{Each horizon has 125 pairs in 2017--2019 and 125 in 2020--2021.} \rev{The same 250 defaulting firms recur across horizons, although observation months and controls can change.} \rev{Supplementary tests reflect default prevalence in the \mbox{eligible population (Appendix~\ref{app:l1_natural}).}}

Tier~II comprises 80 source--target tasks. Cross-economy tasks specify a common industry, cross-industry tasks fix the economy, and cross-regime tasks fix the economy--industry pair while changing periods. For C4, \emph{low-resource} denotes a qualitative judgment of financial-data accessibility, considering disclosure availability, collection effort, and language barriers relative to markets such as the US. \rev{We prespecified Indonesia, Malaysia, Mexico, South Africa, and Thailand as targets.} \rev{Historical event counts illustrate one constraint on local model development.} \rev{Summing annual defaults for 1990--2016 in \citet[Table~A.11]{nuscri2023technical} gives 103 in Indonesia, 202 in Malaysia, 32 in Mexico, 46 in South Africa, and 119 in Thailand, compared with 1,369 in the US.} \rev{We applied no numerical cutoff to select these economies.} \rev{Appendix~\ref{sec:statistic} gives the task definitions.}

Tier~III contains 700 cases across 26 economies: 200 are followed by default within 12 months.

\rev{Across all tiers, 81,205 training and 3,100 test assignments give 84,305 instances.} \rev{A firm can recur at different dates, horizons, or in different tasks.} \rev{The test sets contain 1,203, 328, and 678 distinct firms in Tiers~I, II, and III, respectively, and 2,089 across all three after deduplication (Table~\ref{tab:dataset_scale}).}

\subsection{Quality Control}
\label{sec:quality_control}

\rev{We remove company names, identifiers, and raw share prices from model inputs.} \rev{Firm identifiers in the data support deduplication only.} \rev{Event fields, sampling metadata, and reference answers are withheld from the models generating predictions and reports.} \rev{Economy, industry, and time cues in Tiers~II and~III can still reveal historical context.} A common default-event definition is applied
across economies to keep outcome labels comparable
(Appendix~\ref{app:default_definition}).

For Tier~III, financial experts review and refine LLM-proposed industry
and macroeconomic keyword anchors
(Appendix~\ref{app:keyword_dictionary}). These anchors guide the judge's
assessment of the credit mechanisms explained in a report; exact
keyword matches are not required. The scoring criteria are \mbox{specified~in~Appendix~\ref{app:rubric}.}

\begin{table*}[tp]
\revisedfloat
\centering
\caption{\textbf{Tier I ROC-AUC by economy, averaged across four horizons.} Counts pool test observations across horizons. A firm can contribute to several horizons. Estimates for small samples are descriptive.}
\label{tab:l1_by_econ}
\footnotesize
\setlength{\tabcolsep}{1.5pt}
\renewcommand{\arraystretch}{1.08}
\begin{tabular*}{\textwidth}{@{\extracolsep{\fill}}lcccccccccc@{}}
\toprule
\textbf{Model} & \textbf{Brazil} & \textbf{Canada} & \textbf{China} & \textbf{France} & \textbf{Germany} & \textbf{Hong Kong} & \textbf{India} & \textbf{Indonesia} & \textbf{Italy} & \textbf{Japan} \\
\midrule
\textit{Test observations} & 16 & 96 & 400 & 56 & 64 & 200 & 296 & 56 & 16 & 16 \\
\textit{Unique firms} & 10 & 58 & 239 & 33 & 40 & 124 & 179 & 33 & 9 & 10 \\
\textit{Default observations} & 8 & 48 & 200 & 28 & 32 & 100 & 148 & 28 & 8 & 8 \\
\midrule
Logistic & 0.750 & 0.774 & 0.709 & 0.816 & 0.660 & 0.740 & 0.684 & 0.577 & 0.938 & 0.500 \\
Random Forest & \textbf{1.000} & 0.887 & 0.808 & 0.946 & 0.714 & 0.780 & 0.825 & \underline{0.658} & 0.875 & 0.438 \\
XGBoost & \underline{0.938} & \textbf{0.897} & 0.814 & \underline{0.966} & 0.691 & 0.801 & \underline{0.835} & 0.624 & 0.938 & 0.438 \\
LightGBM & 0.917 & \underline{0.892} & 0.797 & \textbf{0.973} & 0.694 & 0.809 & 0.829 & 0.655 & \underline{0.958} & 0.500 \\
CatBoost & \textbf{1.000} & 0.873 & 0.799 & 0.937 & 0.703 & 0.787 & 0.805 & 0.653 & \textbf{1.000} & 0.438 \\
\midrule
GPT-5.4 & 0.781 & 0.788 & 0.823 & 0.862 & 0.705 & \textbf{0.830} & 0.821 & 0.579 & 0.906 & 0.469 \\
GPT-5.4-mini & 0.812 & 0.790 & \textbf{0.831} & 0.913 & 0.719 & \underline{0.813} & 0.821 & 0.579 & 0.812 & \textbf{0.594} \\
Claude Opus 4.6 & 0.719 & 0.806 & 0.797 & 0.875 & \underline{0.727} & 0.791 & 0.825 & 0.620 & 0.781 & \textbf{0.594} \\
Claude Sonnet 4.6 & 0.906 & 0.826 & 0.828 & 0.913 & 0.721 & 0.797 & 0.816 & 0.597 & 0.906 & 0.406 \\
Gemini 3.1 Pro & 0.750 & 0.810 & \underline{0.829} & 0.857 & \textbf{0.752} & 0.810 & \textbf{0.837} & 0.589 & 0.844 & \underline{0.531} \\
Gemini 3 Flash & 0.750 & 0.784 & 0.815 & 0.888 & 0.705 & 0.776 & 0.807 & \textbf{0.666} & 0.844 & \underline{0.531} \\
\addlinespace[2pt]
DeepSeek-V4-Pro & 0.844 & 0.782 & 0.786 & 0.855 & 0.675 & 0.784 & 0.816 & 0.626 & 0.594 & 0.469 \\
Llama 4 Maverick & 0.594 & 0.738 & 0.826 & 0.874 & 0.573 & 0.762 & 0.763 & 0.590 & 0.625 & 0.469 \\
Qwen3.6-27B & 0.781 & 0.780 & 0.818 & 0.913 & 0.621 & 0.779 & 0.808 & 0.607 & 0.938 & 0.469 \\
Qwen3.5-397B-A17B & 0.750 & 0.779 & 0.824 & 0.880 & 0.701 & 0.791 & 0.802 & 0.651 & 0.688 & 0.469 \\
\bottomrule
\end{tabular*}
\par\vspace{8pt}
\begin{tabular*}{\textwidth}{@{\extracolsep{\fill}}lccccccccc@{}}
\toprule
\textbf{Model} & \textbf{Malaysia} & \textbf{Mexico} & \textbf{Singapore} & \textbf{S. Korea} & \textbf{Spain} & \textbf{Sweden} & \textbf{Thailand} & \textbf{UK} & \textbf{USA} \\
\midrule
\textit{Test observations} & 88 & 16 & 24 & 40 & 16 & 80 & 56 & 48 & 416 \\
\textit{Unique firms} & 50 & 7 & 15 & 24 & 8 & 50 & 31 & 29 & 254 \\
\textit{Default observations} & 44 & 8 & 12 & 20 & 8 & 40 & 28 & 24 & 208 \\
\midrule
Logistic & 0.729 & \underline{0.625} & 0.417 & 0.690 & 0.875 & 0.807 & 0.776 & \underline{0.785} & 0.804 \\
Random Forest & 0.742 & 0.562 & 0.574 & 0.923 & \textbf{0.938} & 0.942 & 0.854 & 0.685 & 0.872 \\
XGBoost & \underline{0.772} & 0.583 & 0.537 & 0.890 & \textbf{0.938} & \textbf{0.960} & 0.869 & 0.694 & \textbf{0.898} \\
LightGBM & 0.758 & 0.583 & 0.500 & 0.907 & \underline{0.917} & \underline{0.955} & 0.874 & 0.701 & \underline{0.888} \\
CatBoost & 0.771 & 0.562 & \underline{0.583} & 0.903 & 0.896 & 0.928 & 0.867 & 0.720 & 0.864 \\
\midrule
GPT-5.4 & 0.740 & 0.500 & 0.486 & 0.930 & 0.719 & 0.911 & 0.837 & \textbf{0.795} & 0.831 \\
GPT-5.4-mini & 0.755 & 0.469 & 0.500 & 0.895 & 0.750 & 0.866 & 0.816 & 0.753 & 0.836 \\
Claude Opus 4.6 & 0.731 & 0.469 & 0.458 & 0.810 & 0.719 & 0.901 & 0.878 & 0.726 & 0.827 \\
Claude Sonnet 4.6 & \textbf{0.786} & 0.469 & 0.431 & 0.930 & 0.844 & 0.944 & 0.860 & 0.781 & 0.831 \\
Gemini 3.1 Pro & 0.707 & 0.469 & 0.514 & 0.940 & 0.781 & 0.934 & \textbf{0.921} & 0.767 & 0.778 \\
Gemini 3 Flash & 0.706 & 0.531 & 0.417 & 0.940 & 0.719 & 0.880 & 0.811 & 0.722 & 0.789 \\
\addlinespace[2pt]
DeepSeek-V4-Pro & 0.733 & 0.438 & 0.444 & 0.825 & 0.719 & 0.890 & 0.793 & 0.676 & 0.812 \\
Llama 4 Maverick & 0.750 & \textbf{0.656} & \textbf{0.715} & \textbf{0.964} & 0.781 & 0.819 & 0.804 & 0.753 & 0.757 \\
Qwen3.6-27B & 0.750 & 0.469 & 0.514 & \underline{0.960} & 0.688 & 0.889 & \underline{0.885} & 0.642 & 0.790 \\
Qwen3.5-397B-A17B & 0.767 & 0.500 & 0.458 & 0.935 & 0.656 & 0.894 & 0.872 & 0.691 & 0.823 \\
\bottomrule
\end{tabular*}
\end{table*}

\begin{table*}[tp]
\revisedfloat
\centering
\caption{\textbf{Tier II results by transfer scenario.} Each scenario has 100 test observations across 20 tasks. Appendix~\ref{app:tier2_overall} describes task averaging and output coverage.}
\label{tab:l2_full}
\footnotesize
\setlength{\tabcolsep}{1.5pt}
\renewcommand{\arraystretch}{1.08}
\begin{tabular*}{\textwidth}{@{\extracolsep{\fill}}lcccccccccc@{}}
\toprule
 & \multicolumn{5}{c}{\textbf{C1. Cross-economy}} & \multicolumn{5}{c}{\textbf{C2. Cross-regime}} \\
 & \multicolumn{5}{c}{100 firms, 51 defaults} & \multicolumn{5}{c}{98 firms, 56 defaults} \\
\cmidrule(lr){2-6}\cmidrule(lr){7-11}
\textbf{Model} & AUC & Recall & Prec. & F1 & Acc. & AUC & Recall & Prec. & F1 & Acc. \\
\midrule
Logistic & 0.825 & \textbf{0.558} & 0.539 & 0.531 & \underline{0.670} & 0.758 & 0.458 & 0.530 & 0.473 & \underline{0.650} \\
Random Forest & 0.792 & 0.358 & 0.404 & 0.363 & 0.607 & 0.753 & 0.244 & 0.408 & 0.294 & 0.567 \\
XGBoost & \textbf{0.861} & 0.400 & 0.496 & 0.418 & 0.650 & 0.782 & 0.272 & 0.384 & 0.294 & 0.563 \\
LightGBM & 0.800 & 0.383 & 0.472 & 0.395 & 0.627 & 0.733 & 0.164 & 0.375 & 0.223 & 0.523 \\
CatBoost & 0.822 & 0.403 & 0.446 & 0.405 & 0.627 & \underline{0.833} & 0.225 & 0.458 & 0.292 & 0.557 \\
\midrule
GPT-5.4 & 0.821 & 0.083 & 0.200 & 0.117 & 0.530 & \textbf{0.850} & 0.017 & 0.050 & 0.025 & 0.420 \\
GPT-5.4-mini & 0.754 & 0.083 & 0.200 & 0.117 & 0.530 & \underline{0.833} & 0.033 & 0.100 & 0.050 & 0.440 \\
Claude Opus 4.6 & 0.825 & 0.042 & 0.100 & 0.058 & 0.510 & 0.792 & 0.017 & 0.050 & 0.025 & 0.430 \\
Claude Sonnet 4.6 & 0.792 & 0.217 & 0.388 & 0.260 & 0.580 & 0.804 & 0.267 & 0.567 & 0.353 & 0.560 \\
Gemini 3.1 Pro & \underline{0.838} & 0.000 & 0.000 & 0.000 & 0.490 & 0.808 & 0.000 & 0.000 & 0.000 & 0.430 \\
Gemini 3 Flash & 0.829 & 0.117 & 0.250 & 0.157 & 0.550 & 0.817 & 0.100 & 0.200 & 0.125 & 0.470 \\
\addlinespace[2pt]
DeepSeek-V4-Pro & 0.717 & 0.475 & \textbf{0.717} & \underline{0.532} & \textbf{0.691} & 0.725 & \underline{0.542} & \underline{0.654} & \underline{0.572} & 0.638 \\
Llama 4 Maverick & 0.810 & 0.217 & 0.433 & 0.265 & 0.570 & 0.719 & 0.233 & 0.492 & 0.308 & 0.495 \\
Qwen3.6-27B & 0.771 & 0.100 & 0.250 & 0.142 & 0.530 & 0.788 & 0.092 & 0.250 & 0.133 & 0.460 \\
Qwen3.5-397B-A17B & 0.783 & \underline{0.525} & \underline{0.646} & \textbf{0.550} & \underline{0.670} & 0.821 & \textbf{0.717} & \textbf{0.793} & \textbf{0.714} & \textbf{0.750} \\
\bottomrule
\end{tabular*}
\par\vspace{8pt}
\begin{tabular*}{\textwidth}{@{\extracolsep{\fill}}lcccccccccc@{}}
\toprule
 & \multicolumn{5}{c}{\textbf{C3. Cross-industry}} & \multicolumn{5}{c}{\textbf{C4. Low-resource economy}} \\
 & \multicolumn{5}{c}{98 firms, 54 defaults} & \multicolumn{5}{c}{67 firms, 51 defaults} \\
\cmidrule(lr){2-6}\cmidrule(lr){7-11}
\textbf{Model} & AUC & Recall & Prec. & F1 & Acc. & AUC & Recall & Prec. & F1 & Acc. \\
\midrule
Logistic & 0.742 & 0.383 & 0.446 & 0.393 & \underline{0.610} & 0.633 & \underline{0.533} & 0.596 & 0.531 & \underline{0.640} \\
Random Forest & 0.747 & 0.283 & 0.397 & 0.319 & 0.583 & 0.654 & 0.264 & 0.401 & 0.293 & 0.563 \\
XGBoost & 0.681 & 0.367 & 0.429 & 0.375 & 0.603 & 0.622 & 0.236 & 0.321 & 0.251 & 0.553 \\
LightGBM & \underline{0.750} & 0.294 & 0.388 & 0.318 & 0.597 & 0.622 & 0.286 & 0.393 & 0.306 & 0.573 \\
CatBoost & 0.733 & 0.275 & 0.371 & 0.301 & 0.583 & 0.661 & 0.286 & 0.418 & 0.312 & 0.557 \\
\midrule
GPT-5.4 & 0.692 & 0.067 & 0.175 & 0.095 & 0.480 & 0.663 & 0.117 & 0.350 & 0.175 & 0.560 \\
GPT-5.4-mini & 0.688 & 0.100 & 0.275 & 0.145 & 0.500 & 0.713 & 0.100 & 0.300 & 0.150 & 0.550 \\
Claude Opus 4.6 & 0.704 & 0.067 & 0.175 & 0.095 & 0.480 & 0.675 & 0.050 & 0.150 & 0.075 & 0.520 \\
Claude Sonnet 4.6 & 0.692 & 0.150 & 0.350 & 0.200 & 0.510 & \underline{0.738} & 0.258 & 0.500 & 0.323 & 0.610 \\
Gemini 3.1 Pro & 0.742 & 0.017 & 0.050 & 0.025 & 0.450 & \textbf{0.746} & 0.017 & 0.050 & 0.025 & 0.500 \\
Gemini 3 Flash & \textbf{0.775} & 0.100 & 0.275 & 0.145 & 0.500 & 0.713 & 0.083 & 0.250 & 0.125 & 0.540 \\
\addlinespace[2pt]
DeepSeek-V4-Pro & 0.727 & \textbf{0.583} & \textbf{0.658} & \textbf{0.587} & \textbf{0.642} & 0.656 & \textbf{0.542} & \textbf{0.725} & \textbf{0.573} & 0.638 \\
Llama 4 Maverick & 0.664 & 0.317 & 0.450 & 0.358 & 0.568 & 0.737 & 0.208 & 0.450 & 0.275 & 0.573 \\
Qwen3.6-27B & 0.704 & 0.150 & 0.350 & 0.200 & 0.510 & 0.667 & 0.108 & 0.300 & 0.158 & 0.550 \\
Qwen3.5-397B-A17B & 0.671 & \underline{0.508} & \underline{0.621} & \underline{0.533} & 0.600 & 0.721 & 0.475 & \underline{0.692} & \underline{0.538} & \textbf{0.650} \\
\bottomrule
\end{tabular*}
\end{table*}

\section{Experiments}
\label{sec:experiments}
In this section, we present the experimental results across 
the three tiers of \bench{}. Please refer to 
Appendix~\ref{app:eval_protocol} for the full evaluation 
protocol and scoring rubric, and 
Appendix~\ref{app:implementation} for model configurations, 
hyperparameter settings, \mbox{and computing resources.}

\subsection{Evaluation Models}
\label{sec:eval_models}

We evaluate two families of credit-risk predictors. The ML baselines
for Tiers~I and~II comprise
\textbf{Logistic Regression}~\citep{cox1958regression},
\textbf{Random Forest}~\citep{breiman2001random},
\textbf{XGBoost}~\citep{chen2016xgboost},
\textbf{LightGBM}~\citep{ke2017lightgbm}, and
\textbf{CatBoost}~\citep{prokhorenkova2018catboost}.
These methods cover linear classification, bagged trees, and
gradient-boosted trees. \rev{ML models use tabular inputs.} \rev{LLMs receive text descriptions of the features specified in Section~\ref{sec:task_definition}.}

\rev{For LLMs we evaluate ten models drawn from three proprietary families and
three open-weight ecosystems, including larger and smaller models from several families.} \rev{The proprietary models are \textbf{GPT-5.4} \citep{openai2026gpt5.4} and
\textbf{GPT-5.4-mini} \citep{openai2026gpt5.4mini} (OpenAI), \textbf{Claude Opus 4.6}  \citep{anthropic2026claudeopus4.6} and \textbf{Claude
Sonnet 4.6} \citep{anthropic2026claudesonnet4.6} (Anthropic), and \textbf{Gemini~3.1 Pro} \citep{google2026gemini3.1pro} and \textbf{Gemini~3
Flash} \citep{google2026gemini3flash} (Google).} \rev{The open-weight models are \textbf{DeepSeek-V4-Pro} \citep{deepseekv4_2026},
\textbf{Llama~4 Maverick} \citep{meta2025llama4maverick}, \textbf{Qwen3.6-27B} \citep{qwen36_27b}, and
\textbf{Qwen3.5-397B-A17B} \citep{qwen3.5}.} \rev{Appendix~\ref{app:baselines} lists model sources and \mbox{documented~knowledge~cutoffs.}}

\subsection{Main Results}
\label{sec:main_results}

Table~\ref{tab:main_results} reports performance across the three tiers.
\rev{Tier~I averages results over four horizons on balanced tests; Tier~II
aggregates results across four transfer scenarios; Tier~III evaluates
700 cases per LLM using a 100-point rubric.} Prediction results compare
supervised ML with zero-shot LLMs and therefore describe performance
under different adaptation regimes. \rev{We estimate uncertainty using 10,000 bootstrap draws stratified by outcome within each Tier~I horizon or Tier~II task.} \rev{Paired comparisons use the same resampled cases for both models (Appendix~\ref{app:resampling}).}

\paragraph{Tier I: Default Prediction.}
\rev{The four tree-based baselines have higher mean ROC-AUC point estimates than the zero-shot LLMs.} \rev{The closest pair, Random Forest (0.813) and Claude Sonnet~4.6 (0.804), differs by only 0.009.} \rev{We treat small differences as descriptive.} LLM AUCs
nevertheless range from $0.755$ to $0.804$, indicating that their scores
contain useful information about default risk. This discrimination does
not consistently translate into default detection: seven of ten LLMs
have recall below $0.25$ at the common threshold of $\tau=0.5$. A model
can rank defaulting firms above non-defaulting firms while assigning
both groups scores below the decision threshold. Conversely, two LLMs
exceed all ML baselines in F1, despite their lower AUCs. These results
distinguish two requirements of credit assessment: ordering firms by
risk and identifying potential defaults at a \mbox{specified operating threshold.}

\paragraph{Tier II: Transfer.}
Under transfer, the ranking advantage of tree-based ML is no longer
consistent. \rev{Two zero-shot LLMs achieve the highest overall AUC of
$0.783$, compared with $0.763$ for the strongest source-trained ML
baseline, CatBoost.} \rev{For each leading LLM, the approximate 95\% paired interval for the AUC difference is $[-0.026, 0.066]$.} The remaining eight LLMs fall below that baseline, so the
results do not establish a general LLM advantage. The models leading
in AUC also differ from those leading in F1, showing that
competitiveness under transfer depends on whether the objective is
risk ranking or default detection. Strong in-distribution performance
therefore does not establish which method will perform best in a
different credit environment. Target-environment evaluation is needed
to assess both requirements, with the scenario breakdown below
identifying where LLMs are most competitive.

\paragraph{Tier III: Credit Reporting.}
Integrated reporting reveals limitations beyond default prediction.
Scores range from $34.74$ to $55.57$ out of 100, leaving substantial
room for improvement under the credit-specific rubric. The two LLMs
with the highest default-detection F1 in both Tiers~I and~II do not
achieve the highest report score. Default-classification performance
thus provides an incomplete basis for assessing a model's suitability
for credit reporting. A complete assessment must also provide numerical
risk estimates and ratings, maintain consistency between them, and
explain how financial evidence supports the judgment. Evaluating these
additional requirements is essential to determining whether predictive
ability extends to the broader work of corporate credit assessment.

\subsection{In-Depth Analysis}
\label{sec:analysis}


\paragraph{Tier I: Horizons and Markets.}
\label{sec:l1_indepth}
The prediction horizon affects which methods are competitive
(Table~\ref{tab:l1_by_horizon}). At 12 months, all four tree-based ML
models exceed every zero-shot LLM in both ROC-AUC and F1. At 1, 3,
and 6 months, some LLMs lead in F1 while the strongest ranking
performance remains with tree-based ML. A horizon-averaged score
therefore conceals differences relevant to credit decisions over
different time windows. Each horizon uses a separate test sample
and separately fitted ML models, so these comparisons do not isolate
the effect of horizon length.
Some LLMs achieve higher F1 than all ML baselines,
but F1 rankings depend on \mbox{the threshold (Appendix~\ref{app:l1_threshold}).}

Supplementary analyses examine adaptation and test prevalence.
\rev{With a fixed set of three defaults and three controls per horizon, six-shot prompting improves recall and F1 for all ten LLMs on the same balanced tests (Table~\ref{tab:l1_sixshot}).} At natural default
rates, both ML and zero-shot LLMs have low precision at $\tau=0.5$
(Table~\ref{tab:l1_natural}). Together with threshold sensitivity,
these results show why balanced-test performance must be interpreted
alongside the conditions under which credit judgments are used.
Credit evaluation therefore needs to distinguish ordering firms by
risk from identifying defaults at \mbox{a specified threshold.}

Market-level results reveal variation shared by both model families
(Table~\ref{tab:l1_by_econ}). Both achieve higher AUCs in France than
in Japan, indicating that overall performance does not describe
every market equally well. These are within-test subgroup comparisons;
Tier~II separately evaluates source-to-target transfer. Small samples
in some economies also limit the precision of local~model~rankings.\label{sec:l1_market}

\paragraph{\rev{Tier II: Transfer and local training data.}}
\label{sec:l2_indepth}
\rev{In C4, nine of ten LLMs have higher ROC-AUC point estimates than the strongest source-trained ML baseline (Table~\ref{tab:l2_full}).} \rev{At the displayed precision, none do so in C1 and one does so in each of C2 and C3.} \rev{GPT-5.4-mini ties CatBoost in C2.} \rev{In C4, two margins are just 0.002 and 0.006.} \rev{Even the largest observed C4 difference, between Gemini~3.1 Pro and CatBoost, is uncertain: the paired estimate is 0.0847 with a 95\% interval of $[-0.0236, 0.1903]$.} \rev{All ten LLMs score lower in C4 than in C1.} \rev{Thus C4 combines competitive relative performance with weaker~absolute~discrimination.}

\paragraph{\rev{What changes when local labels are available?}}
\rev{We fit the same five ML models on target-domain observations after excluding test observations and positive observations tied to the same default events.} \rev{Both training classes remained available for 68 of 80 tasks, including 16 of the 20 C4 tasks.} \rev{We evaluated source- and target-trained models on the same test cases within this subset.} \rev{Averaged over the five models and four scenarios, ROC-AUC rose from 0.767 to 0.826.} \rev{C4 showed the largest gain, from 0.707 to 0.844, with all five models improving.} \rev{Local labels therefore change the comparison substantially.} \rev{The 16-task C4 means and the full 20-task results have different denominators.} \rev{The target-trained reference is a retrospective comparison, with no claim of prospective availability of \mbox{all training labels.}}

\paragraph{\rev{Default detection under transfer.}}
\rev{On the full set of 80 tasks, only two LLMs per scenario exceed the strongest source-trained ML F1 at
$\tau=0.5$.} Transfer evaluation must therefore check both how well
a model orders target firms by risk and how effectively its
thresholded judgments identify defaults. These patterns describe
the specified task mixtures, which differ in economies, industries,
and horizons; they do not establish which environmental factor
causes a performance difference.
These results motivate evaluating target environments
explicitly rather than selecting a credit model from its
in-distribution performance alone.

\begin{table*}[tp]
\revisedfloat
\centering
\small
\setlength{\tabcolsep}{1.6pt}
\renewcommand{\arraystretch}{1.12}
\caption{\textbf{Tier III components (\%).} Default uses balanced accuracy. Investment grade (IG), letter grade and migration use exact agreement. PD and narrative scores are percentages of their respective point budgets. Bold and underline compare LLMs only. Constant predictions use the observed sample frequencies as descriptive references. Dashes mark inapplicable components. See Appendix~\ref{app:rubric} for denominators and scoring.}
\label{tab:l3_indepth}
\begin{tabular*}{\textwidth}{@{\extracolsep{\fill}}lcccccc@{}}
\toprule
\textbf{Model} & \textbf{Default} & \textbf{IG} & \textbf{Letter grade} & \textbf{Migration} & \textbf{PD} & \textbf{Narrative} \\
\midrule
GPT-5.4 & 82.80 & 72.43 & \underline{33.86} & 40.43 & 10.30 & \textbf{71.10} \\
GPT-5.4-mini & \textbf{89.45} & 38.14 & 17.43 & 18.71 & 4.86 & \underline{69.31} \\
Claude Opus 4.6 & 80.50 & \textbf{75.57} & \textbf{35.71} & 37.00 & 12.43 & 67.63 \\
Claude Sonnet 4.6 & \underline{83.50} & 69.57 & 27.86 & 37.86 & 6.69 & 68.31 \\
Gemini 3.1 Pro & 77.10 & \underline{73.57} & 27.14 & 39.14 & 11.51 & 67.95 \\
Gemini 3 Flash & 79.30 & 72.57 & 29.43 & 38.86 & \textbf{26.56} & 68.29 \\
DeepSeek-V4-Pro & 73.87 & 60.86 & 12.71 & \textbf{41.57} & 7.70 & 65.43 \\
Llama 4 Maverick & 65.95 & 70.57 & 25.14 & \underline{40.86} & 4.48 & 54.83 \\
Qwen3.6-27B & 78.97 & 67.86 & 24.29 & 36.29 & \underline{20.40} & 66.91 \\
Qwen3.5-397B-A17B & 78.96 & 40.29 & 9.71 & 27.14 & 3.76 & 61.77 \\
\midrule
Always non-default & 50.00 & --- & --- & --- & --- & --- \\
Always speculative & --- & 54.71 & --- & --- & --- & --- \\
Always BBB & --- & --- & 27.00 & --- & --- & --- \\
Always stable & --- & --- & --- & 39.57 & --- & --- \\
Always downgrade & --- & --- & --- & 46.14 & --- & --- \\
\bottomrule
\end{tabular*}
\end{table*}

\paragraph{\rev{Tier III: Quantitative judgments and explanations.}}
\label{sec:l3_indepth}
\rev{Default balanced accuracy ranges from $65.95\%$ to $89.45\%$ (Table~\ref{tab:l3_indepth}).} \rev{For nine-category ratings, Claude Opus~4.6 matches 250 of 700 reference grades (35.71\%).} \rev{Predicting BBB, the most common grade, matches 189 (27.00\%).} \rev{This 8.71 percentage point gain measures agreement with the NUS-CRI scale given the supplied features, including the omission of DTD.}

\rev{For migration, DeepSeek-V4-Pro matches 291 transitions (41.57\%).} \rev{Always predicting stability matches 277 (39.57\%), while always predicting a downgrade matches 323 (46.14\%).} \rev{The latter count includes every one of the 200 defaults.} \rev{Among the remaining 500 cases, stability is the most frequent outcome (277 cases).} \rev{The default share thus affects both the baseline and the interpretation of \mbox{the model scores.}}

PD estimates earn at most $26.56\%$ of available rubric points
for agreement with reference PDs. Narrative scores range from
$54.83\%$ to $71.10\%$ of their available points. Each component
assesses a distinct requirement using its own metrics and scoring
criteria. Together, these assessments examine whether a report
provides accurate classifications, numerical estimates consistent
with its ratings, and evidence-based explanations.
The case in Appendix~\ref{app:tier3_case} shows correct default and
rating judgments alongside inflated PD estimates inconsistent
with the predicted rating.

\subsection{\rev{Validation of Tier III}}
\label{sec:validation}

\paragraph{\rev{Do reference PDs discriminate subsequent defaults?}}
\rev{Across the 700 cases, the NUS-CRI 12-month PD has ROC-AUC 0.8775 against realized defaults.} \rev{Its Brier score is 0.2450, above 0.2041 for a constant forecast equal to the sample default fraction.} \rev{The mean reference PD is 2.83\%, whereas the test deliberately includes 28.57\% defaults.} \rev{Appendix~\ref{app:brier} shows how changing the relative weight of default and non-default cases can reverse the Brier comparison.} \rev{The enriched sample supports a ranking diagnostic but cannot establish calibration at market prevalence.}

\paragraph{\rev{How do professional analysts perform?}}
\rev{In a separate 90-case exercise, three professional credit analysts prepared reports from anonymized inputs using the Tier~III template.} \rev{Their scores on the 100-point rubric were 90.60, 92.33, and 91.27 (mean 91.40).} \rev{The highest model mean was 55.57 for Gemini~3 Flash across all 700 cases.} \rev{Because the case sets differ, these means do not give a paired estimate of the performance gap.}

\paragraph{\rev{How closely do judges agree with analysts?}}
\rev{On 500 model reports, GPT-6.1 Sol's narrative scores have a Spearman correlation of 0.744 with professional analysts' scores and a mean absolute error of 2.76 out of 40 points.} \rev{GPT-6.1 Sol scores reports 1.97 points lower on average.} \rev{Appendix~\ref{app:judges} compares both automated judges~with~analysts.}

\section{Related Work}

\paragraph{Financial and Credit Benchmarks.}
FinBen~\citep{xie2024finben} includes credit scoring and financial-distress prediction within a broad financial evaluation suite. FinAR-Bench~\citep{wu2025competentaifundamentalanalysis} evaluates information extraction, indicator calculation, and reasoning in financial statement analysis. FCMBench~\citep{yang2026fcmbenchlargescalefinancialcredit} examines perception and reasoning over documents used in credit applications. V4FinBench~\citep{kostrzewa2026v4finbench} provides over one million company-year records across four economies for multi-horizon distress prediction under severe class imbalance. Its labels use a composite financial-distress criterion, and its evaluation includes transfer to an external dataset. \bench{} complements these resources through TriCredit, which connects prediction of observed defaults, cross-environment evaluation, and analytical credit reporting within the corporate credit framework.

\paragraph{LLMs for Credit Assessment.}
Research on LLMs for credit assessment spans prediction and explanation. CALM investigates instruction-tuned LLMs for credit scoring~\citep{feng2024empoweringmanybiasingfew}. \citet{drinkall-etal-2025-forecasting} compare generative LLMs with traditional models for corporate rating forecasts using fundamental, macroeconomic, and textual information. Other work examines structured debate for non-financial corporate credit analysis~\citep{lee2026structureddebateimprovescorporate} and LLM-generated post-hoc explanations of credit models~\citep{geng2026largelanguagemodelswork}. These studies motivate evaluating quantitative credit judgments and their supporting explanations separately, since performance on one does not establish the quality of the other.

\section{Conclusion}

We introduced \bench{}, a corporate credit benchmark built on TriCredit's three complementary tiers: default prediction, cross-environment evaluation, and analytical report generation. Its domain-informed design links financial evidence to explicit credit questions and evaluation targets. Our experiments show that useful risk ranking can coexist with weak default detection at a fixed threshold, while transfer performance varies across business environments. \rev{In markets with limited local data, several zero-shot LLMs rank risks competitively against source-trained ML.} \rev{The paired intervals include zero for the leading comparisons, and access to target-domain labels substantially improves ML performance on eligible tasks.} \rev{For reports, the best letter-grade prediction exceeds the most frequent grade baseline, while the best migration prediction falls below a constant downgrade forecast on this default-enriched sample.} \rev{Agreement with NUS-CRI estimates and consistency between a model's own PD and rating capture different aspects of report quality.} These findings support evaluating credit models across complementary tasks, with separate checks for quantitative judgments and their supporting explanations. 

\section*{Limitations}
\label{sec:Limitation}

\noindent \textbf{Scope of credit assessment.}
\bench{} evaluates listed firms using supplied financial information.
Future work could extend coverage to private firms and assess evidence
gathering from filings, earnings calls, and news.

\noindent \textbf{Model configurations.}
Our comparisons cover supervised ML and zero- and six-shot LLMs.
\rev{For each Tier~I horizon, we used six examples (three defaults and three non-defaults) without varying their number, selection, or order.}
Evaluating domain-adapted models, retrieval, and tool use would clarify how
additional training and information affect performance across
\mbox{the three tiers.}

\noindent \textbf{Evaluation coverage.}
Threshold-dependent results reflect each sample's default rate.
Natural-prevalence evaluation could extend to more periods and markets.
Tier~III uses model-based PD and rating references and rubric-guided
LLM judging.
\rev{We did not conduct a date ablation to assess the effect of temporal cues in C4 and Tier~III.}
Further expert assessment and calibration against realized
defaults would strengthen evidence of report quality \mbox{and predictive reliability.}

\begingroup
\let\savedbibitem\bibitem
\def\newrefkey{nuscri2023technical}
\renewcommand{\bibitem}[2][]{\par\color{black}\savedbibitem[#1]{#2}%
  \rightskip=0pt plus 3.0em\relax
  \parfillskip=0pt plus .21\columnwidth\relax
  \hyphenpenalty=7500\relax\exhyphenpenalty=9000\relax
  \def\thisrefkey{#2}\ifx\thisrefkey\newrefkey\revisioncolor\fi}
\bibliography{references}
\endgroup
%

\clearpage
\appendix
\setcounter{dbltopnumber}{2}
\setlength{\dbltextfloatsep}{20pt plus 2pt minus 4pt}
\captionsetup{skip=10pt}

\raggedbottom
\makeatletter
\setlength{\@fptop}{0pt}
\setlength{\@dblfptop}{0pt}
\makeatother

\section{Statistics and Analysis}
\label{sec:statistic}

\paragraph{Benchmark Scale.}
Table~\ref{tab:dataset_scale} summarizes the scale and coverage of \bench{} across the three evaluation tiers. Tier~I contains 2,000 training observations and 2,000 test queries for horizon-based default prediction across four horizons: 1, 3, 6, and 12 months. Tier~II contains 79,205 training observations and 400 test queries for scenario-based risk evaluation, covering 3-, 6-, 9-, and 12-month horizons. Tier~III contains 700 test queries for analytical credit assessment
by LLMs, including 200 observations followed by default within
12 months and 500 without default in that window. Overall, the benchmark spans up to 30 economies and 11 BICS industries, with historical data beginning in 1990 and evaluation queries concentrated in 2017--2023, covering the pre-COVID, COVID, and post-COVID regimes.

\begin{table*}[tp]
\revisedfloat
\centering
\caption{\textbf{Dataset scale and coverage.} The unit is a training or test assignment. The two firm columns count distinct firms on the test split and on the union of the training and test splits within each tier. Coverage dates are observation months. Tier~III has no training split. Supplementary natural-rate tests are outside these totals.}
\label{tab:dataset_scale}
\footnotesize
\setlength{\tabcolsep}{1.7pt}
\renewcommand{\arraystretch}{1.15}
\begin{tabular*}{\textwidth}{@{\extracolsep{\fill}}llrrrrllrr@{}}
\toprule
 & & & & & & & & \multicolumn{2}{c}{\textbf{Unique firms}}\\
\cmidrule(l){9-10}
\textbf{Tier} & \textbf{Split} & \textbf{Rows} & \textbf{Econ.} & \textbf{Ind.} & \textbf{Defaults} & \textbf{Period} & \textbf{Horizons (m)} & \textbf{Test} & \textbf{All}\\
\midrule
I & Train & 2,000 & 30 & 11 & --- & 1990-05 to 2016-12 & 1, 3, 6, 12 & & \\
I & Test & 2,000 & 19 & 11 & 1,000 & 2017-01 to 2021-12 & 1, 3, 6, 12 & 1,203 & 3,007\\
\midrule
II & Train & 79,205 & 16 & 11 & --- & 1990-04 to 2025-11 & 3, 6, 9, 12 & & \\
II & Test & 400 & 19 & 11 & 212 & 2017-01 to 2023-12 & 3, 6, 9, 12 & 328 & 19,208\\
\midrule
III & Test & 700 & 26 & 11 & 200 & 2017-01 to 2023-12 & 1, 3, 6, 12 & 678 & 678\\
\bottomrule
\end{tabular*}
\par\smallskip
\begin{minipage}{\linewidth}\footnotesize
Defaults count positive test assignments at each task's horizon, using 12 months for Tier~III. A dash indicates an unreported count. Across tiers, the test splits cover 2,089 distinct firms. Each Tier~II task has five distinct firms. In the task tables, D and N denote default and non-default observations. P1, P2 and P3 denote 2017--2019, 2020--2021 and 2022--2023.
\end{minipage}
\end{table*}

\begin{figure*}[t]
    \centering
    \includegraphics[width=\textwidth]{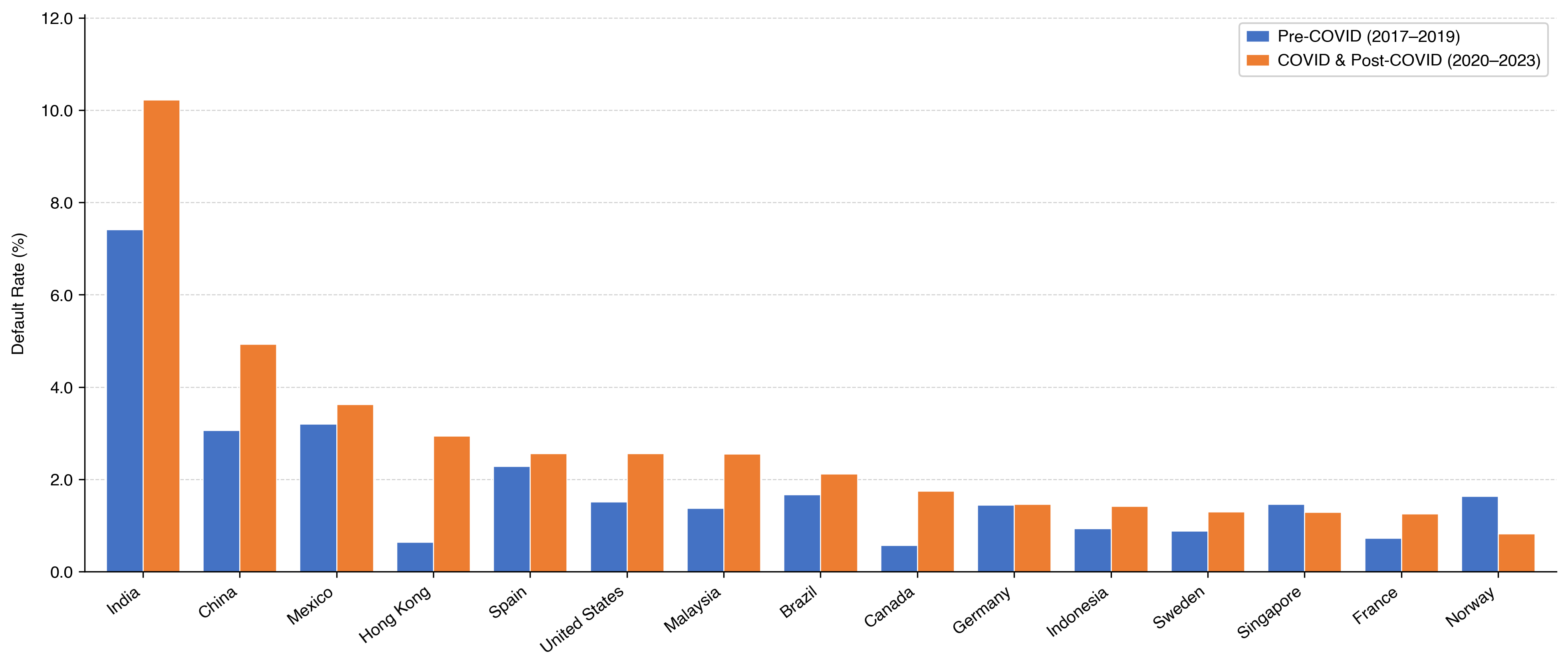}
    \captionsetup{font+=revised}
\caption{%
        \textbf{Default-rate variation across economies and periods.}
        The figure reports default rates for the 15 economies with the highest 2020--2023 default rates,
        comparing the pre-COVID period (2017--2019) with the COVID and post-COVID period (2020--2023).
    }
    \label{fig:econ_default_rate}
\end{figure*}

\paragraph{Default-rate distribution.}
Figure~\ref{fig:econ_default_rate} shows substantial cross-economy and cross-period variation in default rates. Default rates are highly uneven across economies, with India, China, and Mexico exhibiting the highest rates among the top-15 economies shown. The COVID and post-COVID period generally has higher default rates than the pre-COVID period, with especially large increases in India, China, Hong Kong, the United States, Malaysia, and Canada. For example, India's default rate rises from 7.41\% in 2017--2019 to 10.22\% in 2020--2023, while Hong Kong increases from 0.64\% to 2.94\%. \rev{These differences motivate comparison across periods.} \rev{They may also reflect changes in the composition of \mbox{the underlying sample.}}

\begingroup
\revisioncolor
\paragraph{Tier II scenario coverage.}
Tables~\ref{tab:l2_c1_design}--\ref{tab:l2_c5_design} specify the 80 tasks across four transfer scenarios. Each task contains five distinct firms, with either two or three defaults. The 400 test assignments comprise 90 at 3 months, 150 at 6 months, five at 9 months (C4-13), and 155 at 12 months. The test data use C1--C4 throughout. C4 corresponds to C5 in the original run logs. We exclude the family labeled C4 in those logs.

Figure~\ref{fig:tier2_coverage_heatmap} shows all 19 target economies and 11 BICS industries. Targets include the United States, China, Hong Kong, Germany, Japan, Canada, and the United Kingdom as well as Indonesia, Malaysia, Mexico, Thailand, and South Africa. Firms can recur across tasks. For example, the 100 C4 assignments involve 67 firms, compared with 100 distinct firms in C1. Across Tier~II, the 400 assignments correspond to 393 distinct combinations of firm, observation month, and horizon. We retain each assignment when scoring its~transfer~task.

\begin{figure*}[tp]
\revisedfloat
\centering
\begingroup
\footnotesize
\setlength{\tabcolsep}{1.5pt}
\setlength{\fboxsep}{0pt}
\renewcommand{\arraystretch}{1.07}
\definecolor{coverageBlue}{HTML}{134D75}
\newcommand{\coverageCell}[1]{%
  \colorbox{coverageBlue!\the\numexpr 15*#1\relax!white}{%
    \makebox[1.7em][c]{\rule[-2.25pt]{0pt}{9.7pt}%
      \ifnum#1>3\color{white}\else\ifnum#1=0\color{black!60}\fi\fi#1}}}
\begin{subfigure}[t]{.535\textwidth}
\renewcommand{\arraystretch}{1.106}
\vspace{0pt}\centering
\begin{tabular*}{\linewidth}{@{\extracolsep{\fill}}lccccrrr@{}}
\toprule
\textbf{Economy} & \textbf{C1} & \textbf{C2} & \textbf{C3} & \textbf{C4} &
\textbf{Cases} & \textbf{Firms} & \textbf{Defaults} \\
\midrule
Brazil & \coverageCell{0} & \coverageCell{0} & \coverageCell{1} & \coverageCell{0} & 5 & 5 & 3 \\
Canada & \coverageCell{1} & \coverageCell{2} & \coverageCell{1} & \coverageCell{0} & 20 & 18 & 11 \\
China & \coverageCell{3} & \coverageCell{3} & \coverageCell{2} & \coverageCell{0} & 40 & 39 & 24 \\
France & \coverageCell{1} & \coverageCell{1} & \coverageCell{1} & \coverageCell{0} & 15 & 15 & 7 \\
Germany & \coverageCell{2} & \coverageCell{1} & \coverageCell{1} & \coverageCell{0} & 20 & 14 & 12 \\
Hong Kong & \coverageCell{2} & \coverageCell{2} & \coverageCell{2} & \coverageCell{0} & 30 & 30 & 16 \\
India & \coverageCell{1} & \coverageCell{2} & \coverageCell{1} & \coverageCell{0} & 20 & 20 & 12 \\
Indonesia & \coverageCell{0} & \coverageCell{1} & \coverageCell{1} & \coverageCell{6} & 40 & 26 & 23 \\
Italy & \coverageCell{1} & \coverageCell{0} & \coverageCell{0} & \coverageCell{0} & 5 & 5 & 2 \\
Japan & \coverageCell{1} & \coverageCell{1} & \coverageCell{2} & \coverageCell{0} & 20 & 14 & 8 \\
Malaysia & \coverageCell{0} & \coverageCell{1} & \coverageCell{1} & \coverageCell{5} & 35 & 28 & 20 \\
Mexico & \coverageCell{0} & \coverageCell{1} & \coverageCell{1} & \coverageCell{4} & 30 & 16 & 12 \\
Singapore & \coverageCell{2} & \coverageCell{0} & \coverageCell{1} & \coverageCell{0} & 15 & 13 & 9 \\
South Africa & \coverageCell{0} & \coverageCell{0} & \coverageCell{0} & \coverageCell{1} & 5 & 5 & 2 \\
South Korea & \coverageCell{0} & \coverageCell{0} & \coverageCell{1} & \coverageCell{0} & 5 & 5 & 3 \\
Spain & \coverageCell{1} & \coverageCell{0} & \coverageCell{0} & \coverageCell{0} & 5 & 5 & 2 \\
Thailand & \coverageCell{0} & \coverageCell{0} & \coverageCell{1} & \coverageCell{4} & 25 & 19 & 11 \\
United Kingdom & \coverageCell{1} & \coverageCell{1} & \coverageCell{1} & \coverageCell{0} & 15 & 11 & 6 \\
United States & \coverageCell{4} & \coverageCell{4} & \coverageCell{2} & \coverageCell{0} & 50 & 40 & 29 \\
\midrule
\textbf{All} & 20 & 20 & 20 & 20 & 400 & 328 & 212 \\
\bottomrule
\end{tabular*}
\caption{Target economies.}
\label{fig:tier2_country_coverage}
\end{subfigure}\hfill
\begin{subfigure}[t]{.425\textwidth}
\vspace{0pt}\centering
\begin{tabular*}{\linewidth}{@{\extracolsep{\fill}}lcccc@{}}
\toprule
\textbf{Industry} & \textbf{C1} & \textbf{C2} & \textbf{C3} & \textbf{C4} \\
\midrule
Communications & \coverageCell{2} & \coverageCell{2} & \coverageCell{1} & \coverageCell{0} \\
Consumer Discretionary & \coverageCell{2} & \coverageCell{3} & \coverageCell{6} & \coverageCell{1} \\
Consumer Staples & \coverageCell{1} & \coverageCell{1} & \coverageCell{1} & \coverageCell{0} \\
Energy & \coverageCell{3} & \coverageCell{1} & \coverageCell{5} & \coverageCell{0} \\
Financials & \coverageCell{2} & \coverageCell{2} & \coverageCell{2} & \coverageCell{4} \\
Health Care & \coverageCell{1} & \coverageCell{4} & \coverageCell{0} & \coverageCell{0} \\
Industrials & \coverageCell{3} & \coverageCell{2} & \coverageCell{3} & \coverageCell{6} \\
Materials & \coverageCell{2} & \coverageCell{2} & \coverageCell{1} & \coverageCell{5} \\
Real Estate & \coverageCell{1} & \coverageCell{3} & \coverageCell{1} & \coverageCell{3} \\
Technology & \coverageCell{2} & \coverageCell{0} & \coverageCell{0} & \coverageCell{1} \\
Utilities & \coverageCell{1} & \coverageCell{0} & \coverageCell{0} & \coverageCell{0} \\
\midrule
\textbf{All} & 20 & 20 & 20 & 20 \\
\bottomrule
\end{tabular*}
\par\vspace{1.1em}
\begin{tabular*}{\linewidth}{@{\extracolsep{\fill}}lrrr@{}}
\toprule
\textbf{Scenario} & \textbf{Cases} & \textbf{Firms} & \textbf{Defaults} \\
\midrule
C1 Cross-economy & 100 & 100 & 51 \\
C2 Cross-regime & 100 & 98 & 56 \\
C3 Cross-industry & 100 & 98 & 54 \\
C4 Low-resource & 100 & 67 & 51 \\
\midrule
\textbf{All} & 400 & 328 & 212 \\
\bottomrule
\end{tabular*}
\caption{Target industries and scenario totals.}
\label{fig:tier2_sector_coverage}
\end{subfigure}
\endgroup
\caption{\textbf{Tier II scenario coverage.}
The C1--C4 columns count tasks, with darker shading indicating more tasks. Cases are test assignments, defaults are positive labels, and firms are counted once per row. A firm can appear in multiple scenarios, so the overall count is smaller than the sum across scenarios.}
\label{fig:tier2_coverage_heatmap}
\end{figure*}
\par\endgroup

\section{Default Event Definition}
\label{app:default_definition}

A default event refers to any of the following:
\begin{itemize}
  \item Bankruptcy filing, receivership, administration, liquidation, or any other legal impediment to the timely settlement of interest \mbox{and/or principal payments.}
  \item A missed or delayed payment of interest and/or principal, excluding delayed payments made within a grace period.
  \item Debt restructuring or distressed exchange, where debt holders are offered a new security or package of securities that results in a diminished financial obligation.
\end{itemize}

Table~\ref{tab:default_dfn} lists the precise sub-categories of default corporate actions used in the benchmark.

\begin{table*}[tp]
  \centering
  \caption{Exits classified as ``Defaults.''}
  \label{tab:default_dfn}
  \footnotesize\revisioncolor
  \setlength{\tabcolsep}{4pt}
  \renewcommand{\arraystretch}{1.1}
  \begin{tabular*}{\textwidth}{@{\extracolsep{\fill}}ll@{}}
    \toprule
    \multicolumn{2}{c}{\textbf{Default}} \\
    \midrule
    \textbf{Action Type} & \textbf{Subcategory} \\
    \midrule
    Bankruptcy filing & \parbox[t]{0.755\textwidth}{Administration, Arrangement, Canadian Companies' Creditors Arrangement Act (CCAA), Chapter 7/11/15 (United States bankruptcy code), Conservatorship, Insolvency, Japanese Corporate Reorganization Law (CRL), Judicial management, Liquidation, Pre-negotiation Chapter 11, Protection, Receivership, Rehabilitation, Rehabilitation (Thailand 1997), Reorganization, Restructuring, Section 304, Supreme Court declaration, Winding up, Work out, Sued by creditor, Petition withdrawn} \\[6pt]
    Delisting & \parbox[t]{0.755\textwidth}{Followed by bankruptcy} \\[6pt]
    Default corporate action & \parbox[t]{0.755\textwidth}{Bankruptcy, Coupon \& principal payment, Coupon payment only, Debt restructuring, Interest payment, Loan payment, Principal payment, Alternative Dispute Resolution (ADR, Japan only), Declared sick (India only), Regulatory action (Taiwan only), Financial difficulty and shutdown (Taiwan only), Buyback option} \\
    \bottomrule
  \end{tabular*}
\end{table*}

\begin{table*}[t]
  \centering
  \caption{\textbf{Tier II Scenario 1: Cross-Economy Transfer.}}
  \label{tab:l2_c1_design}
  \footnotesize\revisioncolor
  \setlength{\tabcolsep}{3pt}
  \renewcommand{\arraystretch}{1.08}
  \begin{tabular*}{\textwidth}{@{\extracolsep{\fill}}llllccc@{}}
    \toprule
    \textbf{ID} & \textbf{Train Econ.} & \textbf{Test Econ.} & \textbf{Industry} & \textbf{Test Period} & \textbf{Hor.} & \textbf{Mix} \\
    \midrule
    C1-01 & United States & China & Technology & P1 & 6m & 3D / 2N \\
    C1-02 & United States & Germany & Consumer Discretionary & P2 & 12m & 3D / 2N \\
    C1-03 & United States & United Kingdom & Energy & P2 & 6m & 2D / 3N \\
    C1-04 & United States & Singapore & Industrials & P3 & 12m & 3D / 2N \\
    C1-05 & United States & Canada & Technology & P1 & 3m & 2D / 3N \\
    C1-06 & Japan & United States & Industrials & P2 & 6m & 2D / 3N \\
    C1-07 & Japan & China & Real Estate & P3 & 12m & 3D / 2N \\
    C1-08 & Germany & France & Materials & P1 & 6m & 2D / 3N \\
    C1-09 & Germany & Italy & Industrials & P1 & 12m & 2D / 3N \\
    C1-10 & United Kingdom & Hong Kong & Consumer Staples & P3 & 6m & 2D / 3N \\
    C1-11 & United Kingdom & United States & Materials & P2 & 3m & 3D / 2N \\
    C1-12 & France & Spain & Health Care & P1 & 6m & 2D / 3N \\
    C1-13 & Canada & United States & Financials & P3 & 12m & 3D / 2N \\
    C1-14 & Hong Kong & Singapore & Energy & P1 & 6m & 3D / 2N \\
    C1-15 & China & Hong Kong & Financials & P2 & 12m & 2D / 3N \\
    C1-16 & China & India & Utilities & P2 & 6m & 3D / 2N \\
    C1-17 & India & China & Communications & P3 & 12m & 3D / 2N \\
    C1-18 & Brazil & United States & Communications & P2 & 6m & 3D / 2N \\
    C1-19 & Brazil & Germany & Energy & P1 & 3m & 3D / 2N \\
    C1-20 & Singapore & Japan & Consumer Discretionary & P2 & 12m & 2D / 3N \\
    \bottomrule
  \end{tabular*}
\end{table*}

\begin{table*}[t]
  \centering
  \caption{\textbf{Tier II Scenario 2: Cross-Regime Transfer.}}
  \label{tab:l2_c2_design}
  \footnotesize\revisioncolor
  \setlength{\tabcolsep}{3pt}
  \renewcommand{\arraystretch}{1.08}
  \begin{tabular*}{\textwidth}{@{\extracolsep{\fill}}lllcccc@{}}
    \toprule
    \textbf{ID} & \textbf{Economy} & \textbf{Industry} & \textbf{Train Period} & \textbf{Test Period} & \textbf{Hor.} & \textbf{Mix} \\
    \midrule
    C2-01 & United States & Materials & P1 & P2 & 6m & 3D / 2N \\
    C2-02 & United States & Materials & P1 & P2 & 12m & 3D / 2N \\
    C2-03 & Japan & Consumer Discretionary & P1 & P2 & 3m & 2D / 3N \\
    C2-04 & United States & Financials & P2 & P3 & 6m & 3D / 2N \\
    C2-05 & Germany & Consumer Discretionary & P1 & P2 & 12m & 3D / 2N \\
    C2-06 & United Kingdom & Energy & P1 & P2 & 6m & 2D / 3N \\
    C2-07 & Hong Kong & Real Estate & P2 & P3 & 12m & 3D / 2N \\
    C2-08 & Hong Kong & Real Estate & P1 & P2 & 3m & 3D / 2N \\
    C2-09 & China & Industrials & P1 & P2 & 6m & 3D / 2N \\
    C2-10 & China & Real Estate & P2 & P3 & 12m & 3D / 2N \\
    C2-11 & India & Financials & P1 & P2 & 6m & 3D / 2N \\
    C2-12 & India & Health Care & P1 & P3 & 3m & 3D / 2N \\
    C2-13 & Indonesia & Industrials & P1 & P3 & 12m & 3D / 2N \\
    C2-14 & Mexico & Communications & P1 & P2 & 6m & 2D / 3N \\
    C2-15 & Malaysia & Consumer Discretionary & P1 & P3 & 12m & 3D / 2N \\
    C2-16 & China & Health Care & P1 & P3 & 3m & 3D / 2N \\
    C2-17 & Canada & Consumer Staples & P1 & P2 & 12m & 3D / 2N \\
    C2-18 & United States & Health Care & P1 & P3 & 3m & 3D / 2N \\
    C2-19 & France & Communications & P1 & P2 & 6m & 2D / 3N \\
    C2-20 & Canada & Health Care & P2 & P3 & 3m & 3D / 2N \\
    \bottomrule
  \end{tabular*}
\end{table*}

\begin{table*}[t]
  \centering
  \caption{\textbf{Tier II Scenario 3: Cross-Industry Transfer.}}
  \label{tab:l2_c3_design}
  \footnotesize\revisioncolor
  \setlength{\tabcolsep}{3pt}
  \renewcommand{\arraystretch}{1.08}
  \begin{tabular*}{\textwidth}{@{\extracolsep{\fill}}llllccc@{}}
    \toprule
    \textbf{ID} & \textbf{Economy} & \textbf{Train Ind.} & \textbf{Test Ind.} & \textbf{Test Period} & \textbf{Hor.} & \textbf{Mix} \\
    \midrule
    C3-01 & United States & Technology & Financials & P1 & 6m & 3D / 2N \\
    C3-02 & United States & Energy & Materials & P2 & 12m & 3D / 2N \\
    C3-03 & Japan & Industrials & Consumer Discretionary & P2 & 6m & 2D / 3N \\
    C3-04 & Japan & Consumer Staples & Consumer Discretionary & P2 & 3m & 2D / 3N \\
    C3-05 & Germany & Industrials & Energy & P1 & 12m & 3D / 2N \\
    C3-06 & United Kingdom & Financials & Energy & P2 & 6m & 2D / 3N \\
    C3-07 & Singapore & Real Estate & Energy & P1 & 12m & 3D / 2N \\
    C3-08 & Hong Kong & Materials & Energy & P1 & 6m & 3D / 2N \\
    C3-09 & China & Materials & Industrials & P1 & 3m & 3D / 2N \\
    C3-10 & China & Real Estate & Financials & P2 & 12m & 3D / 2N \\
    C3-11 & India & Technology & Consumer Discretionary & P3 & 6m & 3D / 2N \\
    C3-12 & Brazil & Energy & Consumer Discretionary & P3 & 12m & 3D / 2N \\
    C3-13 & Indonesia & Consumer Staples & Real Estate & P2 & 3m & 2D / 3N \\
    C3-14 & Mexico & Industrials & Communications & P1 & 6m & 2D / 3N \\
    C3-15 & Malaysia & Technology & Consumer Discretionary & P3 & 12m & 3D / 2N \\
    C3-16 & Thailand & Consumer Staples & Industrials & P2 & 3m & 2D / 3N \\
    C3-17 & Hong Kong & Materials & Consumer Discretionary & P2 & 6m & 3D / 2N \\
    C3-18 & France & Health Care & Energy & P1 & 12m & 3D / 2N \\
    C3-19 & Canada & Energy & Consumer Staples & P2 & 6m & 3D / 2N \\
    C3-20 & South Korea & Technology & Industrials & P1 & 3m & 3D / 2N \\
    \bottomrule
  \end{tabular*}
\end{table*}

\begin{table*}[t]
  \centering
  \caption{\textbf{Tier II Scenario 4: Low-Resource Economy Transfer.}}
  \label{tab:l2_c5_design}
  \footnotesize\revisioncolor
  \setlength{\tabcolsep}{3pt}
  \renewcommand{\arraystretch}{1.08}
  \begin{tabular*}{\textwidth}{@{\extracolsep{\fill}}llllccc@{}}
    \toprule
    \textbf{ID} & \textbf{Train Econ.} & \textbf{Test Econ.} & \textbf{Industry} & \textbf{Test Period} & \textbf{Hor.} & \textbf{Mix} \\
    \midrule
    C4-01 & United States & Thailand & Real Estate & P1--P3 & 12m & 2D / 3N \\
    C4-02 & China & Indonesia & Consumer Discretionary & P1--P3 & 6m & 3D / 2N \\
    C4-03 & United States & Indonesia & Industrials & P1--P3 & 6m & 3D / 2N \\
    C4-04 & United States & Malaysia & Technology & P1--P3 & 12m & 2D / 3N \\
    C4-05 & United States & Mexico & Financials & P1--P3 & 6m & 2D / 3N \\
    C4-06 & United States & South Africa & Industrials & P1--P3 & 12m & 2D / 3N \\
    C4-07 & United States & Thailand & Materials & P1--P3 & 3m & 3D / 2N \\
    C4-08 & Japan & Malaysia & Materials & P1--P3 & 6m & 3D / 2N \\
    C4-09 & Japan & Thailand & Real Estate & P1--P3 & 12m & 2D / 3N \\
    C4-10 & Japan & Indonesia & Materials & P1--P3 & 6m & 3D / 2N \\
    C4-11 & Germany & Malaysia & Materials & P1--P3 & 12m & 3D / 2N \\
    C4-12 & Germany & Mexico & Financials & P1--P3 & 3m & 2D / 3N \\
    C4-13 & United Kingdom & Mexico & Financials & P1--P3 & 9m$^{\dagger}$ & 2D / 3N \\
    C4-14 & United Kingdom & Malaysia & Industrials & P1--P3 & 6m & 3D / 2N \\
    C4-15 & France & Indonesia & Industrials & P1--P3 & 3m & 3D / 2N \\
    C4-16 & Canada & Indonesia & Materials & P1--P3 & 12m & 3D / 2N \\
    C4-17 & China & Thailand & Industrials & P1--P3 & 3m & 2D / 3N \\
    C4-18 & Singapore & Malaysia & Real Estate & P1--P3 & 12m & 3D / 2N \\
    C4-19 & China & Indonesia & Industrials & P1--P3 & 12m & 3D / 2N \\
    C4-20 & India & Mexico & Financials & P1--P3 & 12m & 2D / 3N \\
    \bottomrule
  \end{tabular*}
  \par\smallskip
  \begin{minipage}{\textwidth}
    \footnotesize
    $^{\dagger}$C4-13 (five test cases) was evaluated at 9 months rather than the planned 12 months. Results are reported as evaluated.
  \end{minipage}
\end{table*}

\section{\rev{Tier III Reference Keyword Dictionaries}}
\label{app:keyword_dictionary}
For Tier~III contextual evaluation, we construct two keyword dictionaries to assess whether model-generated analyses capture relevant industry and macroeconomic mechanisms. The industry dictionary summarizes common credit-risk channels within each BICS industry, such as commodity-price exposure for Energy, funding stability for Financials, and interest-rate sensitivity for Real Estate and Utilities. The macro-regime dictionary summarizes period-specific credit conditions for the pre-COVID, COVID, and post-COVID regimes. These dictionaries are used as structured references for evaluating industry- and macro-level reasoning, and are reported in Tables~\ref{tab:industry_keywords}~and~\ref{tab:macro_regime_keywords}.

\begin{table*}[t]
  \centering
  \caption{\textbf{Industry-level credit-risk keyword dictionary.} Keywords are shared across firms within the same BICS industry and used as structured targets for Tier~III contextual reasoning evaluation.}
  \label{tab:industry_keywords}
  \footnotesize\revisioncolor
  \setlength{\tabcolsep}{3.5pt}
  \renewcommand{\arraystretch}{1.12}
  \begin{tabular*}{\textwidth}{@{\extracolsep{\fill}}l>{\raggedright\arraybackslash}p{0.765\textwidth}@{}}
    \toprule
    \textbf{Industry} & \textbf{Industry mechanism keywords} \\
    \midrule
    Communications & subscription revenue; advertising demand; network/content capex; competitive pressure; scale economies; churn; spectrum/infrastructure investment \\
    Consumer Discretionary & consumer spending; discretionary demand; demand cyclicality; margin pressure; pricing power; inventory risk; consumer confidence \\
    Consumer Staples & defensive demand; stable cash flow; pricing power; input-cost inflation; working capital; lower cyclicality; volume resilience \\
    Energy & oil/gas prices; commodity-price exposure; capex intensity; reserve/project risk; cash-flow volatility; cyclicality; energy transition risk \\
    Financials & funding stability; liquidity buffers; capital adequacy; asset quality; net interest margin; regulation; confidence/deposit risk; credit cycle \\
    Health Care & regulation; reimbursement; R\&D/pipeline; patent risk; demand resilience; payer pressure; margin stability; product approval risk \\
    Industrials & cyclical demand; operating leverage; capex intensity; supply chain; working capital; order backlog; fixed-cost absorption \\
    Materials & commodity prices; input costs; global demand; cyclical volumes; energy costs; capex intensity; margin volatility \\
    Real Estate & asset values; property cycle; occupancy; rental income; leverage; refinancing risk; interest-rate sensitivity; funding cost \\
    Technology & R\&D; intangible assets; growth investment; innovation cycle; cash burn; funding/liquidity needs; competitive disruption; scalability \\
    Utilities & regulated revenue; stable cash flow; high leverage tolerance; capex intensity; interest-rate sensitivity; tariff/pass-through; regulatory returns \\
    \bottomrule
  \end{tabular*}
\end{table*}

\begin{table*}[t]
  \centering
  \caption{\textbf{Macroeconomic-regime keyword dictionary.} Keywords are shared across observations within the same evaluation period and used as structured targets for Tier~III macroeconomic reasoning evaluation.}
  \label{tab:macro_regime_keywords}
  \footnotesize\revisioncolor
  \setlength{\tabcolsep}{3.5pt}
  \renewcommand{\arraystretch}{1.12}
  \begin{tabular*}{\textwidth}{@{\extracolsep{\fill}}ll>{\raggedright\arraybackslash}p{0.64\textwidth}@{}}
    \toprule
    \textbf{Period} & \textbf{Macroeconomic regime} & \textbf{Macro keywords} \\
    \midrule
    P1 & Pre-COVID (2017--2019) & stable macro; normal conditions; benign macro; pre-COVID baseline; macro secondary; firm-level evidence dominates; industry-level evidence dominates; steady demand; no major macro shock \\
    P2 & COVID (2020--2021) & COVID; pandemic; lockdown; mobility restriction; demand shock; GDP contraction; recession; unemployment; labor-market stress; policy support; fiscal stimulus; monetary easing; liquidity support; recovery uncertainty \\
    P3 & Post-COVID (2022--2023) & inflation; CPI; interest rates; 3-month rate; monetary tightening; rate hikes; higher funding cost; refinancing cost; debt service; credit tightening; tighter financial conditions; margin pressure \\
    \bottomrule
  \end{tabular*}
\end{table*}

\section{Baselines}
\label{app:baselines}
To systematically assess the efficacy of \bench{} in corporate
credit risk prediction and reasoning, we evaluate baselines spanning
traditional machine learning and frontier generative models. These
include five established ML methods representing linear, bagged-tree,
and gradient-boosted architectures: Logistic Regression, Random Forest,
XGBoost, LightGBM, and CatBoost; six proprietary LLMs: GPT-5.4,
GPT-5.4-mini, Claude Opus~4.6, Claude Sonnet~4.6, Gemini~3.1 Pro,
and Gemini~3 Flash; and four open-weight LLMs: DeepSeek-V4-Pro,
Llama~4 Maverick, Qwen3.6-27B, and Qwen3.5-397B-A17B.
A brief technical introduction to each baseline \mbox{is provided below:}

\paragraph{Machine Learning Baselines.}
Logistic Regression (LR)~\citep{cox1958regression} is employed as a
classical, interpretable linear baseline. It models the probability
of default using a logistic function of the weighted input features.
Its linear decision function provides a reference for assessing
whether more flexible models capture \mbox{additional credit-risk signals.}

Random Forest (RF)~\citep{breiman2001random} is an ensemble learning
method based on bagging. It constructs multiple decision trees during
training and averages their predictions to reduce variance. RF is
included to evaluate non-gradient-based ensembles on firm-level
financial variables, including nonlinear relationships and interactions
among~credit-risk~factors.

XGBoost~\citep{chen2016xgboost} is a scalable gradient tree boosting
system. It uses second-order information in the loss function and a
regularized objective to control model complexity. In this study,
it provides a numerical baseline for learning nonlinear default-risk
relationships \mbox{from structured financial inputs.}

LightGBM~\citep{ke2017lightgbm} is an efficient gradient-boosted
decision-tree framework using histogram-based learning and leaf-wise
tree growth. We control model complexity through the number of leaves
and minimum leaf size, and evaluate its ability to extract credit-risk
signals across economies and macroeconomic regimes.

CatBoost~\citep{prokhorenkova2018catboost} provides an additional
gradient-boosted tree baseline with symmetric trees and regularized
leaf estimates. It uses the same numerical and encoded categorical
inputs as the other baselines, enabling comparison across different
boosting implementations under a common evaluation protocol.

\paragraph{Large Language Model Baselines.}
The proprietary models are GPT-5.4 and GPT-5.4-mini from
OpenAI~\citep{openai2026gpt5.4,openai2026gpt5.4mini}; Claude Opus~4.6
and Claude Sonnet~4.6 from
Anthropic~\citep{anthropic2026claudeopus4.6,anthropic2026claudesonnet4.6};
and Gemini~3.1 Pro and Gemini~3 Flash from
Google DeepMind~\citep{google2026gemini3.1pro,google2026gemini3flash}.

The open-weight models are DeepSeek-V4-Pro~\citep{deepseekv4_2026},
Llama~4 Maverick~\citep{meta2025llama4maverick},
Qwen3.6-27B~\citep{qwen36_27b}, and
Qwen3.5-397B-A17B~\citep{qwen3.5}.
Prompt construction, decoding settings, and recorded resource usage
are \mbox{detailed in Appendix~\ref{app:implementation}.}

\begin{table*}[t]
\revisedfloat
\centering
\caption{\textbf{Provider documentation on temporal coverage.}
The knowledge column uses the provider's terminology, including
Anthropic's reliable knowledge cutoff. Training refers to an explicit
training or pretraining data cutoff. Google gives the Flash date in
its prompting guidance. A dash means we could not verify a date for
that model and category in the linked documentation.}
\label{tab:cutoffs}
\footnotesize
\renewcommand{\arraystretch}{1.1}
\begin{tabular*}{\textwidth}{@{\extracolsep{\fill}}llll@{}}
\toprule
\textbf{Model} & \textbf{Knowledge} & \textbf{Training} & \textbf{Documentation} \\
\midrule
GPT-5.4 & 31 Aug 2025 & --- & \href{https://developers.openai.com/api/docs/models/gpt-5.4}{OpenAI model page} \\
GPT-5.4-mini & 31 Aug 2025 & --- & \href{https://developers.openai.com/api/docs/models/gpt-5.4-mini}{OpenAI model page} \\
Claude Opus 4.6 & May 2025 & Aug 2025 & \href{https://platform.claude.com/docs/en/models/opus-4-6/overview}{Anthropic specifications} \\
Claude Sonnet 4.6 & Aug 2025 & Jan 2026 & \href{https://platform.claude.com/docs/en/models/sonnet-4-6/overview}{Anthropic specifications} \\
Gemini 3.1 Pro & --- & --- & \href{https://deepmind.google/models/model-cards/gemini-3-1-pro/}{Google DeepMind model card} \\
Gemini 3 Flash & Jan 2025 & --- & \href{https://docs.cloud.google.com/gemini/platform/models/start/get-started-with-gemini-3}{Google Cloud guide} \\
\midrule
DeepSeek-V4-Pro & --- & --- & \href{https://huggingface.co/deepseek-ai/DeepSeek-V4-Pro}{DeepSeek model card} \\
Llama 4 Maverick & Aug 2024 & Aug 2024 & \href{https://huggingface.co/meta-llama/Llama-4-Maverick-17B-128E-Instruct}{Meta model card} \\
Qwen3.6-27B & --- & --- & \href{https://huggingface.co/Qwen/Qwen3.6-27B}{Qwen model card} \\
Qwen3.5-397B-A17B & --- & --- & \href{https://huggingface.co/Qwen/Qwen3.5-397B-A17B}{Qwen model card} \\
\bottomrule
\end{tabular*}
\end{table*}

\rev{The documented knowledge cutoffs in Table~\ref{tab:cutoffs} all fall after the final observation year.} \rev{They indicate possible exposure to later events.} \rev{They cannot establish whether any particular issuer or outcome appeared in pretraining.}

\section{Evaluation Protocol}
\label{app:eval_protocol}

\paragraph{Table reporting conventions.}
\rev{In Tables~\ref{tab:main_results}--\ref{tab:l3_indepth}, bold and underline mark the highest and second-highest distinct values in each metric column.} \rev{Table~\ref{tab:l1_by_horizon} compares ML models and LLMs separately, and Table~\ref{tab:l3_indepth} highlights LLMs only.} \rev{Tier~I highlights in Table~\ref{tab:main_results} use unrounded means.} \rev{Other main-table highlights use displayed precision, with ties marked equally.} \rev{ML results average three seeds.} \rev{Dashes indicate tasks or components that do not apply.}

\subsection{Tier~I and Tier~II Metrics}

Tiers~I and~II evaluate binary default prediction using ROC-AUC,
Recall, Precision, F1, and Accuracy. For the latter four, we use
a common reference threshold of $\tau=0.5$ in the main results,
without tuning it on test labels, and set
$\widehat{y}=\mathbf{1}[p\geq\tau]$.
Recall, Precision, and F1 refer to the default class.
Threshold sensitivity for the balanced and natural-rate Tier~I tests
is reported in Appendices~\ref{app:l1_threshold} and~\ref{app:l1_natural},
respectively.

Tier~I averages the four horizon-specific results with equal weight.
For ML, summaries are computed separately for each training seed and then averaged.
Tier~II uses task-level macro-averaging for both ML and LLMs.
Each metric is computed separately within each task and averaged
equally within a scenario. The overall score averages the four
scenario scores equally. If $\mathcal{T}_{c,M}$ is the set of tasks
in scenario $c$ for which metric $M$ is defined, then
\begin{equation}
M_c = \frac{1}{|\mathcal{T}_{c,M}|}\sum_{t\in\mathcal{T}_{c,M}} M_{c,t},
\qquad
M_{\mathrm{II}} = \frac{1}{4}\sum_{c=1}^{4} M_c.
\end{equation}
For ML, this procedure is applied to each training seed and the results
are averaged over three seeds. Predictions are not pooled across tasks.
Both model families assign zero to task-level Precision, Recall, or F1
when the corresponding denominator is zero. In particular, tasks with
no predicted defaults contribute zero precision and remain in the
\mbox{20-task classification averages.}

LLM evaluation retains outputs with a successful parse and a finite
probability in $[0,1]$, excluding invalid responses from metric calculations.
If a task has only one class among its valid responses, its AUC is
undefined and is omitted only from that scenario's AUC average.
This affects Llama~4 Maverick on C2-09, C3-15, and C4-15; its C2--C4
AUCs each average 19 tasks. All other LLM scenario AUCs average 20 tasks.
Overall AUC still weights the four scenarios equally.

\paragraph{Tier II output coverage.}
\label{app:tier2_overall}
Across the ten LLMs, 3,932 of 4,000 responses yield valid probabilities.
DeepSeek-V4-Pro has 375 valid outputs out of 400, and Llama~4 Maverick
has 357; the other eight models have all 400 valid outputs.
All 80 tasks contribute AUC for each model except Llama, for which
77 tasks contribute under the exclusions above. Metrics describe valid
outputs, while these counts separately \mbox{report prediction coverage.}

\subsection{\rev{Sampling uncertainty}}
\label{app:resampling}
\rev{We draw 10,000 bootstrap samples with replacement within each outcome class of each horizon (Tier~I) or task (Tier~II).} \rev{A five-firm task contains two defaults and three controls, or the reverse.} \rev{Stratification keeps both classes present and the task mix fixed.} \rev{We recompute the same macro-averages as in the main evaluation.} \rev{For a paired difference the two methods \mbox{receive identical draws.}}

\rev{Across models, the widths of the 95\% intervals for overall Tier~I ROC-AUC range from 0.0347 to 0.0441 for ML and 0.0375 to 0.0427 for LLMs.} \rev{For Tier~II the ranges are 0.0813--0.0876 and 0.0695--0.0859, respectively.} \rev{These are widths of individual intervals.} \rev{We use paired differences for comparisons between models, as reported in \mbox{Sections~\ref{sec:main_results} and~\ref{sec:analysis}.}}

\rev{This procedure conditions on fitted models, selected tasks, and class counts.} \rev{It does not resample whole firms across tasks, matched pairs across horizons, or the environments themselves.} \rev{The intervals therefore describe variation in the sampled cases under this design.} \rev{They do not cover every source of uncertainty in a new market.}

\subsection{Tier~III Rubric}
\label{app:rubric}
 
\rev{Tier~III evaluates credit reporting on nine criteria worth 100 points in total.} \rev{The six structured outputs carry ten points each.} \rev{Of the three narrative criteria, risk-driver analysis receives twenty points because it requires identifying several signals, assigning their directions, and weighing them against one another.} \rev{Industry and macroeconomic interpretation each carry ten points.} \rev{A score of 100 requires full credit on all criteria with \mbox{no formatting cap.}}

Table~\ref{tab:main_results} reports the overall score out of 100 across
700 cases, including 200 defaults. In Table~\ref{tab:l3_indepth}, default
balanced accuracy excludes missing binary predictions; narrative scores
average the 40-point component over nonempty reports. The other displayed
components average all 700 cases. Ratings and migration use exact-match
accuracy; PD and narrative scores are expressed as percentages of their
available rubric points. The total additionally includes PD--rating
consistency and the \mbox{formatting caps below.}

\paragraph{Narrative score (40 points).}
The narrative component is scored using an LLM-as-judge framework. \rev{The judge model (GPT-6.1 Sol, reasoning effort low, max output tokens 4096) receives the generated report, the original case input, and hidden reference annotations including identified risk drivers, industry keyword anchors, and macroeconomic keyword anchors.} Scoring \mbox{covers three dimensions:}
 
\textit{Risk driver reasoning} (20 points) evaluates whether the model correctly identifies and distinguishes positive and negative credit signals across six financial dimensions: profitability, leverage, liquidity, size, valuation, and volatility. The judge further assesses whether the model identifies dominant adverse drivers and incorporates countervailing evidence with financially coherent explanations. Reports that fail to distinguish positive from negative signals are capped at 9 points; those that list signals without identifying the dominant adverse driver are capped at 12 points.
 
\textit{Industry adjustment} (10 points) evaluates whether the model links industry characteristics to specific financial drivers and discusses whether identified signals are more concerning, less concerning, or typical within the industry. Reports without an explicit directional judgment are capped at 6 points.
 
\textit{Macro adjustment} (10 points) evaluates whether the model selects the most relevant macroeconomic variables and explains their transmission channels into credit risk. Reports that mention macroeconomic variables without explaining mechanisms are capped at 5 points.
 
Industry and macroeconomic keyword anchors serve as semantic guidance for the judge rather than strict lexical matching criteria.
 
\paragraph{Structured output score (60 points).}
The structured output component consists of six rule-based evaluation tasks, each worth 10 points.
 
\textit{Default event} (10 points) is scored using batch-level balanced accuracy rather than standard accuracy, defined as the mean of default recall and non-default recall. This prevents inflated scores from trivial all-negative predictions \mbox{under class imbalance.}
 
\textit{Binary rating} (10 points) evaluates the Investment Grade versus Speculative Grade classification using exact match.
 
\textit{Detailed rating} (10 points) evaluates the 9-class rating (AAA through C) using exact match. Notch distance is recorded as a diagnostic but does not contribute to the score.
 
\rev{\textit{Rating migration} (10 points) evaluates Upgrade, Stable,
or Downgrade predictions using exact match against reference labels
derived from one-year rating transitions.} A default within the
12-month window is assigned a Default endpoint and a Downgrade
transition; PD reference values remain those at the observation date.

\rev{\textit{PD term structure} (10 points) measures agreement with reference PDs at 1, 3, 6, and 12~months.} Predicted probabilities must satisfy validity and approximate monotonicity constraints. \rev{Each horizon contributes up to 2.5 points based on the $\log_{10}$ distance between the predicted and reference PDs: full marks if the distance is at most 0.4, partial credit of 1 point if at most 0.8, and zero otherwise.}
 
\textit{PD-rating consistency} (10 points) evaluates internal consistency between the predicted 12-month PD and the model's own predicted rating category. \rev{The predicted PD is converted to basis points and checked against the NUS-CRI PD interval for \mbox{the predicted rating.}}
 
\paragraph{Formatting constraints.}
Formatting is a validity constraint rather than a positive scoring signal. Missing narrative sections or an unparseable final output block cap the total score at 60 points. Premature leakage of final labels or PD values inside the narrative caps the total score at 70 points.

 \section{Comparison with Other Benchmarks}
 \label{sec:dataset_comparison}

Table~\ref{tab:benchmark_comparison} compares \bench{} with representative financial and time-series benchmarks.

\bench{} differs from prior benchmarks in three major aspects.

First, existing financial benchmarks primarily focus on general financial knowledge, fraud detection, or static reasoning tasks, such as BAF~\cite{jesus2022turningtablesbiasedimbalanced}, PIXIU~\cite{xie2023pixiulargelanguagemodel}, FinEval~\cite{guo2024finevalchinesefinancialdomain}, and FinBen~\cite{xie2024finben}. \rev{Time-series benchmarks mainly evaluate generic forecasting ability.} \rev{\bench{} focuses on corporate credit assessment across business environments.} \rev{The benchmark spans 30 economies, 11 industries, and multiple business-cycle regimes across stable, crisis, and recovery market regimes between 2017 and 2023, using observed defaults.} \rev{The main tests enrich defaults, while a separate Tier~I analysis retains the low default rates of \mbox{the eligible population.}}

Second, \bench{} provides a hierarchical evaluation framework covering multiple levels of credit-risk assessment. The benchmark includes tasks ranging from multi-horizon default prediction and investment-grade classification to multi-category credit rating assessment, rating migration prediction, and fine-grained PD term structure estimation. Beyond quantitative prediction, the benchmark further evaluates credit risk factor identification, contextual reasoning, and \mbox{professional credit-analysis capabilities.}

Third, unlike prior benchmarks that mainly evaluate in-distribution or static settings, \bench{} explicitly introduces four families of cross-environment transfer scenarios designed to reflect real-world distribution shifts in credit markets. \rev{The scenarios compare source-trained ML models and zero-shot LLMs under shifts in economic, industry, and time context.} \rev{The scores alone cannot separate the use of supplied indicators from the use of historical knowledge acquired~during~pretraining.}

\begin{table*}[t]
\centering
\caption{Comparison between \bench{} and representative financial and time-series benchmarks across domain coverage, temporal regimes, distribution-shift evaluation, and reasoning capability. \cmark~= fully supported; \pmark~= partially supported; \xmark~= not supported.}
\label{tab:benchmark_comparison}
\footnotesize
\setlength{\tabcolsep}{2.5pt}
\renewcommand{\arraystretch}{1.10}
\revisioncolor
\begin{tabular*}{\textwidth}{@{\extracolsep{\fill}}lcccccc@{}}
\toprule
\textbf{Benchmark} &
\makecell{\textbf{Primary}\\\textbf{Domain}} &
\makecell{\textbf{Economic /}\\\textbf{Industry}\\\textbf{Diversity}} &
\makecell{\textbf{Forecasting}\\\textbf{Horizon}} &
\makecell{\textbf{Business}\\\textbf{Cycle}\\\textbf{Regimes}} &
\makecell{\textbf{Distribution}\\\textbf{Shift}\\\textbf{Evaluation}} &
\makecell{\textbf{Reasoning}\\\textbf{Eval.}} \\
\midrule
\multicolumn{7}{@{}l}{\textit{Financial Benchmarks}} \\
\makecell[l]{BAF\\\citep{jesus2022turningtablesbiasedimbalanced}} & Financial Fraud & 1 Economy & Single & $<$1 Year & Temporal & \xmark \\
\addlinespace[3pt]
\makecell[l]{PIXIU\\\citep{xie2023pixiulargelanguagemodel}} & General Finance & \makecell{2 Economies\\+ Global} & Single & Static & Static & \pmark \\
\addlinespace[3pt]
\makecell[l]{FinEval\\\citep{guo2024finevalchinesefinancialdomain}} & \makecell{Financial\\Knowledge} & 1 Economy & N/A & Static & Static & \cmark \\
\addlinespace[3pt]
\makecell[l]{FinBen\\\citep{xie2024finben}} & \makecell{General Finance\\(incl.\ Credit)} & 20 Economies & Single & Static & Static & \pmark \\
\midrule
\multicolumn{7}{@{}l}{\textit{Time-Series Prediction Benchmarks}} \\
\makecell[l]{Monash\\\citep{godahewa2021monashtimeseriesforecasting}} & \makecell{Generic\\Time Series} & \makecell{6 Economies\\+ Global} & Multi-horizon & 10+ Years & Temporal & \xmark \\
\addlinespace[3pt]
\makecell[l]{TSB-UAD\\\citep{10.14778/3529337.3529354}} & \makecell{Time-Series\\Anomaly} & N/A & Single & $<$1 Year & Temporal & \xmark \\
\addlinespace[3pt]
\makecell[l]{TFB\\\citep{qiu2025tfbcomprehensivefairbenchmarking}} & \makecell{Generic\\Time Series} & \makecell{14 Economies\\+ Global} & Multi-horizon & 10+ Years & Temporal & \xmark \\
\midrule
\makecell[l]{\textbf{\bench{}}\\\textbf{(Ours)}} & \makecell{\textbf{Corporate}\\\textbf{Credit Risk}} & \makecell{\textbf{30 Econ.}\\\textbf{11 Ind.}} & \textbf{Multi-horizon} & \makecell{\textbf{Stable, Crisis,}\\\textbf{Recovery}} & \makecell{\textbf{4 Transfer}\\\textbf{Families}} & \textbf{\cmark} \\
\bottomrule
\end{tabular*}
\end{table*}

\section{Experimental Setup}
\label{sec:setup}
\label{app:implementation}

\paragraph{Evaluation protocol.}
Tiers~I and~II use ROC-AUC and four classification metrics
(Recall, Precision, F1, and Accuracy) at $\tau=0.5$.
ML results are averaged over three training seeds.
Tier~III uses a 100-point rubric combining narrative scores
from GPT-6.1 Sol (40 points) and deterministic structured-output
scores (60 points), evaluated on 700 cases.
Aggregation and scoring details are provided in
Appendix~\ref{app:eval_protocol}.

\paragraph{ML configuration.}
Models are fitted separately for each Tier~I horizon and Tier~II
source task. For 78 tasks, hyperparameters and class weighting are
selected once per task--model pair using Optuna's TPE sampler (50 attempts), maximizing mean source
validation ROC-AUC over up to three enterprise-grouped folds
(CV seed 2026; search seed 42). Six Tier~II tasks with positive
observations from only one firm use prespecified hyperparameters.
Preprocessing uses training data only: Logistic Regression standardizes
numerical features, tree models retain their numerical scales,
and Tier~I economy and sector categories are one-hot encoded.
Final models are fitted on the full training set with seeds
42, 2026, and 31415,
holding training and test observations fixed. Tests are used only
for final evaluation. Search ranges and implementation details
are provided~in~Appendix~\ref{app:ml_config}.

 \paragraph{LLM configuration.} All tiers use deterministic decoding with temperature set to zero. \rev{Tiers~I and~II generally set max output tokens to 256 (1,024 for Gemini models), as the required output is a default probability and brief rationale.} Tier~III sets max output tokens to 4096 to accommodate the full analytical report. System prompts for Tiers~I and~II are drawn from a pool of 10 credit-analyst role templates with deterministic hash-based assignment, while Tier~III uses a single fixed system prompt. Detailed parsing rules, retry logic, and per-model configurations are provided in Appendix~\ref{app:llm_config}.

\subsection{ML Baseline Configuration}
\label{app:ml_config}

\paragraph{Hyperparameter search.}
Each Tier~I horizon and Tier~II source task is fitted separately.
For 78 of the 84 tasks, we select hyperparameters once per task--model
pair using Optuna's tree-structured Parzen estimator
(TPE)~\citep{akiba2019optuna}, maximizing mean ROC-AUC over up to
three enterprise-grouped source-validation folds. The search budget
is 50 attempts, including two prespecified initial configurations.
The sampler uses 10 startup trials and seed 42; fold construction
uses seed 2026. \rev{Six Tier~II tasks with positive observations from
only one firm use prespecified model configurations, to be included in the~code~release.}

Preprocessing is fitted within each training fold. Logistic Regression
standardizes numerical features, tree models retain their numerical
scales, and Tier~I economy and sector categories are one-hot encoded.
Class weighting is selected jointly with the model hyperparameters:
the positive-to-negative weight ratio is $(n_-/n_+)^b$, with
$b\in\{0,0.5,1\}$ and $n_-,n_+$ counted within the training fold.
Weights are normalized to mean one.

Table~\ref{tab:ml_search_ranges} reports the search domains. Let $n$
denote the smallest source training-fold size. The data-dependent
bounds are $L=\max(2,\min(64,\lfloor0.15n\rfloor))$ and
$H=\max(0.1,\min(32,0.03n))$. These bounds use source data only.
The selected configuration is refitted on the full training set with
seeds 42, 2026, and 31415; test observations remain fixed and are used
only for final evaluation. \rev{Selected task-specific hyperparameters,
dependency versions, and reference predictions are planned for the~code~release.} \rev{The training scripts also save~fitted~models.}

\begin{table*}[t]
\centering
\caption{\textbf{Hyperparameter search domains for the five ML baselines.}
Braces denote discrete candidates; brackets denote numeric intervals.
\rev{Only marked rows use log sampling. Appendix~\ref{app:ml_config} defines $L$ and $H$.}}
\label{tab:ml_search_ranges}
\footnotesize
\revisioncolor
\setlength{\tabcolsep}{3pt}
\renewcommand{\arraystretch}{1.08}
\begin{tabular*}{\textwidth}{@{\extracolsep{\fill}}llll@{}}
\toprule
\textbf{Model} & \textbf{Parameter} & \textbf{Domain} & \textbf{Sampling} \\
\midrule
All & Weight exponent $b$ & $\{0,0.5,1\}$ & Categorical \\
RF, XGB, LGBM, CatBoost & Trees / iterations & $\{100,500,1000,1500,2000\}$ & Categorical \\
XGB, LGBM, CatBoost & Learning rate & $[0.01,0.2]$ & Log \\
XGB, LGBM, CatBoost & Row subsampling & $\{0.6,0.8,1\}$ & Categorical \\
XGB, LGBM & Feature subsampling & $\{0.6,0.8,1\}$ & Categorical \\
XGB, LGBM & L1 regularization & $\{0,10^{-4},0.01,0.1,1,10\}$ & Categorical \\
XGB, LGBM & L2 regularization & $[10^{-3},100]$ & Log \\
\midrule
LR & Inverse regularization $C$ & $[10^{-4},100]$ & Log \\
RF & Maximum depth & $\{4,8,12,20,\mathrm{None}\}$ & Categorical \\
RF & Minimum leaf size & $[1,L]$ & Log integer \\
RF & Maximum features & $\{\mathrm{sqrt},0.5,0.8,1\}$ & Categorical \\
XGB & Maximum depth & $[2,7]$ & Integer \\
XGB & Minimum child weight & $[0.01,H]$ & Log \\
LGBM & Number of leaves & $[4,63]$ & Log integer \\
LGBM & Minimum child samples & $[2,L]$ & Log integer \\
CatBoost & Depth & $[3,8]$ & Integer \\
CatBoost & Leaf L2 regularization & $[0.1,100]$ & Log \\
CatBoost & Random strength & $[0.01,10]$ & Log \\
\bottomrule
\end{tabular*}
\end{table*}

\subsection{ML compute resources.}
All ML experiments use CPU computation on a Windows~11 workstation
with an Intel Core i5-11600K processor at 3.90\,GHz (6 physical cores,
12 logical processors) and 32\,GiB RAM. Model jobs run sequentially,
with up to three threads per model. The software environment uses
Python~3.14.3, scikit-learn~1.8.0, XGBoost~3.2.0, LightGBM~4.6.0,
CatBoost~1.2.10, and Optuna~4.8.0.
Across the 84 tasks, five models, and three final seeds, the 1,260
recorded jobs sum to 66,267 seconds (18.41 hours), including
hyperparameter selection once per task--model pair and final fitting
and evaluation. This sum excludes orchestration gaps and is not a
separately measured end-to-end runtime. \rev{Per-job timing records and
the complete dependency specification are planned for the~code~release.}
 
\subsection{LLM Configuration}
\label{app:llm_config}
 
\paragraph{Generation parameters.}
Prediction and report-generation calls across all tiers use temperature
0. No additional sampling parameters (top\_p, frequency penalty,
presence penalty, stop sequences) are explicitly set. Output length
limits are tier-dependent: Tiers~I and~II use max\_output\_tokens = 256,
while Tier~III report generation uses 4096. The Tier~III judge,
GPT-6.1 Sol, uses reasoning effort low and max\_output\_tokens = 4096.
Gemini~3 series models use an extended limit of 1024 for Tiers~I
and~II to prevent truncation under~reasoning-enabled~routes.
 
\paragraph{Reasoning control.}
Tiers~I and~II disable model reasoning where supported, sending \texttt{reasoning: \{enabled: false\}} for OpenRouter models. For models that cannot fully disable reasoning, a small reasoning cap of 128 tokens is applied. Tier~III allows reasoning with a cap of 2048 tokens to prevent hidden thinking from consuming the visible~report~budget.
 
\paragraph{System prompts.}
Tiers~I and~II share a pool of 10 credit-analyst role templates. Assignment is deterministic: the template index is computed as SHA-1(target\_id) mod 10, ensuring reproducibility independent of execution order. Tier~III uses a single fixed system prompt. The Tier~III judge uses a separate fixed judge prompt.
 
\paragraph{Output parsing.}
Tiers~I and~II expect two output lines: RATIONALE and DEFAULT\_PROB. The parser extracts the last probability value from the response, supporting variant phrasings and automatically rescaling percentage values to the $[0,1]$ range. Tier~I includes a JSON fallback parser for models that produce structured JSON instead of the two-line format. Tier~III parsing uses regular expressions to extract DEFAULT\_12M (Yes/No), RISK\_RATING (binary and detailed), RISK\_MIGRATION (Upgrade/Stable/Downgrade), and the four-element PD vector. Only exact category labels are accepted. The parser separates the final output block from the narrative text for independent evaluation.
 
\paragraph{Error handling.}
All API calls use a maximum of 3 retries with exponential backoff (1s, 2s, 4s, capped at 60s). Retries are triggered by network errors, HTTP 429/5xx responses, and malformed JSON responses. Request timeouts are tier-dependent: 120s for Tier~I, 60s for Tier~II, 180s for Tier~III, and 120s for the Tier~III judge. The pipeline aborts if the initial health check fails or if 10 consecutive API failures occur. Parse failures do not trigger reruns and are \mbox{recorded for audit.}
 
\subsection{LLM Compute Resources}
\label{app:llm_compute}
 
The archived LLM runs use commercial APIs (OpenAI, Anthropic, Google,
and OpenRouter), with no local GPU inference. Table~\ref{tab:llm_usage}
separates the original evaluation from the subsequent GPT-6.1 Sol
re-evaluation. The original ledger covers 34,000 saved evaluation
records, 38,176,958 tokens, and an estimated \$147.40. Sol re-evaluation
adds 4,828 completed judge calls, 16,242,284 tokens, and an estimated
\$48.10, yielding 54,419,242 recorded tokens and an estimated
\$195.50 including both judge passes. \rev{This recorded Sol pass evaluates
the 4,828 nonempty reports generated by ten models for the 500 non-default cases in the usage log.} \rev{The remaining 172 reports are empty.} \rev{The totals exclude inference and scoring for the \mbox{200 default cases.}}

\begin{table*}[t]
\centering
\captionsetup{font+=revised}
\caption{Recorded LLM resource usage for Tiers~I and~II and the 500 Tier~III non-default cases. The Sol row includes the recorded re-evaluation calls. Supplementary runs are
outside this ledger. Costs are estimates from token usage, not provider
invoices.}
\label{tab:llm_usage}
\footnotesize
\revisioncolor
\setlength{\tabcolsep}{3pt}
\renewcommand{\arraystretch}{1.08}
\begin{tabular*}{\textwidth}{@{\extracolsep{\fill}}llrrrr@{}}
\toprule
\textbf{Tier} & \textbf{Stage} & \textbf{Records/calls} & \textbf{Input tokens} & \textbf{Output tokens} & \textbf{Est. USD} \\
\midrule
I & Original inference & 20,000 & 5,360,329 & 2,408,689 & 34.31 \\
II & Original inference & 4,000 & 1,118,048 & 483,655 & 6.72 \\
III & Original inference & 5,000 & 6,100,108 & 8,188,778 & 63.13 \\
III & Original GPT-4o judge & 5,000 & 13,590,963 & 926,388 & 43.24 \\
III & GPT-6.1 Sol re-evaluation & 4,828 & 14,290,930 & 1,951,354 & 48.10 \\
\midrule
\multicolumn{2}{@{}l}{Total recorded scope} & 38,828 & 40,460,378 & 13,958,864 & 195.50 \\
\bottomrule
\end{tabular*}
\end{table*}

Original-run costs follow the archived static price table. The Sol
estimate applies \$2 per million input tokens and \$10 per million
output tokens, without a cache discount; these are the accounting
assumptions recorded with that run. Sol uses reasoning effort
\texttt{low} and a maximum of 4,096 output tokens, with up to 24
concurrent workers. Recorded inference run intervals sum to 21.9,
5.0, and 24.2 hours for Tiers~I, II, and III, respectively (51.1 hours
in total). This sum is not end-to-end project wall time and excludes
judge timing; the Tier~II interval also includes the subsequently
excluded transfer family. Sol call latencies sum to 14.0 hours, which
is also not wall time because calls run concurrently.

The original request counts are ledger records rather than an audited
count of all HTTP attempts, and do not separately enumerate retries.
The original Tier~II ledger additionally records 1,000 inference
records for the excluded family (400,836 tokens, estimated \$1.72),
which are outside Table~\ref{tab:llm_usage}. Other development and
preliminary-run costs have not been fully audited. \rev{The completed
six-shot and natural-rate evaluations, along with inference and
scoring for the 200 Tier~III default cases, are outside
this recorded scope.} Their token usage, costs, and run times are not
included in the~reported~totals.

\section{Tier I: In-Depth Analysis}
\label{app:l1_full}

Tables~\ref{tab:l1_by_horizon},  ~\ref{tab:l1_by_period}, \ref{tab:l1_by_econ_full} and \ref{tab:l1_ml_by_econ} report full five-metric Tier~I results by prediction horizon, time period, and economy respectively.

\subsection{Six-Shot Default Prediction}
\label{app:l1_sixshot}

We evaluate six-shot prompting to examine whether labeled credit
examples help LLMs interpret structured financial inputs. \rev{We chose six examples to show several instances of each outcome while keeping the prompt short.}
For each prediction horizon, three default and three non-default
observations are sampled from the ML training data, whose observation
dates precede 2017. Sampling selects firms first and then an observation
within each firm, using seed 20261005. Each horizon has a fixed set of
six distinct firms, with no exact firm-month overlap with the test data.
The same examples and order are used across models and test cases
within that horizon. \rev{We did not resample demonstrations or vary their order, so the results are conditional on that choice.} Each example contains the twelve numerical
features and the realized outcome for the corresponding horizon, and
is placed after the task instructions and before the target case.
The evaluation uses the same balanced tests as the zero-shot experiment:
500 observations per horizon and 2,000 observations~per~model.

Table~\ref{tab:l1_sixshot} compares zero-shot and six-shot prediction.
Mean ROC-AUC increases for seven of the ten LLMs.
GPT-5.4 improves from $0.797$ to $0.838$, while Llama~4 Maverick
improves from $0.755$ to $0.830$, the largest increase ($0.075$).
In contrast, ROC-AUC declines for Claude Opus~4.6 ($0.787$ to $0.732$),
Claude Sonnet~4.6 ($0.804$ to $0.767$), and Gemini~3.1 Pro
($0.797$ to $0.773$). At $\tau=0.5$, Qwen3.6-27B has the largest
F1 improvement ($0.297$ to $0.512$), while DeepSeek-V4-Pro achieves
the highest six-shot F1 ($0.699$).

This experiment examines
adaptation through in-context examples rather than training on the full
ML sample. As in the main Tier~I analysis, metrics use valid parsed
probabilities; undefined precision and F1 are assigned zero before
averaging horizons. The original zero-shot archive contains 19,475
valid probabilities out of 20,000 records across the ten models.

\begin{table*}[t]
  \centering
  \caption{\textbf{Tier I: zero-shot and six-shot default prediction.}
    Both settings use the same balanced test sets, with 500 observations
    per horizon. Metrics are computed separately for 1, 3, 6, and 12 months
    and averaged with equal weight. Recall, Precision, F1, and Accuracy
    use $\tau=0.5$. Bold indicates the higher value within each model
    and metric; ties at displayed precision are unmarked.}
  \label{tab:l1_sixshot}
  \footnotesize
  \revisioncolor
  \setlength{\tabcolsep}{3pt}
  \renewcommand{\arraystretch}{1.08}
  \begin{tabular*}{\textwidth}{@{\extracolsep{\fill}}llccccc@{}}
    \toprule
    \textbf{Model} & \textbf{Prompting} & \textbf{ROC-AUC}$\uparrow$
      & \textbf{Recall}$\uparrow$ & \textbf{Precision}$\uparrow$
      & \textbf{F1}$\uparrow$ & \textbf{Accuracy}$\uparrow$ \\
    \midrule
    \multirow{2}{*}{GPT-5.4} & Zero-shot & 0.797 & 0.064 & 0.881 & 0.116 & 0.526 \\
     & Six-shot & \textbf{0.838} & \textbf{0.081} & \textbf{0.899} & \textbf{0.144} & \textbf{0.534} \\
    \addlinespace[2pt]
    \multirow{2}{*}{GPT-5.4-mini} & Zero-shot & 0.799 & 0.131 & 0.853 & 0.226 & 0.554 \\
     & Six-shot & \textbf{0.812} & \textbf{0.157} & \textbf{0.861} & \textbf{0.262} & \textbf{0.566} \\
    \addlinespace[2pt]
    \multirow{2}{*}{Claude Opus 4.6} & Zero-shot & \textbf{0.787} & 0.028 & \textbf{0.853} & 0.054 & 0.510 \\
     & Six-shot & 0.732 & \textbf{0.035} & 0.769 & \textbf{0.066} & \textbf{0.511} \\
    \addlinespace[2pt]
    \multirow{2}{*}{Claude Sonnet 4.6} & Zero-shot & \textbf{0.804} & 0.227 & \textbf{0.884} & 0.353 & 0.597 \\
     & Six-shot & 0.767 & \textbf{0.238} & 0.877 & \textbf{0.365} & \textbf{0.601} \\
    \addlinespace[2pt]
    \multirow{2}{*}{Gemini 3.1 Pro} & Zero-shot & \textbf{0.797} & 0.016 & 0.583 & 0.031 & 0.506 \\
     & Six-shot & 0.773 & \textbf{0.044} & \textbf{0.898} & \textbf{0.081} & \textbf{0.519} \\
    \addlinespace[2pt]
    \multirow{2}{*}{Gemini 3 Flash} & Zero-shot & 0.779 & 0.156 & 0.870 & 0.263 & 0.566 \\
     & Six-shot & \textbf{0.824} & \textbf{0.191} & \textbf{0.883} & \textbf{0.311} & \textbf{0.584} \\
    \addlinespace[2pt]
    \multirow{2}{*}{DeepSeek-V4-Pro} & Zero-shot & 0.772 & 0.633 & \textbf{0.767} & 0.691 & 0.718 \\
     & Six-shot & \textbf{0.806} & \textbf{0.652} & 0.762 & \textbf{0.699} & \textbf{0.721} \\
    \addlinespace[2pt]
    \multirow{2}{*}{Llama 4 Maverick} & Zero-shot & 0.755 & 0.395 & 0.804 & 0.529 & 0.625 \\
     & Six-shot & \textbf{0.830} & \textbf{0.408} & \textbf{0.811} & \textbf{0.543} & \textbf{0.632} \\
    \addlinespace[2pt]
    \multirow{2}{*}{Qwen3.6-27B} & Zero-shot & 0.780 & 0.182 & 0.838 & 0.297 & 0.573 \\
     & Six-shot & \textbf{0.827} & \textbf{0.365} & \textbf{0.877} & \textbf{0.512} & \textbf{0.658} \\
    \addlinespace[2pt]
    \multirow{2}{*}{Qwen3.5-397B-A17B} & Zero-shot & 0.790 & 0.627 & 0.761 & 0.687 & 0.715 \\
     & Six-shot & \textbf{0.809} & \textbf{0.629} & \textbf{0.762} & \textbf{0.689} & \textbf{0.716} \\
    \bottomrule
  \end{tabular*}
\end{table*}

\subsection{Default Prediction at Natural Default Rates}
\label{app:l1_natural}

We supplement the balanced Tier~I tests with evaluation at the natural
default rates of the eligible test-period population. For each horizon,
we randomly sample 20 default observations and a proportional number
of non-default observations without replacement from the 2017--2021
pool of firm-months with complete features and observed outcomes
(seed 20260505). Sampling is independent across horizons and preserves
their respective default rates up to integer rounding. The resulting
tests contain 51,408 observations across the four horizons
(Table~\ref{tab:l1_natural_samples}). Longer horizons have higher
cumulative default rates because they allow more time for default
to occur. These rates describe the eligible dataset population.
The ML analysis reuses the fitted models. The LLM evaluation
uses the original zero-shot prompts, without demonstrations.
To examine threshold sensitivity, we report Recall, Precision, and F1
at three common reference thresholds, $\tau\in\{0.01,0.10,0.50\}$,
without selecting a test-optimal threshold.

\begin{table*}[t]
  \centering
  \caption{\textbf{Tier I natural-rate test samples.}
    Default rates refer to the sampled observations at each horizon.}
  \label{tab:l1_natural_samples}
  \footnotesize
  \revisioncolor
  \setlength{\tabcolsep}{3pt}
  \renewcommand{\arraystretch}{1.08}
  \begin{tabular*}{.78\textwidth}{@{\extracolsep{\fill}}rrrr@{}}
    \toprule
    \textbf{Horizon (months)} & \textbf{Observations} & \textbf{Defaults}
      & \textbf{Default rate} \\
    \midrule
    1  & 32,365 & 20 & 0.0618\% \\
    3  & 10,752 & 20 & 0.1860\% \\
    6  & 5,428  & 20 & 0.3685\% \\
    12 & 2,863  & 20 & 0.6986\% \\
    \bottomrule
  \end{tabular*}
\end{table*}

Table~\ref{tab:l1_natural} shows that the ML baselines retain strong
ranking performance under this sampling scheme. CatBoost achieves
the highest mean ROC-AUC ($0.887$), followed by XGBoost ($0.881$)
and LightGBM ($0.878$). The LLM block has its highest
ROC-AUC for Claude Sonnet~4.6 ($0.784$). Nevertheless, precision
remains low across the examined thresholds. At $\tau=0.01$, mean
recall ranges from $0.925$ to $1.000$, but precision is only
$0.003$--$0.004$. At $\tau=0.50$, CatBoost attains precision of
$0.028$ with recall $0.379$. All displayed F1 values are below $0.05$ throughout the~examined~range.

The results concern a practical
credit-screening challenge:
when defaults are rare, false alarms can substantially outnumber
correctly identified defaults despite strong ranking performance.
The natural-rate tests therefore complement the balanced benchmark
by examining performance under the class imbalance present in the
underlying data. Their candidate pool and sampling rules differ from
the matched balanced tests, so performance differences cannot be
attributed solely to default prevalence. With only 20 default
observations per horizon, small differences should also be~interpreted~cautiously.

\begin{table*}[t]
  \centering
  \caption{\textbf{Tier I default prediction at natural default rates.}
    Metrics are computed separately for 1, 3, 6, and 12 months and
    averaged with equal weight. ML results are means over three
    training seeds; LLMs use zero-shot prompting. R, P, and F1 denote
    default-class Recall, Precision, and F1 at the indicated thresholds.
    ROC-AUC is independent of the threshold. Bold and underline denote
    the best and second-best values across models in each column,
    with ties at displayed precision.}
  \label{tab:l1_natural}
  \footnotesize
  \revisioncolor
  \setlength{\tabcolsep}{2pt}
  \renewcommand{\arraystretch}{1.08}
  \begin{tabular*}{\textwidth}{@{\extracolsep{\fill}}lcccccccccc@{}}
    \toprule
    \multirow{2}{*}{\textbf{Model}} & \multirow{2}{*}{\textbf{ROC-AUC}$\uparrow$}
      & \multicolumn{3}{c}{$\tau=0.01$} & \multicolumn{3}{c}{$\tau=0.10$}
      & \multicolumn{3}{c}{$\tau=0.50$} \\
    \cmidrule(lr){3-5}\cmidrule(lr){6-8}\cmidrule(lr){9-11}
     & & \textbf{R}$\uparrow$ & \textbf{P}$\uparrow$ & \textbf{F1}$\uparrow$
       & \textbf{R}$\uparrow$ & \textbf{P}$\uparrow$ & \textbf{F1}$\uparrow$
       & \textbf{R}$\uparrow$ & \textbf{P}$\uparrow$ & \textbf{F1}$\uparrow$ \\
    \midrule
    LightGBM & 0.878 & \textbf{1.000} & \underline{0.003} & \underline{0.007} & 0.825 & 0.009 & 0.017 & 0.329 & 0.024 & 0.043 \\
    XGBoost & \underline{0.881} & \textbf{1.000} & \underline{0.003} & \underline{0.007} & 0.929 & 0.006 & 0.012 & 0.571 & 0.026 & \textbf{0.048} \\
    Random Forest & 0.875 & \textbf{1.000} & \underline{0.003} & \underline{0.007} & 0.942 & 0.004 & 0.009 & 0.354 & 0.021 & 0.039 \\
    Logistic Regression & 0.816 & \textbf{1.000} & \underline{0.003} & \underline{0.007} & \textbf{0.988} & 0.004 & 0.008 & \textbf{0.625} & 0.011 & 0.021 \\
    CatBoost & \textbf{0.887} & \underline{0.996} & \textbf{0.004} & \underline{0.007} & 0.712 & 0.008 & 0.016 & 0.379 & \textbf{0.028} & \underline{0.047} \\
    \midrule
    GPT-5.4 & 0.772 & \textbf{1.000} & \underline{0.003} & \underline{0.007} & 0.662 & 0.006 & 0.012 & 0.075 & 0.026 & 0.037 \\
    GPT-5.4-mini & 0.764 & \textbf{1.000} & \underline{0.003} & \underline{0.007} & 0.900 & 0.005 & 0.009 & 0.125 & 0.018 & 0.031 \\
    Claude Opus 4.6 & 0.760 & \textbf{1.000} & \underline{0.003} & \underline{0.007} & 0.375 & \textbf{0.013} & \textbf{0.025} & 0.025 & 0.008 & 0.012 \\
    Claude Sonnet 4.6 & 0.784 & \textbf{1.000} & \underline{0.003} & \underline{0.007} & 0.763 & 0.006 & 0.013 & 0.212 & 0.024 & 0.041 \\
    Gemini 3.1 Pro & 0.777 & 0.925 & \textbf{0.004} & \textbf{0.008} & 0.425 & \underline{0.011} & \underline{0.022} & 0.038 & 0.014 & 0.021 \\
    Gemini 3 Flash & 0.775 & 0.975 & \textbf{0.004} & \underline{0.007} & 0.562 & 0.009 & 0.018 & 0.175 & \underline{0.027} & 0.044 \\
    DeepSeek-V4-Pro & 0.734 & \textbf{1.000} & \underline{0.003} & 0.006 & 0.889 & 0.004 & 0.007 & 0.600 & 0.009 & 0.017 \\
    Llama 4 Maverick & 0.723 & \textbf{1.000} & \textbf{0.004} & \textbf{0.008} & \underline{0.944} & 0.005 & 0.010 & 0.414 & 0.014 & 0.026 \\
    Qwen3.6-27B & 0.743 & 0.950 & \textbf{0.004} & \textbf{0.008} & 0.750 & 0.007 & 0.014 & 0.212 & 0.018 & 0.031 \\
    Qwen3.5-397B-A17B & 0.776 & \textbf{1.000} & \underline{0.003} & \underline{0.007} & 0.925 & 0.005 & 0.009 & \underline{0.613} & 0.009 & 0.017 \\
    \bottomrule
  \end{tabular*}
\end{table*}

\subsection{Sensitivity to the Decision Threshold}
\label{app:l1_threshold}

We examine how the fixed decision threshold affects classification
performance on the balanced Tier~I tests. Using the same predictions
as the main experiment, we report Recall, Precision, and F1 at
$\tau\in\{0.1,0.3,0.5,0.7,0.9\}$, with the same thresholds applied
to all models. ML models and their three training seeds remain fixed,
and LLMs use zero-shot prompting. Metrics are computed separately
for each horizon and averaged with equal weight, followed by averaging
over ML seeds. ROC-AUC is unchanged because the underlying probability
rankings are unchanged. The thresholds are common reference values,
not values selected to maximize test performance.

Table~\ref{tab:l1_threshold} shows substantial sensitivity in both
ML and LLM classification results. For GPT-5.4, reducing $\tau$ from
$0.5$ to $0.1$ raises recall from $0.064$ to $0.750$ and F1 from
$0.116$ to $0.682$, while precision falls from $0.881$ to $0.698$.
ML performance also changes: XGBoost's F1 increases from $0.622$
at $\tau=0.5$ to $0.749$ at $\tau=0.3$. The relative ordering
therefore depends on the threshold. DeepSeek-V4-Pro has the highest
F1 at $\tau=0.5$ ($0.691$), whereas XGBoost leads at $\tau=0.3$
($0.749$), ahead of DeepSeek-V4-Pro ($0.711$). At $\tau=0.9$,
mean recall falls to $0.148$ or below for every model.

These results illustrate the trade-off between identifying more
potential defaults and flagging additional non-default borrowers for
review. The main table's classification metrics should therefore be
read as comparisons at a common reference threshold, alongside
ROC-AUC as a measure of ranking quality. Threshold sensitivity under
natural default rates is examined \mbox{separately in Appendix~\ref{app:l1_natural}.}

\begin{table*}[t]
  \centering
  \caption{\textbf{Tier I threshold sensitivity on balanced tests.}
    R, P, and F1 denote default-class Recall, Precision, and F1.
    Metrics are computed separately for 1, 3, 6, and 12 months and
    averaged with equal weight. ML results are means over three
    training seeds; LLMs use zero-shot prompting. Bold and underline
    denote the best and second-best values across models within each
    threshold and metric, with ties at displayed precision.}
  \label{tab:l1_threshold}
  \footnotesize\revisioncolor
  \setlength{\tabcolsep}{3pt}
  \renewcommand{\arraystretch}{1.02}
  \begin{tabular*}{\textwidth}{@{\extracolsep{\fill}}lccccccccc@{}}
    \toprule
    \multirow{2}{*}{\textbf{Model}} & \multicolumn{3}{c}{$\tau=0.1$} & \multicolumn{3}{c}{$\tau=0.3$} & \multicolumn{3}{c}{$\tau=0.5$} \\
    \cmidrule(lr){2-4}\cmidrule(lr){5-7}\cmidrule(lr){8-10}
     & \textbf{R}$\uparrow$ & \textbf{P}$\uparrow$ & \textbf{F1}$\uparrow$ & \textbf{R}$\uparrow$ & \textbf{P}$\uparrow$ & \textbf{F1}$\uparrow$ & \textbf{R}$\uparrow$ & \textbf{P}$\uparrow$ & \textbf{F1}$\uparrow$ \\
    \midrule
    LightGBM & 0.812 & 0.702 & 0.742 & 0.483 & 0.804 & 0.548 & 0.291 & 0.874 & 0.352 \\
    XGBoost & 0.942 & 0.622 & \textbf{0.747} & \underline{0.764} & 0.744 & \textbf{0.749} & 0.529 & 0.815 & 0.622 \\
    Random Forest & 0.952 & 0.581 & 0.719 & 0.692 & 0.738 & 0.694 & 0.331 & 0.838 & 0.407 \\
    Logistic Regression & \textbf{0.981} & 0.531 & 0.689 & \textbf{0.862} & 0.601 & 0.708 & 0.595 & 0.659 & 0.624 \\
    CatBoost & 0.711 & 0.705 & 0.647 & 0.450 & 0.740 & 0.468 & 0.311 & 0.812 & 0.368 \\
    \midrule
    GPT-5.4 & 0.750 & 0.698 & 0.682 & 0.255 & 0.851 & 0.365 & 0.064 & \underline{0.881} & 0.116 \\
    GPT-5.4-mini & 0.902 & 0.628 & 0.733 & 0.381 & 0.834 & 0.510 & 0.131 & 0.853 & 0.226 \\
    Claude Opus 4.6 & 0.437 & \textbf{0.820} & 0.555 & 0.100 & \underline{0.885} & 0.175 & 0.028 & 0.853 & 0.054 \\
    Claude Sonnet 4.6 & 0.780 & 0.695 & 0.725 & 0.453 & 0.807 & 0.560 & 0.227 & \textbf{0.884} & 0.353 \\
    Gemini 3.1 Pro & 0.449 & \underline{0.807} & 0.549 & 0.109 & \textbf{0.906} & 0.187 & 0.016 & 0.583 & 0.031 \\
    Gemini 3 Flash & 0.575 & 0.763 & 0.647 & 0.225 & 0.868 & 0.351 & 0.156 & 0.870 & 0.263 \\
    DeepSeek-V4-Pro & \underline{0.977} & 0.537 & 0.692 & 0.685 & 0.750 & \underline{0.711} & \textbf{0.633} & 0.767 & \textbf{0.691} \\
    Llama 4 Maverick & 0.972 & 0.599 & 0.741 & 0.479 & 0.801 & 0.597 & 0.395 & 0.804 & 0.529 \\
    Qwen3.6-27B & 0.795 & 0.695 & 0.740 & 0.408 & 0.784 & 0.532 & 0.182 & 0.838 & 0.297 \\
    Qwen3.5-397B-A17B & 0.933 & 0.619 & \underline{0.743} & 0.632 & 0.760 & 0.690 & \underline{0.627} & 0.761 & \underline{0.687} \\
    \bottomrule
  \end{tabular*}
  \par\vspace{6pt}
  \begin{tabular*}{\textwidth}{@{\extracolsep{\fill}}lcccccc@{}}
    \toprule
    \multirow{2}{*}{\textbf{Model}} & \multicolumn{3}{c}{$\tau=0.7$} & \multicolumn{3}{c}{$\tau=0.9$} \\
    \cmidrule(lr){2-4}\cmidrule(lr){5-7}
     & \textbf{R}$\uparrow$ & \textbf{P}$\uparrow$ & \textbf{F1}$\uparrow$ & \textbf{R}$\uparrow$ & \textbf{P}$\uparrow$ & \textbf{F1}$\uparrow$ \\
    \midrule
    LightGBM & 0.178 & 0.680 & 0.218 & 0.087 & 0.236 & 0.127 \\
    XGBoost & 0.286 & \underline{0.895} & 0.387 & 0.070 & 0.238 & 0.108 \\
    Random Forest & 0.126 & 0.774 & 0.171 & 0.011 & 0.250 & 0.021 \\
    Logistic Regression & 0.275 & 0.744 & 0.390 & \underline{0.093} & 0.824 & \underline{0.159} \\
    CatBoost & 0.203 & \textbf{0.916} & 0.262 & 0.075 & 0.287 & 0.114 \\
    \midrule
    GPT-5.4 & 0.053 & 0.869 & 0.098 & 0.004 & 0.375 & 0.008 \\
    GPT-5.4-mini & 0.122 & 0.853 & 0.213 & 0.004 & 0.667 & 0.008 \\
    Claude Opus 4.6 & 0.011 & 0.575 & 0.022 & 0.000 & 0.000 & 0.000 \\
    Claude Sonnet 4.6 & 0.226 & 0.884 & 0.352 & 0.004 & \textbf{0.875} & 0.008 \\
    Gemini 3.1 Pro & 0.011 & 0.604 & 0.022 & 0.000 & 0.000 & 0.000 \\
    Gemini 3 Flash & 0.132 & 0.871 & 0.228 & 0.006 & 0.338 & 0.012 \\
    DeepSeek-V4-Pro & \underline{0.459} & 0.836 & \underline{0.592} & 0.072 & 0.839 & 0.131 \\
    Llama 4 Maverick & 0.361 & 0.802 & 0.497 & 0.001 & 0.125 & 0.002 \\
    Qwen3.6-27B & 0.182 & 0.838 & 0.297 & 0.007 & 0.521 & 0.014 \\
    Qwen3.5-397B-A17B & \textbf{0.496} & 0.812 & \textbf{0.614} & \textbf{0.148} & \underline{0.850} & \textbf{0.250} \\
    \bottomrule
  \end{tabular*}
\end{table*}

\subsection{Results by Prediction Horizon}
\label{app:l1_horizon}
Table~\ref{tab:l1_by_horizon} further reports Tier~I performance disaggregated by prediction horizon. Prediction difficulty does not increase uniformly from 1 to 12 months: all five ML models achieve higher ROC-AUC at 12 months than at 1 month. XGBoost leads at 1, 3, and 12 months, while LightGBM leads at 6 months. These results suggest that structured tabular models remain effective at extracting credit-risk signals over \mbox{different prediction windows.}

Among LLMs, substantial heterogeneity appears across horizons. Claude Sonnet~4.6 and GPT-5.4-mini are competitive at short horizons, while Gemini~3.1 Pro has the highest LLM ROC-AUC at 12 months. Open-weight models such as Qwen3.5-397B-A17B and DeepSeek-V4-Pro show stronger default detection at the common threshold: Qwen leads the LLMs in F1 at 1 and 6 months, and DeepSeek at 3 and 12 months. Several proprietary LLMs instead exhibit high precision but limited recall, indicating conservative default signaling.

The horizon-level analysis highlights the different information demands of corporate credit-risk assessment. Short-horizon prediction may rely more on immediate distress indicators, whereas longer windows allow persistent financial deterioration and broader macroeconomic vulnerability to become relevant. However, each horizon has its own test sample, so observed differences reflect both the prediction window and case composition. The results therefore support examining multiple horizons rather than assuming that longer windows are uniformly more difficult.

\subsection{Results by Macroeconomic Regimes}

Table~\ref{tab:l1_by_period} reports Tier~I performance disaggregated by macroeconomic regimes. Several notable patterns emerge across stable and crisis environments. Traditional tree-based ML methods remain highly competitive in both regimes, with XGBoost achieving the strongest ROC-AUC under both stable ($0.856$) and crisis ($0.829$) periods. This suggests that structured tabular models remain effective at extracting numerical credit-risk signals under changing macroeconomic conditions.

At the same time, substantial regime sensitivity is observed across frontier LLMs. During stable periods, several models exhibit high precision but low recall. For example, Claude Sonnet~4.6 achieves precision $0.934$ with recall $0.158$. During crisis periods, recall improves across the LLMs, particularly for DeepSeek-V4-Pro and Qwen3.5-397B-A17B. One possible explanation is that financial distress signals become more pronounced during systemic stress, making broader deterioration patterns \mbox{easier to recognize.}

Several open-weight LLMs also achieve comparatively strong F1 performance. Qwen3.5-397B-A17B leads the LLMs during stable periods ($0.656$), while DeepSeek-V4-Pro leads during crisis periods ($0.742$); both exceed the strongest ML F1 in their respective regimes. Their advantage in default detection coexists with lower ROC-AUC than the strongest ML baseline, indicating that model ordering depends on the \mbox{capability being assessed.}

The regime-level analysis highlights an important characteristic of corporate credit-risk assessment: crisis periods do not make every aspect of prediction uniformly harder. Although ROC-AUC declines for all models, recall rises at the common threshold. Severe macroeconomic stress may make financial vulnerabilities more visible while also reducing the separation between defaulting and non-defaulting firms. These patterns motivate evaluating both ranking quality and default detection across economic regimes.

\begin{table*}[t]
  \centering
  \caption{\textbf{Tier I --- full metric set by macroeconomic regimes.}
    Stable denotes 2017--2019 (P1), and crisis 2020--2021 (P2).
    Metrics are computed within each regime and horizon, then averaged
    equally across the four horizons. \rev{The first block lists LLMs and the second lists ML models.}
    ML values average three training seeds. Recall, Precision, F1, and
    Accuracy use $\tau=0.5$. Bold and underline mark the best and
    second-best values \rev{in each column within each model block}, with ties at
    displayed precision.}
  \label{tab:l1_by_period}
  \footnotesize\revisioncolor
  \setlength{\tabcolsep}{2pt}
  \renewcommand{\arraystretch}{1.08}
  \begin{tabular*}{\textwidth}{@{\extracolsep{\fill}}l*{10}{c}@{}}
    \toprule
    \multirow{2}{*}{\textbf{Model}} & \multicolumn{5}{c}{\textbf{Stable (P1)}} & \multicolumn{5}{c}{\textbf{Crisis (P2)}} \\
    \cmidrule(lr){2-6}\cmidrule(lr){7-11}
    & \textbf{AUC} & \textbf{Recall} & \textbf{Prec.} & \textbf{F1} & \textbf{Acc.} & \textbf{AUC} & \textbf{Recall} & \textbf{Prec.} & \textbf{F1} & \textbf{Acc.} \\
    \midrule
    GPT-5.4 & 0.814 & 0.042 & 0.677 & 0.079 & 0.519 & 0.789 & 0.086 & 0.861 & 0.150 & 0.534 \\
    GPT-5.4-mini & 0.811 & 0.080 & 0.830 & 0.144 & 0.533 & \textbf{0.797} & 0.182 & 0.862 & 0.299 & 0.576 \\
    Claude Opus 4.6 & 0.801 & 0.016 & 0.688 & 0.031 & 0.507 & 0.782 & 0.040 & 0.825 & 0.075 & 0.514 \\
    Claude Sonnet 4.6 & \textbf{0.821} & 0.158 & \textbf{0.934} & 0.263 & 0.571 & \underline{0.793} & 0.296 & \underline{0.864} & 0.432 & 0.624 \\
    Gemini 3.1 Pro & \underline{0.818} & 0.006 & 0.375 & 0.012 & 0.502 & 0.785 & 0.026 & 0.574 & 0.050 & 0.510 \\
    Gemini 3 Flash & 0.796 & 0.106 & \underline{0.881} & 0.189 & 0.546 & 0.770 & 0.206 & \textbf{0.865} & 0.329 & 0.587 \\
    DeepSeek-V4-Pro & 0.781 & \underline{0.533} & 0.783 & \underline{0.631} & \underline{0.691} & 0.779 & \textbf{0.733} & 0.756 & \textbf{0.742} & \textbf{0.745} \\
    Llama 4 Maverick & 0.764 & 0.304 & 0.791 & 0.438 & 0.576 & 0.756 & 0.481 & 0.811 & 0.603 & 0.669 \\
    Qwen3.6-27B & 0.804 & 0.120 & 0.875 & 0.208 & 0.550 & 0.764 & 0.244 & 0.824 & 0.375 & 0.596 \\
    Qwen3.5-397B-A17B & 0.802 & \textbf{0.558} & 0.796 & \textbf{0.656} & \textbf{0.708} & 0.787 & \underline{0.695} & 0.735 & \underline{0.714} & \underline{0.722} \\
    \midrule
    Logistic Regression & 0.731 & \textbf{0.554} & 0.683 & \textbf{0.610} & \underline{0.648} & 0.704 & \textbf{0.636} & 0.641 & \underline{0.637} & 0.641 \\
    Random Forest & 0.838 & 0.268 & 0.864 & 0.340 & 0.607 & 0.809 & 0.393 & \underline{0.835} & 0.467 & \underline{0.645} \\
    XGBoost & \textbf{0.856} & \underline{0.446} & \underline{0.867} & \underline{0.566} & \textbf{0.687} & \textbf{0.829} & \underline{0.611} & 0.783 & \textbf{0.669} & \textbf{0.718} \\
    LightGBM & \underline{0.853} & 0.229 & \textbf{0.910} & 0.281 & 0.593 & \underline{0.817} & 0.353 & \textbf{0.862} & 0.415 & 0.630 \\
    CatBoost & \underline{0.853} & 0.252 & 0.668 & 0.310 & 0.602 & 0.798 & 0.369 & 0.797 & 0.420 & 0.629 \\
    \bottomrule
  \end{tabular*}
\end{table*}

\subsection{Results by Economy (LLM Models)}
Table~\ref{tab:l1_by_econ_full} reports Tier~I performance across economies and reveals substantial cross-economy heterogeneity in model behavior. Prediction performance varies across countries, suggesting that corporate credit-risk assessment remains sensitive to local economic structure, market maturity, accounting environments, and default characteristics. Economies such as South Korea, Sweden, and France show comparatively strong ranking performance across many LLMs, whereas Japan remains challenging. Singapore and Mexico show larger differences between model families, with Llama~4 Maverick achieving the highest LLM ROC-AUC~in~both.

A consistent pattern across many economies is the strong default-detection performance of DeepSeek-V4-Pro and Qwen3.5-397B-A17B. These models achieve the highest LLM F1 across markets including the USA, Canada, France, South Korea, Sweden, Thailand, and India. In contrast, several proprietary LLMs identify few default events at the common threshold, despite competitive ranking performance. Thus, strong probability ranking does not always coincide with a comparable ability to identify defaults under a \mbox{shared decision rule.}

Substantial regional variation also emerges across model families. GPT-5.4-mini has the highest LLM ROC-AUC in China, GPT-5.4 leads in Hong Kong, and Gemini~3.1 Pro leads in Thailand. Llama~4 Maverick and Qwen3.6-27B are particularly competitive in South Korea. These differences suggest that credit-risk signals in heterogeneous accounting and macroeconomic environments favor different model capabilities, rather than a single consistently dominant model family.

The economy-level analysis reinforces the importance of heterogeneous evaluation in global credit-risk modeling. Strong aggregate performance does not imply uniform performance across markets, and some economy-level samples are small. These findings support examining disaggregated results alongside aggregate metrics when assessing credit-risk prediction across \mbox{different economic environments.}

\begin{table*}[p]
\centering
\footnotesize\revisioncolor

\setlength{\tabcolsep}{2pt}
\renewcommand{\arraystretch}{1.04}
\caption{\textbf{Tier I --- full metric set by economy (LLM models).}
    Metrics are computed within each economy and horizon, then averaged
    equally over the four horizons.
    Recall, Precision, F1, and Accuracy use $\tau=0.5$.
    Bold and underline mark the best and second-best values per row,
    with ties at displayed precision.}
  \label{tab:l1_by_econ_full}
\begin{tabular*}{\textwidth}{@{\extracolsep{\fill}}llcccccccccc@{}}
  \toprule
  \textbf{Economy} & \textbf{Metric} & \makecell{\textbf{GPT-}\\\textbf{5.4}} & \makecell{\textbf{GPT-}\\\textbf{5.4-mini}} & \makecell{\textbf{Claude}\\\textbf{Opus}\\\textbf{4.6}} & \makecell{\textbf{Claude}\\\textbf{Sonnet}\\\textbf{4.6}} & \makecell{\textbf{Gemini}\\\textbf{3.1 Pro}} & \makecell{\textbf{Gemini}\\\textbf{3 Flash}} & \makecell{\textbf{DeepSeek}\\\textbf{V4-Pro}} & \makecell{\textbf{Llama 4}\\\textbf{Maverick}} & \makecell{\textbf{Qwen}\\\textbf{3.6-27B}} & \makecell{\textbf{Qwen3.5}\\\textbf{397B}\\\textbf{A17B}} \\
  \midrule
\multirow{5}{*}{\parbox{1.4cm}{Brazil}} & ROC-AUC$\uparrow$ & 0.781 & 0.812 & 0.719 & \textbf{0.906} & 0.750 & 0.750 & \underline{0.844} & 0.594 & 0.781 & 0.750 \\*
   & Recall$\uparrow$ & 0.000 & 0.000 & 0.000 & 0.375 & 0.000 & 0.125 & \underline{0.875} & 0.375 & 0.125 & \textbf{1.000} \\*
   & Precision$\uparrow$ & 0.000 & 0.000 & 0.000 & \underline{0.417} & 0.000 & 0.125 & \textbf{0.750} & 0.375 & 0.250 & \textbf{0.750} \\*
   & F1$\uparrow$ & 0.000 & 0.000 & 0.000 & 0.367 & 0.000 & 0.125 & \underline{0.792} & 0.375 & 0.167 & \textbf{0.850} \\*
   & Accuracy$\uparrow$ & 0.500 & 0.438 & 0.500 & 0.625 & 0.500 & 0.500 & \underline{0.750} & 0.500 & 0.562 & \textbf{0.812} \\
  \cmidrule(lr){2-12}
\multirow{5}{*}{\parbox{1.4cm}{Canada}} & ROC-AUC$\uparrow$ & 0.788 & 0.790 & 0.806 & \textbf{0.826} & \underline{0.810} & 0.784 & 0.782 & 0.738 & 0.780 & 0.779 \\*
   & Recall$\uparrow$ & 0.062 & 0.188 & 0.062 & 0.375 & 0.042 & 0.188 & \textbf{0.774} & 0.628 & 0.292 & \underline{0.771} \\*
   & Precision$\uparrow$ & 0.562 & 0.704 & 0.562 & \textbf{0.917} & 0.333 & \underline{0.787} & 0.707 & 0.741 & 0.725 & 0.713 \\*
   & F1$\uparrow$ & 0.108 & 0.291 & 0.108 & 0.515 & 0.072 & 0.295 & \underline{0.738} & 0.677 & 0.409 & \textbf{0.739} \\*
   & Accuracy$\uparrow$ & 0.500 & 0.542 & 0.500 & 0.656 & 0.500 & 0.552 & \underline{0.727} & 0.675 & 0.583 & \textbf{0.729} \\
  \cmidrule(lr){2-12}
\multirow{5}{*}{\parbox{1.4cm}{China}} & ROC-AUC$\uparrow$ & 0.823 & \textbf{0.831} & 0.797 & 0.828 & \underline{0.829} & 0.815 & 0.786 & 0.826 & 0.818 & 0.824 \\*
   & Recall$\uparrow$ & 0.025 & 0.080 & 0.000 & 0.140 & 0.010 & 0.105 & \textbf{0.416} & 0.250 & 0.125 & \underline{0.412} \\*
   & Precision$\uparrow$ & 0.750 & \textbf{1.000} & 0.000 & 0.921 & 0.500 & \textbf{1.000} & 0.936 & \underline{0.958} & 0.941 & 0.885 \\*
   & F1$\uparrow$ & 0.048 & 0.147 & 0.000 & 0.237 & 0.020 & 0.187 & \textbf{0.573} & 0.394 & 0.219 & \underline{0.561} \\*
   & Accuracy$\uparrow$ & 0.512 & 0.540 & 0.500 & 0.562 & 0.505 & 0.552 & \textbf{0.689} & 0.583 & 0.557 & \underline{0.679} \\
  \cmidrule(lr){2-12}
\multirow{5}{*}{\parbox{1.4cm}{Germany}} & ROC-AUC$\uparrow$ & 0.705 & 0.719 & \underline{0.727} & 0.721 & \textbf{0.752} & 0.705 & 0.675 & 0.573 & 0.621 & 0.701 \\*
   & Recall$\uparrow$ & 0.031 & 0.094 & 0.000 & 0.062 & 0.000 & 0.125 & \textbf{0.549} & 0.335 & 0.125 & \underline{0.500} \\*
   & Precision$\uparrow$ & 0.250 & 0.625 & 0.000 & 0.500 & 0.000 & 0.500 & \textbf{0.762} & \underline{0.675} & 0.400 & 0.670 \\*
   & F1$\uparrow$ & 0.056 & 0.161 & 0.000 & 0.111 & 0.000 & 0.200 & \textbf{0.593} & 0.431 & 0.171 & \underline{0.565} \\*
   & Accuracy$\uparrow$ & 0.516 & 0.531 & 0.500 & 0.531 & 0.500 & 0.547 & \textbf{0.664} & 0.509 & 0.531 & \underline{0.625} \\
  \cmidrule(lr){2-12}
\multirow{5}{*}{\parbox{1.4cm}{Spain}} & ROC-AUC$\uparrow$ & 0.719 & 0.750 & 0.719 & \textbf{0.844} & \underline{0.781} & 0.719 & 0.719 & \underline{0.781} & 0.688 & 0.656 \\*
   & Recall$\uparrow$ & 0.125 & 0.250 & 0.000 & 0.375 & 0.000 & 0.125 & \underline{0.875} & 0.625 & 0.250 & \textbf{1.000} \\*
   & Precision$\uparrow$ & 0.250 & 0.375 & 0.000 & 0.417 & 0.000 & 0.125 & 0.667 & \textbf{0.792} & 0.375 & \underline{0.708} \\*
   & F1$\uparrow$ & 0.167 & 0.292 & 0.000 & 0.367 & 0.000 & 0.125 & \underline{0.742} & 0.658 & 0.292 & \textbf{0.817} \\*
   & Accuracy$\uparrow$ & 0.562 & 0.562 & 0.500 & 0.625 & 0.500 & 0.500 & \underline{0.688} & 0.646 & 0.500 & \textbf{0.750} \\
  \cmidrule(lr){2-12}
\multirow{5}{*}{\parbox{1.4cm}{France}} & ROC-AUC$\uparrow$ & 0.862 & \textbf{0.913} & 0.875 & \textbf{0.913} & 0.857 & \underline{0.888} & 0.855 & 0.874 & \textbf{0.913} & 0.880 \\*
   & Recall$\uparrow$ & 0.000 & 0.000 & 0.000 & 0.107 & 0.000 & 0.107 & \underline{0.670} & 0.205 & 0.143 & \textbf{0.679} \\*
   & Precision$\uparrow$ & 0.000 & 0.000 & 0.000 & 0.750 & 0.000 & 0.750 & 0.816 & \textbf{1.000} & \textbf{1.000} & \underline{0.879} \\*
   & F1$\uparrow$ & 0.000 & 0.000 & 0.000 & 0.188 & 0.000 & 0.188 & \underline{0.733} & 0.337 & 0.250 & \textbf{0.758} \\*
   & Accuracy$\uparrow$ & 0.500 & 0.500 & 0.500 & 0.554 & 0.500 & 0.554 & \underline{0.757} & 0.567 & 0.571 & \textbf{0.786} \\
  \cmidrule(lr){2-12}
\multirow{5}{*}{\parbox{1.4cm}{UK}} & ROC-AUC$\uparrow$ & \textbf{0.795} & 0.753 & 0.726 & \underline{0.781} & 0.767 & 0.722 & 0.676 & 0.753 & 0.642 & 0.691 \\*
   & Recall$\uparrow$ & 0.083 & 0.000 & 0.000 & 0.125 & 0.000 & 0.083 & \textbf{0.458} & 0.292 & 0.000 & \underline{0.333} \\*
   & Precision$\uparrow$ & 0.500 & 0.000 & 0.000 & \underline{0.750} & 0.000 & 0.500 & 0.713 & \textbf{0.792} & 0.000 & 0.708 \\*
   & F1$\uparrow$ & 0.143 & 0.000 & 0.000 & 0.214 & 0.000 & 0.143 & \textbf{0.546} & 0.411 & 0.000 & \underline{0.447} \\*
   & Accuracy$\uparrow$ & 0.542 & 0.500 & 0.500 & 0.562 & 0.500 & 0.542 & \textbf{0.621} & 0.512 & 0.500 & \underline{0.583} \\
  \cmidrule(lr){2-12}
\multirow{5}{*}{\parbox{1.4cm}{Hong Kong}} & ROC-AUC$\uparrow$ & \textbf{0.830} & \underline{0.813} & 0.791 & 0.797 & 0.810 & 0.776 & 0.784 & 0.762 & 0.779 & 0.791 \\*
   & Recall$\uparrow$ & 0.150 & 0.240 & 0.060 & 0.270 & 0.040 & 0.240 & \textbf{0.670} & 0.430 & 0.260 & \underline{0.650} \\*
   & Precision$\uparrow$ & 0.719 & \textbf{0.964} & 0.667 & \underline{0.938} & 0.750 & \textbf{0.964} & 0.749 & 0.834 & 0.931 & 0.738 \\*
   & F1$\uparrow$ & 0.244 & 0.384 & 0.110 & 0.417 & 0.075 & 0.384 & \textbf{0.702} & 0.567 & 0.403 & \underline{0.688} \\*
   & Accuracy$\uparrow$ & 0.570 & 0.615 & 0.525 & 0.625 & 0.520 & 0.615 & \textbf{0.712} & 0.661 & 0.620 & \underline{0.705} \\
  \cmidrule(lr){2-12}
\multirow{5}{*}{\parbox{1.4cm}{Indonesia}} & ROC-AUC$\uparrow$ & 0.579 & 0.579 & 0.620 & 0.597 & 0.589 & \textbf{0.666} & 0.626 & 0.590 & 0.607 & \underline{0.651} \\*
   & Recall$\uparrow$ & 0.036 & 0.036 & 0.000 & 0.107 & 0.000 & 0.107 & \underline{0.592} & 0.400 & 0.036 & \textbf{0.607} \\*
   & Precision$\uparrow$ & 0.250 & 0.125 & 0.000 & 0.500 & 0.000 & 0.375 & 0.577 & \underline{0.600} & 0.125 & \textbf{0.658} \\*
   & F1$\uparrow$ & 0.062 & 0.056 & 0.000 & 0.174 & 0.000 & 0.167 & \underline{0.579} & 0.451 & 0.056 & \textbf{0.626} \\*
   & Accuracy$\uparrow$ & 0.500 & 0.482 & 0.500 & 0.500 & 0.500 & 0.536 & \underline{0.614} & 0.578 & 0.500 & \textbf{0.625} \\
  \cmidrule(lr){2-12}
\multirow{5}{*}{\parbox{1.4cm}{India}} & ROC-AUC$\uparrow$ & 0.821 & 0.821 & \underline{0.825} & 0.816 & \textbf{0.837} & 0.807 & 0.816 & 0.763 & 0.808 & 0.802 \\*
   & Recall$\uparrow$ & 0.095 & 0.176 & 0.047 & 0.291 & 0.020 & 0.236 & \textbf{0.848} & 0.471 & 0.291 & \underline{0.791} \\*
   & Precision$\uparrow$ & 0.597 & \underline{0.821} & 0.562 & \textbf{0.866} & 0.292 & 0.811 & 0.722 & 0.791 & 0.812 & 0.717 \\*
   & F1$\uparrow$ & 0.160 & 0.287 & 0.087 & 0.425 & 0.038 & 0.366 & \textbf{0.777} & 0.589 & 0.426 & \underline{0.750} \\*
   & Accuracy$\uparrow$ & 0.537 & 0.573 & 0.517 & 0.625 & 0.505 & 0.591 & \textbf{0.759} & 0.638 & 0.611 & \underline{0.736} \\
\bottomrule
\end{tabular*}
\end{table*}

\begin{table*}[p]
\ContinuedFloat
\centering
\footnotesize\revisioncolor

\setlength{\tabcolsep}{2pt}
\renewcommand{\arraystretch}{1.04}
\caption[]{(continued) \textbf{Tier I --- full metric set by economy (LLM models).}
    Metrics are computed within each economy and horizon, then averaged
    equally over the four horizons.
    Recall, Precision, F1, and Accuracy use $\tau=0.5$.
    Bold and underline mark the best and second-best values per row,
    with ties at displayed precision.}
  
\begin{tabular*}{\textwidth}{@{\extracolsep{\fill}}llcccccccccc@{}}
  \toprule
  \textbf{Economy} & \textbf{Metric} & \makecell{\textbf{GPT-}\\\textbf{5.4}} & \makecell{\textbf{GPT-}\\\textbf{5.4-mini}} & \makecell{\textbf{Claude}\\\textbf{Opus}\\\textbf{4.6}} & \makecell{\textbf{Claude}\\\textbf{Sonnet}\\\textbf{4.6}} & \makecell{\textbf{Gemini}\\\textbf{3.1 Pro}} & \makecell{\textbf{Gemini}\\\textbf{3 Flash}} & \makecell{\textbf{DeepSeek}\\\textbf{V4-Pro}} & \makecell{\textbf{Llama 4}\\\textbf{Maverick}} & \makecell{\textbf{Qwen}\\\textbf{3.6-27B}} & \makecell{\textbf{Qwen3.5}\\\textbf{397B}\\\textbf{A17B}} \\
  \midrule
\multirow{5}{*}{\parbox{1.4cm}{Italy}} & ROC-AUC$\uparrow$ & \underline{0.906} & 0.812 & 0.781 & \underline{0.906} & 0.844 & 0.844 & 0.594 & 0.625 & \textbf{0.938} & 0.688 \\*
   & Recall$\uparrow$ & 0.000 & 0.000 & 0.000 & 0.000 & 0.000 & 0.000 & \underline{0.375} & 0.000 & 0.000 & \textbf{0.625} \\*
   & Precision$\uparrow$ & 0.000 & 0.000 & 0.000 & 0.000 & 0.000 & 0.000 & \underline{0.375} & 0.000 & 0.000 & \textbf{0.667} \\*
   & F1$\uparrow$ & 0.000 & 0.000 & 0.000 & 0.000 & 0.000 & 0.000 & \underline{0.375} & 0.000 & 0.000 & \textbf{0.617} \\*
   & Accuracy$\uparrow$ & \underline{0.500} & \underline{0.500} & \underline{0.500} & \underline{0.500} & \underline{0.500} & \underline{0.500} & \textbf{0.625} & \underline{0.500} & \underline{0.500} & \textbf{0.625} \\
  \cmidrule(lr){2-12}
\multirow{5}{*}{\parbox{1.4cm}{Japan}} & ROC-AUC$\uparrow$ & 0.469 & \textbf{0.594} & \textbf{0.594} & 0.406 & \underline{0.531} & \underline{0.531} & 0.469 & 0.469 & 0.469 & 0.469 \\*
   & Recall$\uparrow$ & \underline{0.000} & \underline{0.000} & \underline{0.000} & \underline{0.000} & \underline{0.000} & \underline{0.000} & \underline{0.000} & \underline{0.000} & \underline{0.000} & \textbf{0.125} \\*
   & Precision$\uparrow$ & \underline{0.000} & \underline{0.000} & \underline{0.000} & \underline{0.000} & \underline{0.000} & \underline{0.000} & \underline{0.000} & \underline{0.000} & \underline{0.000} & \textbf{0.250} \\*
   & F1$\uparrow$ & \underline{0.000} & \underline{0.000} & \underline{0.000} & \underline{0.000} & \underline{0.000} & \underline{0.000} & \underline{0.000} & \underline{0.000} & \underline{0.000} & \textbf{0.167} \\*
   & Accuracy$\uparrow$ & \textbf{0.500} & \textbf{0.500} & \textbf{0.500} & \textbf{0.500} & \textbf{0.500} & \textbf{0.500} & \underline{0.396} & 0.375 & \textbf{0.500} & \textbf{0.500} \\
  \cmidrule(lr){2-12}
\multirow{5}{*}{\parbox{1.4cm}{South Korea}} & ROC-AUC$\uparrow$ & 0.930 & 0.895 & 0.810 & 0.930 & 0.940 & 0.940 & 0.825 & \textbf{0.964} & \underline{0.960} & 0.935 \\*
   & Recall$\uparrow$ & 0.000 & 0.050 & 0.000 & 0.300 & 0.000 & 0.000 & 0.533 & \underline{0.625} & 0.100 & \textbf{0.850} \\*
   & Precision$\uparrow$ & 0.000 & 0.250 & 0.000 & 0.750 & 0.000 & 0.000 & 0.867 & \textbf{1.000} & 0.500 & \underline{0.908} \\*
   & F1$\uparrow$ & 0.000 & 0.083 & 0.000 & 0.429 & 0.000 & 0.000 & 0.637 & \underline{0.747} & 0.167 & \textbf{0.865} \\*
   & Accuracy$\uparrow$ & 0.500 & 0.525 & 0.500 & 0.650 & 0.500 & 0.500 & 0.717 & \underline{0.804} & 0.550 & \textbf{0.875} \\
  \cmidrule(lr){2-12}
\multirow{5}{*}{\parbox{1.4cm}{Mexico}} & ROC-AUC$\uparrow$ & 0.500 & 0.469 & 0.469 & 0.469 & 0.469 & \underline{0.531} & 0.438 & \textbf{0.656} & 0.469 & 0.500 \\*
   & Recall$\uparrow$ & 0.000 & 0.375 & 0.000 & 0.375 & 0.000 & 0.125 & 0.375 & \textbf{0.625} & 0.375 & \underline{0.500} \\*
   & Precision$\uparrow$ & 0.000 & 0.500 & 0.000 & 0.500 & 0.000 & 0.250 & 0.458 & \textbf{0.750} & \underline{0.625} & \textbf{0.750} \\*
   & F1$\uparrow$ & 0.000 & 0.417 & 0.000 & 0.417 & 0.000 & 0.167 & 0.392 & \textbf{0.667} & 0.458 & \underline{0.583} \\*
   & Accuracy$\uparrow$ & 0.438 & 0.562 & 0.500 & 0.562 & 0.438 & 0.500 & 0.542 & \textbf{0.688} & \underline{0.625} & \underline{0.625} \\
  \cmidrule(lr){2-12}
\multirow{5}{*}{\parbox{1.4cm}{Malaysia}} & ROC-AUC$\uparrow$ & 0.740 & 0.755 & 0.731 & \textbf{0.786} & 0.707 & 0.706 & 0.733 & 0.750 & 0.750 & \underline{0.767} \\*
   & Recall$\uparrow$ & 0.091 & 0.091 & 0.068 & 0.205 & 0.068 & 0.091 & \textbf{0.550} & 0.419 & 0.091 & \underline{0.432} \\*
   & Precision$\uparrow$ & \textbf{1.000} & \textbf{1.000} & 0.750 & \underline{0.938} & 0.750 & \textbf{1.000} & 0.830 & 0.846 & 0.875 & 0.831 \\*
   & F1$\uparrow$ & 0.167 & 0.167 & 0.125 & 0.326 & 0.125 & 0.167 & \textbf{0.596} & \underline{0.557} & 0.163 & 0.549 \\*
   & Accuracy$\uparrow$ & 0.545 & 0.545 & 0.534 & 0.591 & 0.534 & 0.545 & \textbf{0.698} & \underline{0.675} & 0.534 & 0.659 \\
  \cmidrule(lr){2-12}
\multirow{5}{*}{\parbox{1.4cm}{Sweden}} & ROC-AUC$\uparrow$ & 0.911 & 0.866 & 0.901 & \textbf{0.944} & \underline{0.934} & 0.880 & 0.890 & 0.819 & 0.889 & 0.894 \\*
   & Recall$\uparrow$ & 0.100 & 0.200 & 0.050 & 0.425 & 0.000 & 0.275 & \underline{0.767} & 0.648 & 0.200 & \textbf{0.850} \\*
   & Precision$\uparrow$ & 0.500 & 0.700 & 0.250 & \textbf{1.000} & 0.000 & \textbf{1.000} & 0.919 & \underline{0.925} & 0.875 & 0.830 \\*
   & F1$\uparrow$ & 0.161 & 0.300 & 0.083 & 0.580 & 0.000 & 0.419 & \underline{0.833} & 0.755 & 0.324 & \textbf{0.836} \\*
   & Accuracy$\uparrow$ & 0.550 & 0.588 & 0.525 & 0.713 & 0.500 & 0.637 & \textbf{0.846} & 0.759 & 0.588 & \underline{0.838} \\
  \cmidrule(lr){2-12}
\multirow{5}{*}{\parbox{1.4cm}{Singapore}} & ROC-AUC$\uparrow$ & 0.486 & 0.500 & 0.458 & 0.431 & \underline{0.514} & 0.417 & 0.444 & \textbf{0.715} & \underline{0.514} & 0.458 \\*
   & Recall$\uparrow$ & 0.000 & 0.000 & 0.000 & 0.000 & 0.000 & 0.000 & \textbf{0.208} & \underline{0.083} & 0.000 & \underline{0.083} \\*
   & Precision$\uparrow$ & 0.000 & 0.000 & 0.000 & 0.000 & 0.000 & 0.000 & \textbf{0.500} & 0.125 & 0.000 & \underline{0.250} \\*
   & F1$\uparrow$ & 0.000 & 0.000 & 0.000 & 0.000 & 0.000 & 0.000 & \textbf{0.292} & 0.100 & 0.000 & \underline{0.125} \\*
   & Accuracy$\uparrow$ & \underline{0.500} & 0.458 & \underline{0.500} & 0.417 & \underline{0.500} & \underline{0.500} & \textbf{0.512} & 0.458 & 0.458 & 0.417 \\
  \cmidrule(lr){2-12}
\multirow{5}{*}{\parbox{1.4cm}{Thailand}} & ROC-AUC$\uparrow$ & 0.837 & 0.816 & 0.878 & 0.860 & \textbf{0.921} & 0.811 & 0.793 & 0.804 & \underline{0.885} & 0.872 \\*
   & Recall$\uparrow$ & 0.179 & 0.250 & 0.143 & 0.429 & 0.071 & 0.214 & 0.650 & \underline{0.690} & 0.286 & \textbf{0.714} \\*
   & Precision$\uparrow$ & 0.750 & \textbf{1.000} & \textbf{1.000} & \textbf{1.000} & 0.500 & \textbf{1.000} & \underline{0.887} & \underline{0.887} & \textbf{1.000} & \underline{0.887} \\*
   & F1$\uparrow$ & 0.285 & 0.396 & 0.250 & 0.576 & 0.125 & 0.347 & 0.748 & \underline{0.771} & 0.435 & \textbf{0.788} \\*
   & Accuracy$\uparrow$ & 0.589 & 0.625 & 0.571 & 0.714 & 0.536 & 0.607 & \underline{0.780} & 0.757 & 0.643 & \textbf{0.804} \\
  \cmidrule(lr){2-12}
\multirow{5}{*}{\parbox{1.4cm}{USA}} & ROC-AUC$\uparrow$ & \underline{0.831} & \textbf{0.836} & 0.827 & \underline{0.831} & 0.778 & 0.789 & 0.812 & 0.757 & 0.790 & 0.823 \\*
   & Recall$\uparrow$ & 0.043 & 0.130 & 0.014 & 0.226 & 0.000 & 0.149 & \underline{0.708} & 0.356 & 0.178 & \textbf{0.712} \\*
   & Precision$\uparrow$ & 0.604 & \textbf{0.908} & 0.625 & 0.853 & 0.000 & \underline{0.873} & 0.775 & 0.795 & 0.846 & 0.780 \\*
   & F1$\uparrow$ & 0.081 & 0.224 & 0.028 & 0.348 & 0.000 & 0.253 & \underline{0.739} & 0.491 & 0.287 & \textbf{0.744} \\*
   & Accuracy$\uparrow$ & 0.517 & 0.558 & 0.505 & 0.594 & 0.500 & 0.562 & \underline{0.749} & 0.611 & 0.571 & \textbf{0.755} \\
\bottomrule
\end{tabular*}
\end{table*}

\subsection{Results by Economy (ML Models)}
Table~\ref{tab:l1_ml_by_econ} reports Tier~I performance across economies for traditional ML methods. Tree-based ensembles, particularly XGBoost and LightGBM, achieve strong ROC-AUC across many markets, supporting the effectiveness of structured tabular learning for corporate default-risk prediction. XGBoost leads in Canada, Sweden, and the USA, while LightGBM leads in France. These patterns are consistent with the view that mature financial environments and more standardized reporting can support the extraction of \mbox{structured credit-risk signals.}

Substantial cross-economy heterogeneity nevertheless remains visible. Japan is challenging across the ML baselines, with ROC-AUC between $0.438$ and $0.500$ and limited default detection. Singapore also has comparatively weak ranking performance, although Logistic Regression attains F1 $0.601$. Thus, the difficulty of an economy depends partly on the evaluation metric. Differences in financial distress visibility, accounting practices, and sample composition may contribute to these patterns; small economy-level samples also make individual rankings sensitive to a~few~observations.

Logistic Regression remains competitive against more flexible ensembles in some markets, achieving the highest ML ROC-AUC in the UK ($0.785$) and Mexico ($0.625$). This suggests that greater model complexity does not consistently improve the use of economy-specific credit-risk information. CatBoost adds another competitive boosting baseline, particularly in Brazil and Italy, although these economies have small test samples.

These results support economy-level evaluation alongside aggregate metrics, with attention to small samples and market differences.

\begin{table*}[p]
\centering
\caption{\textbf{Tier I --- full metric set by economy (ML models).}
Metrics are averaged equally over the four horizons and three training seeds.
Threshold-dependent metrics use $\tau=0.5$.
Bold and underline indicate the best and second-best values within each economy and metric, including ties.}
\label{tab:l1_ml_by_econ}
\begin{minipage}[t]{0.49\textwidth}
\vspace{0pt}
\centering
\footnotesize\revisioncolor
\setlength{\tabcolsep}{0.85pt}
\renewcommand{\arraystretch}{1.04}
\begin{tabular*}{\linewidth}{@{\extracolsep{\fill}}llccccc@{}}

\toprule
  \textbf{Economy} & \textbf{Metric} & \makecell{\textbf{Logistic}} & \makecell{\textbf{Random}\\\textbf{Forest}} & \makecell{\textbf{XG}\\\textbf{Boost}} & \makecell{\textbf{Light}\\\textbf{GBM}} & \makecell{\textbf{Cat}\\\textbf{Boost}} \\
  \midrule
\multirow{5}{*}{\parbox{1.31cm}{Brazil}} & ROC-AUC$\uparrow$ & 0.750 & \textbf{1.000} & \underline{0.938} & 0.917 & \textbf{1.000} \\*
   & Recall$\uparrow$ & 0.000 & \underline{0.250} & \textbf{0.542} & \underline{0.250} & \underline{0.250} \\*
   & Precision$\uparrow$ & 0.000 & \underline{0.250} & \textbf{0.667} & \underline{0.250} & \underline{0.250} \\*
   & F1$\uparrow$ & 0.000 & \underline{0.250} & \textbf{0.583} & \underline{0.250} & \underline{0.250} \\*
   & Accuracy$\uparrow$ & 0.438 & \underline{0.625} & \textbf{0.771} & \underline{0.625} & \underline{0.625} \\
  \cmidrule(lr){2-7}
\multirow{5}{*}{\parbox{1.31cm}{Canada}} & ROC-AUC$\uparrow$ & 0.774 & 0.887 & \textbf{0.897} & \underline{0.892} & 0.873 \\*
   & Recall$\uparrow$ & \underline{0.729} & 0.562 & \textbf{0.750} & 0.424 & 0.438 \\*
   & Precision$\uparrow$ & 0.727 & \underline{0.841} & 0.825 & \textbf{0.854} & 0.833 \\*
   & F1$\uparrow$ & \underline{0.719} & 0.620 & \textbf{0.769} & 0.475 & 0.463 \\*
   & Accuracy$\uparrow$ & \underline{0.729} & 0.698 & \textbf{0.802} & 0.649 & 0.653 \\
  \cmidrule(lr){2-7}
\multirow{5}{*}{\parbox{1.31cm}{China}} & ROC-AUC$\uparrow$ & 0.709 & \underline{0.808} & \textbf{0.814} & 0.797 & 0.799 \\*
   & Recall$\uparrow$ & \textbf{0.765} & 0.200 & \underline{0.433} & 0.183 & 0.232 \\*
   & Precision$\uparrow$ & 0.636 & 0.840 & \underline{0.845} & \textbf{0.897} & 0.572 \\*
   & F1$\uparrow$ & \textbf{0.690} & 0.291 & \underline{0.558} & 0.247 & 0.304 \\*
   & Accuracy$\uparrow$ & \underline{0.652} & 0.587 & \textbf{0.674} & 0.571 & 0.589 \\
  \cmidrule(lr){2-7}
\multirow{5}{*}{\parbox{1.31cm}{Germany}} & ROC-AUC$\uparrow$ & 0.660 & \textbf{0.714} & 0.691 & 0.694 & \underline{0.703} \\*
   & Recall$\uparrow$ & \textbf{0.500} & 0.281 & \underline{0.385} & 0.250 & 0.219 \\*
   & Precision$\uparrow$ & 0.655 & \underline{0.938} & 0.645 & \textbf{0.944} & 0.678 \\*
   & F1$\uparrow$ & \textbf{0.525} & 0.403 & \underline{0.464} & 0.372 & 0.314 \\*
   & Accuracy$\uparrow$ & 0.594 & \textbf{0.625} & 0.594 & \underline{0.615} & 0.594 \\
  \cmidrule(lr){2-7}
\multirow{5}{*}{\parbox{1.31cm}{Spain}} & ROC-AUC$\uparrow$ & 0.875 & \textbf{0.938} & \textbf{0.938} & \underline{0.917} & 0.896 \\*
   & Recall$\uparrow$ & \underline{0.750} & \underline{0.750} & \textbf{0.875} & 0.667 & 0.583 \\*
   & Precision$\uparrow$ & 0.792 & \underline{0.806} & 0.764 & \textbf{0.917} & 0.556 \\*
   & F1$\uparrow$ & 0.700 & 0.747 & \textbf{0.808} & \underline{0.750} & 0.539 \\*
   & Accuracy$\uparrow$ & 0.688 & 0.750 & \underline{0.792} & \textbf{0.833} & 0.688 \\
  \cmidrule(lr){2-7}
\multirow{5}{*}{\parbox{1.31cm}{France}} & ROC-AUC$\uparrow$ & 0.816 & 0.946 & \underline{0.966} & \textbf{0.973} & 0.937 \\*
   & Recall$\uparrow$ & \underline{0.464} & 0.393 & \textbf{0.607} & 0.405 & 0.381 \\*
   & Precision$\uparrow$ & 0.608 & \underline{0.750} & \textbf{0.969} & 0.635 & 0.469 \\*
   & F1$\uparrow$ & \underline{0.526} & 0.463 & \textbf{0.703} & 0.446 & 0.405 \\*
   & Accuracy$\uparrow$ & 0.679 & \underline{0.696} & \textbf{0.786} & 0.685 & 0.673 \\
  \cmidrule(lr){2-7}
\multirow{5}{*}{\parbox{1.31cm}{UK}} & ROC-AUC$\uparrow$ & \textbf{0.785} & 0.685 & 0.694 & 0.701 & \underline{0.720} \\*
   & Recall$\uparrow$ & \textbf{0.458} & 0.097 & \underline{0.292} & 0.125 & 0.125 \\*
   & Precision$\uparrow$ & \textbf{0.726} & 0.133 & \underline{0.567} & 0.150 & 0.150 \\*
   & F1$\uparrow$ & \textbf{0.503} & 0.112 & \underline{0.372} & 0.136 & 0.136 \\*
   & Accuracy$\uparrow$ & \textbf{0.604} & 0.479 & \underline{0.549} & 0.500 & 0.500 \\
  \cmidrule(lr){2-7}
\multirow{5}{*}{\parbox{1.31cm}{Hong Kong}} & ROC-AUC$\uparrow$ & 0.740 & 0.780 & \underline{0.801} & \textbf{0.809} & 0.787 \\*
   & Recall$\uparrow$ & \textbf{0.740} & 0.360 & \underline{0.547} & 0.300 & 0.330 \\*
   & Precision$\uparrow$ & 0.624 & \underline{0.858} & 0.797 & \textbf{0.879} & 0.644 \\*
   & F1$\uparrow$ & \textbf{0.676} & 0.419 & \underline{0.624} & 0.357 & 0.370 \\*
   & Accuracy$\uparrow$ & \underline{0.645} & 0.635 & \textbf{0.707} & 0.620 & 0.628 \\
  \cmidrule(lr){2-7}
\multirow{5}{*}{\parbox{1.31cm}{Indonesia}} & ROC-AUC$\uparrow$ & 0.577 & \textbf{0.658} & 0.624 & \underline{0.655} & 0.653 \\*
   & Recall$\uparrow$ & \textbf{0.321} & 0.250 & \underline{0.298} & 0.179 & 0.214 \\*
   & Precision$\uparrow$ & \underline{0.500} & 0.345 & \textbf{0.505} & 0.145 & 0.281 \\*
   & F1$\uparrow$ & \textbf{0.381} & 0.279 & \underline{0.343} & 0.160 & 0.222 \\*
   & Accuracy$\uparrow$ & 0.500 & \textbf{0.554} & \underline{0.542} & 0.500 & 0.536 \\
  \cmidrule(lr){2-7}
\multirow{5}{*}{\parbox{1.31cm}{India}} & ROC-AUC$\uparrow$ & 0.684 & 0.825 & \textbf{0.835} & \underline{0.829} & 0.805 \\*
   & Recall$\uparrow$ & \textbf{0.561} & 0.369 & \underline{0.527} & 0.286 & 0.311 \\*
   & Precision$\uparrow$ & \underline{0.619} & 0.581 & \textbf{0.765} & 0.383 & 0.407 \\*
   & F1$\uparrow$ & \underline{0.586} & 0.407 & \textbf{0.600} & 0.310 & 0.345 \\*
   & Accuracy$\uparrow$ & 0.611 & \underline{0.640} & \textbf{0.679} & 0.600 & 0.617 \\
\bottomrule
\end{tabular*}
\end{minipage}\hfill
\begin{minipage}[t]{0.49\textwidth}
\vspace{0pt}
\centering
\footnotesize\revisioncolor
\setlength{\tabcolsep}{0.85pt}
\renewcommand{\arraystretch}{1.04}
\begin{tabular*}{\linewidth}{@{\extracolsep{\fill}}llccccc@{}}

\toprule
  \textbf{Economy} & \textbf{Metric} & \makecell{\textbf{Logistic}} & \makecell{\textbf{Random}\\\textbf{Forest}} & \makecell{\textbf{XG}\\\textbf{Boost}} & \makecell{\textbf{Light}\\\textbf{GBM}} & \makecell{\textbf{Cat}\\\textbf{Boost}} \\
  \midrule
\multirow{5}{*}{\parbox{1.31cm}{Italy}} & ROC-AUC$\uparrow$ & 0.938 & 0.875 & 0.938 & \underline{0.958} & \textbf{1.000} \\*
   & Recall$\uparrow$ & \textbf{0.625} & 0.375 & \underline{0.417} & 0.375 & \underline{0.417} \\*
   & Precision$\uparrow$ & \textbf{0.625} & 0.500 & \underline{0.583} & 0.500 & 0.500 \\*
   & F1$\uparrow$ & \textbf{0.583} & 0.417 & \underline{0.472} & 0.417 & 0.444 \\*
   & Accuracy$\uparrow$ & \underline{0.688} & \underline{0.688} & \textbf{0.708} & \underline{0.688} & \textbf{0.708} \\
  \cmidrule(lr){2-7}
\multirow{5}{*}{\parbox{1.31cm}{Japan}} & ROC-AUC$\uparrow$ & \textbf{0.500} & \underline{0.438} & \underline{0.438} & \textbf{0.500} & \underline{0.438} \\*
   & Recall$\uparrow$ & \textbf{0.125} & \underline{0.000} & \underline{0.000} & \underline{0.000} & \underline{0.000} \\*
   & Precision$\uparrow$ & \textbf{0.125} & \underline{0.000} & \underline{0.000} & \underline{0.000} & \underline{0.000} \\*
   & F1$\uparrow$ & \textbf{0.125} & \underline{0.000} & \underline{0.000} & \underline{0.000} & \underline{0.000} \\*
   & Accuracy$\uparrow$ & \textbf{0.438} & \textbf{0.438} & \textbf{0.438} & \textbf{0.438} & \textbf{0.438} \\
  \cmidrule(lr){2-7}
\multirow{5}{*}{\parbox{1.31cm}{South Korea}} & ROC-AUC$\uparrow$ & 0.690 & \textbf{0.923} & 0.890 & \underline{0.907} & 0.903 \\*
   & Recall$\uparrow$ & \textbf{0.350} & 0.300 & \underline{0.333} & 0.300 & 0.200 \\*
   & Precision$\uparrow$ & \underline{0.917} & \textbf{1.000} & \textbf{1.000} & \textbf{1.000} & 0.750 \\*
   & F1$\uparrow$ & \textbf{0.494} & 0.438 & \underline{0.477} & 0.438 & 0.310 \\*
   & Accuracy$\uparrow$ & \underline{0.650} & \underline{0.650} & \textbf{0.667} & \underline{0.650} & 0.600 \\
  \cmidrule(lr){2-7}
\multirow{5}{*}{\parbox{1.31cm}{Mexico}} & ROC-AUC$\uparrow$ & \textbf{0.625} & 0.562 & \underline{0.583} & \underline{0.583} & 0.562 \\*
   & Recall$\uparrow$ & \textbf{0.375} & \underline{0.250} & \underline{0.250} & \underline{0.250} & \underline{0.250} \\*
   & Precision$\uparrow$ & \underline{0.333} & 0.250 & \textbf{0.375} & \textbf{0.375} & \textbf{0.375} \\*
   & F1$\uparrow$ & \textbf{0.350} & 0.250 & \underline{0.292} & \underline{0.292} & \underline{0.292} \\*
   & Accuracy$\uparrow$ & 0.438 & \underline{0.500} & \textbf{0.562} & \textbf{0.562} & \textbf{0.562} \\
  \cmidrule(lr){2-7}
\multirow{5}{*}{\parbox{1.31cm}{Malaysia}} & ROC-AUC$\uparrow$ & 0.729 & 0.742 & \textbf{0.772} & 0.758 & \underline{0.771} \\*
   & Recall$\uparrow$ & \textbf{0.659} & 0.250 & \underline{0.455} & 0.280 & 0.242 \\*
   & Precision$\uparrow$ & \underline{0.690} & 0.556 & \textbf{0.738} & 0.592 & 0.335 \\*
   & F1$\uparrow$ & \textbf{0.663} & 0.308 & \underline{0.556} & 0.351 & 0.280 \\*
   & Accuracy$\uparrow$ & \textbf{0.682} & 0.557 & \underline{0.640} & 0.606 & 0.561 \\
  \cmidrule(lr){2-7}
\multirow{5}{*}{\parbox{1.31cm}{Sweden}} & ROC-AUC$\uparrow$ & 0.807 & 0.942 & \textbf{0.960} & \underline{0.955} & 0.928 \\*
   & Recall$\uparrow$ & \underline{0.625} & 0.483 & \textbf{0.767} & 0.342 & 0.400 \\*
   & Precision$\uparrow$ & \underline{0.754} & 0.692 & \textbf{0.941} & 0.688 & 0.609 \\*
   & F1$\uparrow$ & \underline{0.665} & 0.510 & \textbf{0.815} & 0.384 & 0.421 \\*
   & Accuracy$\uparrow$ & 0.688 & \underline{0.704} & \textbf{0.846} & 0.633 & 0.662 \\
  \cmidrule(lr){2-7}
\multirow{5}{*}{\parbox{1.31cm}{Singapore}} & ROC-AUC$\uparrow$ & 0.417 & \underline{0.574} & 0.537 & 0.500 & \textbf{0.583} \\*
   & Recall$\uparrow$ & \textbf{0.667} & 0.167 & \underline{0.417} & 0.250 & 0.222 \\*
   & Precision$\uparrow$ & \textbf{0.558} & 0.167 & \underline{0.424} & 0.150 & 0.181 \\*
   & F1$\uparrow$ & \textbf{0.601} & 0.167 & \underline{0.409} & 0.188 & 0.198 \\*
   & Accuracy$\uparrow$ & \underline{0.542} & 0.500 & \textbf{0.569} & 0.500 & 0.528 \\
  \cmidrule(lr){2-7}
\multirow{5}{*}{\parbox{1.31cm}{Thailand}} & ROC-AUC$\uparrow$ & 0.776 & 0.854 & \underline{0.869} & \textbf{0.874} & 0.867 \\*
   & Recall$\uparrow$ & 0.393 & \underline{0.405} & \textbf{0.619} & 0.357 & 0.333 \\*
   & Precision$\uparrow$ & \textbf{1.000} & \underline{0.976} & 0.938 & \textbf{1.000} & 0.750 \\*
   & F1$\uparrow$ & \underline{0.544} & 0.511 & \textbf{0.736} & 0.467 & 0.417 \\*
   & Accuracy$\uparrow$ & \underline{0.696} & 0.690 & \textbf{0.792} & 0.679 & 0.667 \\
  \cmidrule(lr){2-7}
\multirow{5}{*}{\parbox{1.31cm}{USA}} & ROC-AUC$\uparrow$ & 0.804 & 0.872 & \textbf{0.898} & \underline{0.888} & 0.864 \\*
   & Recall$\uparrow$ & \underline{0.510} & 0.389 & \textbf{0.636} & 0.370 & 0.399 \\*
   & Precision$\uparrow$ & 0.744 & \underline{0.863} & 0.852 & \textbf{0.904} & 0.807 \\*
   & F1$\uparrow$ & \underline{0.580} & 0.455 & \textbf{0.704} & 0.422 & 0.456 \\*
   & Accuracy$\uparrow$ & \underline{0.671} & 0.651 & \textbf{0.760} & 0.650 & 0.651 \\
\bottomrule
\end{tabular*}
\end{minipage}
\end{table*}

\section{Tier III Case Study}
\label{app:tier3_case}
Case L3-039 illustrates why Tier~III evaluates categorical judgments, reference PD agreement, and internal consistency separately. It concerns an anonymized Singapore real estate firm observed in April 2019. We examine the archived Claude Opus 4.6 response.

\paragraph{Supplied input.}
The prompt identifies the economy, industry, and fiscal year (2019). \rev{Appendix~\ref{app:prompt} gives its full wording.} Financial inputs are net income/assets ($-0.07\%$), debt/assets ($62.50\%$), cash/assets ($10.74\%$), relative size (1.89), market-to-book ratio (0.83), and equity-return volatility (0.216). \rev{Macro inputs are the stock-index return ($-8.41\%$), 3-month interest rate (supplied as $+2.00$ percentage points), GDP quarterly growth ($0.75\%$), and quarterly changes in unemployment ($+0.10$ percentage points) and CPI ($+0.79$ index points, shown as $+0.79$ pp in the prompt).}

\paragraph{Model response and scores.}
The report recognizes competing signals: ``cash-to-assets (10.74\%) provides a near-term liquidity cushion,'' whereas ``debt-to-assets at 62.5\% is stretched.'' Table~\ref{tab:tier3_case039} reproduces its structured predictions alongside the targets. All four categorical answers match, including the downgrade direction (reference transition: BB$\rightarrow$B). Investment-grade classification, letter rating, and migration each receive 10/10, but PD agreement and PD--rating consistency each receive 0/10. The saved GPT-6.1 Sol narrative scores are 12/20 for risk drivers, 8/10 for industry adjustment, and 6/10 for~macroeconomic~adjustment. Default-event balanced accuracy is evaluated across cases, not assigned as an individual~case~score.

\begin{table}[!t]
\centering
\footnotesize\revisioncolor
\setlength{\tabcolsep}{3pt}
\renewcommand{\arraystretch}{1.08}
\begin{tabular*}{\linewidth}{@{\extracolsep{\fill}}lrr@{}}
\toprule
\textbf{Output} & \textbf{Model} & \textbf{Target} \\
\midrule
12-month default & No & No \\
Investment-grade status & Speculative & Speculative \\
Letter rating & BB & BB \\
12-month migration & Downgrade & Downgrade \\
\midrule
\textbf{Horizon} & \textbf{Model PD} & \textbf{Reference PD} \\
\midrule
1 month & 0.5\% & 0.03041054\% \\
3 months & 1.2\% & 0.10096690\% \\
6 months & 2.5\% & 0.22821029\% \\
12 months & 4.5\% & 0.53525440\% \\
\bottomrule
\end{tabular*}
\caption{\textbf{Case L3-039: correct categorical judgments with inconsistent quantitative outputs.} The default target is an observed event; ratings, migration, and PDs are reference targets. \rev{PDs are percentages.}}
\label{tab:tier3_case039}
\end{table}

\paragraph{Interpretation.}
The predicted PDs are 8.4--16.4 times the reference values. The 12-month prediction of 4.5\% also lies outside the 0.281\%--1.005\% interval associated with the model's BB rating under the benchmark's rating--PD mapping. This inconsistency concerns the rating and PD; a ``No'' default prediction is compatible with a nonzero probability. \rev{The model-based reference PDs allow us to measure disagreement.} \rev{Calibration requires observations across many cases.} As a selected illustration, it does not establish how frequently these errors occur. It shows why correct categorical answers alone are insufficient to assess an integrated~credit~report.

\begingroup
\revisioncolor
\section{Tier III reference and judge analyses}
\label{app:validation}

\subsection{Reference PDs and event prevalence}
\label{app:brier}

We evaluate the 12-month NUS-CRI reference PD against realized default independently of the generated reports. Its ROC-AUC is 0.8775 on the 700 cases. For context, \citet[Section~4.2 and Table~B.1]{nuscri2023technical} report one-year in-sample ROC-AUCs of 0.878--0.928 across four calibration groups. Those estimates use different populations and sampling designs.

Let $p_i$ be the reference PD and $y_i$ the 12-month default indicator. We compute the mean squared error separately for each outcome,
\begin{equation}
  e_y = \frac{1}{n_y}\sum_{i:y_i=y}(p_i-y)^2 .
\end{equation}
The 200 default cases have $e_1=0.856937$, and the 500 other cases have $e_0=0.000233$. At an assumed default share $\pi$, the reweighted Brier score is
\begin{equation}
   B(\pi)=\pi e_1+(1-\pi)e_0 .
\end{equation}
A constant forecast of $\pi$ has score $\pi(1-\pi)$ under the same weights. We keep individual predictions and the two conditional errors fixed, varying only the default share (Table~\ref{tab:brier}). The alternative shares illustrate why the comparison changes with case mix. Assessing population calibration would require a representative sample or credible inclusion probabilities for the target population.

\begin{table}[htbp]
\revisedfloat
\centering
\caption{\textbf{Brier score by default share.} Lower is better. Only the last row uses the observed Tier~III mix.}
\label{tab:brier}
\footnotesize
\begin{tabular*}{\linewidth}{@{\extracolsep{\fill}}lrr@{}}
\toprule
Default share & Reference PD & Constant $\pi$ \\
\midrule
1\% & 0.00880 & 0.00990 \\
5\% & 0.04307 & 0.04750 \\
10\% & 0.08590 & 0.09000 \\
200/700 & 0.24501 & 0.20408 \\
\bottomrule
\end{tabular*}
\end{table}

\subsection{Agreement on narrative scoring}
\label{app:judges}

\paragraph{Validation sample.}
Professional credit analysts scored 50 reports from each of ten models on the 40-point narrative rubric. The 500 reports cover distinct cases without a subsequent 12-month default. Each report has one analyst score, so this comparison measures judge--analyst agreement and cannot establish inter-analyst reliability.

\begin{table*}[tp]
\revisedfloat
\centering
\caption{\textbf{Narrative scores on 500 reports.} Scores are means out of 40. Spearman correlations compare each judge with analysts on the same reports. Each model contributes 50 different cases. The pooled row uses all \mbox{500 paired scores.}}
\label{tab:judges}
\footnotesize
\setlength{\tabcolsep}{3pt}
\renewcommand{\arraystretch}{1.12}
\begin{tabular*}{\textwidth}{@{\extracolsep{\fill}}lrrrrr@{}}
\toprule
 & \multicolumn{3}{c}{\textbf{Mean narrative score}} & \multicolumn{2}{c}{\textbf{Spearman $\rho$ with analysts}} \\
\cmidrule(lr){2-4}\cmidrule(lr){5-6}
\textbf{Generating model} & Analyst & GPT-6.1 Sol & GPT-4o & GPT-6.1 Sol & GPT-4o \\
\midrule
GPT-5.4 & 30.82 & 28.42 & 32.56 & 0.761 & 0.707 \\
GPT-5.4-mini & 29.18 & 27.24 & 30.80 & 0.663 & 0.852 \\
Claude Opus 4.6 & 30.88 & 27.80 & 33.40 & 0.681 & 0.608 \\
Claude Sonnet 4.6 & 29.76 & 27.36 & 32.18 & 0.507 & 0.698 \\
Gemini 3.1 Pro & 29.64 & 27.16 & 31.68 & 0.765 & 0.796 \\
Gemini 3 Flash & 29.26 & 27.72 & 30.12 & 0.791 & 0.836 \\
DeepSeek-V4-Pro & 27.00 & 25.16 & 28.28 & 0.513 & 0.800 \\
Llama 4 Maverick & 23.18 & 21.64 & 24.72 & 0.537 & 0.800 \\
Qwen3.6-27B & 28.22 & 26.68 & 29.22 & 0.822 & 0.908 \\
Qwen3.5-397B-A17B & 26.42 & 25.44 & 26.64 & 0.763 & 0.782 \\
\midrule
Pooled & 28.44 & 26.46 & 29.96 & 0.744 & 0.849 \\
\bottomrule
\end{tabular*}
\end{table*}

\paragraph{Score levels and rankings.}
Table~\ref{tab:judges} compares GPT-6.1 Sol and GPT-4o against analyst scores. Relative to the analyst scores, the mean absolute errors are 2.76 points for GPT-6.1 Sol and 2.50 for GPT-4o. The two judges differ by 4.55 points on average in absolute terms. Their report-level rank correlation is 0.540, compared with 0.891 for the ten model means. Agreement on an aggregate ranking can therefore coexist with disagreement on individual reports. Both judges are from OpenAI. Their comparison does not test robustness \mbox{across judge providers.}

\paragraph{Generator and judge provider.}
The primary judge's mean signed difference from the analyst score is $-2.170$ points on the 100 reports from the two OpenAI generators and $-1.925$ on the 400 reports from other generators. We observe no positive within-provider premium in these means. Differences in cases and report content preclude attributing the contrast to provider identity.

\paragraph{Separate comparison on common cases.}
In a separate sensitivity analysis, GPT-4o and GPT-5.5 scored the same reports. Each of ten generators covered the same 100 cases, giving 1,000 paired scores. The two judges produced the same ordering of mean narrative scores across generators ($\rho=1.000$), but agreement on individual reports was lower ($\rho=0.661$, MAE 3.36). Report-level correlations were 0.730 for driver reasoning, 0.456 for industry adjustment, and 0.267 for~macroeconomic~adjustment.
\par\endgroup

\begingroup
\revisioncolor
\section{Tier III prompt for case L3-039}
\label{app:prompt}
We reproduce the role, instructions, and case fields from the archived prompt for Appendix~\ref{app:tier3_case}. The headings and line breaks are typeset for readability. The archived prompt uses the field labels \emph{GICS} for industry and \emph{Debt to total assets} for leverage. The data dictionary specifies BICS sectors and total liabilities divided by total assets. The prompt describes relative size using a past-year median and gives the CPI change in percentage points. The data use the median for the same economy and month and changes in CPI index points. Market-to-book is the sum of market capitalization and total liabilities divided by total assets. We retain the \mbox{prompt wording below.}

\begingroup
\small\raggedright
\setlength{\parindent}{0pt}
\setlength{\parskip}{1pt}

\smallskip\textbf{System Role}\par\nopagebreak
You are a senior credit analyst. Assess the anonymized firm using ONLY the structured data provided below.\par

\smallskip\textbf{Rules}\par\nopagebreak
{\hangindent=1em\makebox[1em][l]{\textbullet}Do NOT infer company identity.\par}
{\hangindent=1em\makebox[1em][l]{\textbullet}Use only provided inputs (no external knowledge).\par}
{\hangindent=1em\makebox[1em][l]{\textbullet}Follow output format STRICTLY.\par}

\smallskip\textbf{Default Definition}\par\nopagebreak
A default event refers to any of the following:\par
{\hangindent=1em\makebox[1em][l]{\textbullet}Bankruptcy filing, receivership, administration, liquidation, or any other legal impediment to the timely settlement of interest \mbox{and/or principal payments.}\par}
{\hangindent=1em\makebox[1em][l]{\textbullet}A missed or delayed payment of interest and/or principal, excluding delayed payments made within a grace period.\par}
{\hangindent=1em\makebox[1em][l]{\textbullet}Debt restructuring or distressed exchange, where debt holders are offered a new security or package of securities that results in a diminished financial obligation.\par}

\smallskip\textbf{Variable Definitions}\par\nopagebreak
Some variables use non-standard definitions:\par
{\hangindent=1em\makebox[1em][l]{\textbullet}Relative Size: Firm's market capitalization divided by the median market capitalization of firms in the same economy over the past year.\par}
{\hangindent=1em\makebox[1em][l]{\textbullet}Equity-return volatility: Standard deviation of the firm's residual returns from a CAPM regression \mbox{(i.e., idiosyncratic volatility).}\par}

\smallskip\textbf{Credit Rating Definition}\par\nopagebreak
Credit ratings represent relative default risk over \mbox{a 12-month horizon.}\par
Rating scale (best to worst):\par
AAA, AA, A, BBB, BB, B, CCC, CC, C\par
Investment grade: BBB and above\par
Speculative grade: BB and below\par

\smallskip\textbf{Task}\par\nopagebreak
Write a concise (\textasciitilde{}150-200 words) credit assessment:\par
\textbf{1. Default Assessment (12M Event)}\par\nopagebreak
Based on the provided information, determine whether the firm will default within the next 12 months (Yes / No).\par
This is a binary event prediction and should be consistent with your overall risk assessment.\par
Do NOT state the final Yes/No answer in the narrative; provide it only in the \mbox{final output format.}\par
\textbf{2. Drivers (Good vs Bad)}\par\nopagebreak
{\hangindent=1em\makebox[1em][l]{\textbullet}Evaluate across six dimensions:\par}
Profitability, Leverage, Liquidity, Size, Valuation, Volatility\par
{\hangindent=1em\makebox[1em][l]{\textbullet}Clearly separate positive and negative signals \mbox{with brief reasoning.}\par}
{\hangindent=1em\makebox[1em][l]{\textbullet}Use all provided financial ratios.\par}
\textbf{3. Sector Adjustment}\par\nopagebreak
{\hangindent=1em\makebox[1em][l]{\textbullet}Use sector characteristics (e.g., regulation, capital intensity, cash-flow stability, refinancing needs).\par}
{\hangindent=1em\makebox[1em][l]{\textbullet}State whether key drivers are more concerning / less concerning / typical.\par}
\textbf{4. Macro Adjustment}\par\nopagebreak
{\hangindent=1em\makebox[1em][l]{\textbullet}Select 1-2 most relevant macro variables.\par}
{\hangindent=1em\makebox[1em][l]{\textbullet}Explain transmission channel $\rightarrow$ impact on credit risk (increase / decrease / neutral).\par}
Your response MUST contain the following five sections in this exact order:\par
1. DEFAULT ASSESSMENT:\par
2. DRIVERS:\par
3. SECTOR ADJUSTMENT:\par
4. MACRO ADJUSTMENT:\par
5. FINAL OUTPUT:\par
Formatting requirements for the narrative report:\par
{\hangindent=1em\makebox[1em][l]{\textbullet}The four narrative sections together should be about 150-200 words in total.\par}
{\hangindent=1em\makebox[1em][l]{\textbullet}Each section must contain 1-3 \mbox{compact analytical sentences.}\par}
{\hangindent=1em\makebox[1em][l]{\textbullet}DEFAULT ASSESSMENT: must discuss 12M default risk, but must NOT reveal the final Yes/No label.\par}
{\hangindent=1em\makebox[1em][l]{\textbullet}DRIVERS: must clearly separate negative and positive signals across Profitability, Leverage, Liquidity, Size, Valuation, and Volatility.\par}
{\hangindent=1em\makebox[1em][l]{\textbullet}SECTOR ADJUSTMENT: must explicitly say whether the key drivers are more concerning, less concerning, or typical in this sector.\par}
{\hangindent=1em\makebox[1em][l]{\textbullet}MACRO ADJUSTMENT: must identify 1-2 macro variables and explain the transmission channel.\par}
{\hangindent=1em\makebox[1em][l]{\textbullet}FINAL OUTPUT: must contain only the strict final-output block shown below.\par}
A response that skips any narrative section, merges them into one undifferentiated paragraph, or returns only the final \mbox{block is invalid.}\par

\smallskip\textbf{Borrower Snapshot}\par\nopagebreak
Country: SG\par
{\hangindent=1em\makebox[1em][l]{\textbullet}Industry (GICS): Real Estate\par}
{\hangindent=1em\makebox[1em][l]{\textbullet}Fiscal year: 2019\par}

\smallskip\textbf{Financial Ratios}\par\nopagebreak
{\hangindent=1em\makebox[1em][l]{\textbullet}Net income to total assets: -0.07\%\par}
{\hangindent=1em\makebox[1em][l]{\textbullet}Debt to total assets: 62.50\%\par}
{\hangindent=1em\makebox[1em][l]{\textbullet}Cash to total assets: 10.74\%\par}
{\hangindent=1em\makebox[1em][l]{\textbullet}Relative size: 1.89\par}
{\hangindent=1em\makebox[1em][l]{\textbullet}Market-to-book ratio: 0.83\par}
{\hangindent=1em\makebox[1em][l]{\textbullet}Equity-return volatility: 0.216\par}

\smallskip\textbf{Macroeconomic Context}\par\nopagebreak
{\hangindent=1em\makebox[1em][l]{\textbullet}Country stock-index return: -8.41\%\par}
{\hangindent=1em\makebox[1em][l]{\textbullet}3-month interest rate: +2.00 pp\par}
{\hangindent=1em\makebox[1em][l]{\textbullet}GDP QoQ growth: 0.75\%\par}
{\hangindent=1em\makebox[1em][l]{\textbullet}Unemployment QoQ change: +0.10 pp\par}
{\hangindent=1em\makebox[1em][l]{\textbullet}CPI QoQ change: +0.79 pp\par}

\smallskip\textbf{Output Constraints}\par\nopagebreak
{\hangindent=1em\makebox[1em][l]{\textbullet}No filler or repetition.\par}
{\hangindent=1em\makebox[1em][l]{\textbullet}No company identification.\par}
{\hangindent=1em\makebox[1em][l]{\textbullet}Use compact analytical language.\par}
{\hangindent=1em\makebox[1em][l]{\textbullet}Avoid extreme ratings (AAA or C) unless strongly justified.\par}
{\hangindent=1em\makebox[1em][l]{\textbullet}Do NOT state the final rating, default decision, or PD values in the narrative; provide them only in the \mbox{final output format.}\par}
{\hangindent=1em\makebox[1em][l]{\textbullet}The narrative report is mandatory. Returning only the labels or only the final \mbox{block is invalid.}\par}
{\hangindent=1em\makebox[1em][l]{\textbullet}Use the exact section headings DEFAULT ASSESSMENT:, DRIVERS:, SECTOR ADJUSTMENT:, \mbox{and MACRO ADJUSTMENT:.}\par}
{\hangindent=1em\makebox[1em][l]{\textbullet}Start the final section with FINAL OUTPUT:.\par}

\smallskip\textbf{Final Output Format (STRICT)}\par\nopagebreak
{\ttfamily FINAL OUTPUT:\par}
{\ttfamily DEFAULT\_12M: [Yes \textbar{} No]\par}
{\ttfamily RISK\_RATING:\par}
{\ttfamily binary: [Investment \textbar{} Speculative]\par}
{\ttfamily rating: [AAA/AA/A/BBB/BB/B/CCC/CC/C]\par}
{\ttfamily RISK\_MIGRATION (next 12 months, relative to current rating): [Upgrade \textbar{} Stable \textbar{} Downgrade]\par}
{\ttfamily DEFAULT\_PROB (1M, 3M, 6M, 12M): [p1, p3, p6, p12], where each value is between 0 and 1\par}
\endgroup
\par\endgroup


\end{document}